%% file: main.tex
\documentclass[11pt,a4paper]{article}
\usepackage[T1]{fontenc}
\usepackage[utf8]{inputenc}
\usepackage{lmodern}
\usepackage[margin=29mm]{geometry}
\usepackage{amsmath,amssymb,amsthm,mathtools,mathrsfs}
\usepackage{microtype}
\usepackage[all,defaultlines=3]{nowidow}
\usepackage{enumitem}
\usepackage{placeins}
\usepackage{float}
\usepackage{flafter}
\usepackage{needspace}
\usepackage{xcolor}
\newcommand{\Cc}{\mathscr{C}}
\usepackage{tikz}
\usetikzlibrary{arrows.meta,positioning,calc}
\tikzset{manuscript illustration/.style={x=1cm,y=1cm,font=\small,line width=.65pt,
  box/.style={draw=black!75,rounded corners=2pt,fill=blue!10,inner xsep=5pt,inner ysep=3pt,align=center},
  key/.style={draw=black!75,rounded corners=2pt,fill=orange!16,inner xsep=5pt,inner ysep=3pt,align=center},
  dot/.style={draw=black!75,fill=white,circle,inner sep=2pt},
  edge/.style={draw=black!75,semithick},
  arr/.style={edge,-{Stealth[length=2mm]}},
  note/.style={align=center,inner sep=2pt,font=\footnotesize}}}
\usepackage[colorlinks=true,linkcolor=blue!50!black,citecolor=blue!50!black,urlcolor=blue!50!black]{hyperref}
\usepackage{aliascnt}
\usepackage[nameinlink,noabbrev,capitalise]{cleveref}
\newtheorem{theorem}{Theorem}[section]
\newtheorem*{precisedeletion}{Theorem~\ref*{fractional:thm:thin-deletion-arbitrary-log-power} (precise formulation)}
\newaliascnt{lemma}{theorem}
\newtheorem{lemma}[lemma]{Lemma}
\aliascntresetthe{lemma}
\newaliascnt{proposition}{theorem}

\aliascntresetthe{proposition}
\newaliascnt{corollary}{theorem}
\newtheorem{corollary}[corollary]{Corollary}
\aliascntresetthe{corollary}
\theoremstyle{definition}
\newaliascnt{question}{theorem}
\newtheorem{question}[question]{Question}
\aliascntresetthe{question}
\AddToHook{env/theorem/before}{\Needspace{6\baselineskip}}
\AddToHook{env/lemma/before}{\Needspace{6\baselineskip}}
\AddToHook{env/proposition/before}{\Needspace{6\baselineskip}}
\AddToHook{env/corollary/before}{\Needspace{6\baselineskip}}
\usepackage{thmtools}
\DeclareMathOperator{\scol}{scol}
\DeclareMathOperator{\SReach}{SReach}

\hypersetup{bookmarksdepth=2}
\title{Two probabilistic characterizations of polynomial expansion\\and strong coloring numbers in classes\\excluding a topological minor}
\author{Sebastian Siebertz\\[4pt]
\small University of Bremen\\[3pt]
\texttt{\href{mailto:siebertz@uni-bremen.de}{siebertz@uni-bremen.de}}}
\hypersetup{pdftitle={Two probabilistic characterizations of polynomial expansion and strong coloring numbers in classes excluding a topological minor},pdfauthor={Sebastian Siebertz}}
\date{}
\begin{document}
\maketitle
\begin{abstract}
\noindent
For a graph~$G$, let~$\nabla_r(G)$ denote the largest edge-to-vertex ratio of a depth-$r$ minor of~$G$.
A graph class~$\Cc$ has polynomial expansion if there is a polynomial~$P$ such that~$\nabla_r(G)\le P(r)$ for every~$G\in\Cc$ and every integer~$r\ge0$.
In a vertex order of~$G$, a vertex~$v$ strongly~$r$-reaches a vertex~$w$ if~$w=v$ or if~$w$ precedes~$v$ and a path of length at most~$r$ joins~$v$ to~$w$ with all internal vertices after~$v$.
The strong $r$-coloring number~$\scol_r(G)$ is the minimum, over all vertex orders, of the largest number of vertices strongly~$r$-reachable from any one vertex.
Joret and Wood asked whether polynomial expansion is equivalent to a polynomial bound on~$\scol_r(G)$ in terms of~$r$ that holds uniformly over all~$G\in\Cc$.
The question remains open in general, but we prove a fractional version of the characterization and answer the question positively for classes that exclude a fixed topological minor.

We introduce the \emph{fractional strong $r$-coloring number}~$\operatorname{fscol}_r(G)$, the least bound~$B$ for which there is a probability distribution on the vertex orders of~$G$ under which each vertex strongly~$r$-reaches at most~$B$ vertices in expectation.
We prove that~$\Cc$ has polynomial expansion if and only if there is a polynomial~$F$ such that~$\operatorname{fscol}_r(G)\le F(r)$ for every~$G\in\Cc$ and every integer~$r\ge1$.
We also characterize polynomial expansion by random vertex deletion.
For every graph in the class and every~$0<\varepsilon<1$, we can delete a random set of vertices so that each vertex is deleted with probability at most~$\varepsilon$ such that in every outcome, the strong $r$-coloring numbers of the remaining graph are bounded at all radii~$r\ge1$ by a polynomial in~$r$ depending only on the class, times~$\ln(1/\varepsilon)$.

Suppose that~$\nabla_s(G)\le c(s+1)^d$ for every integer~$s\ge0$, where~$c\ge1$ and~$d\ge0$.
Let~$\Delta\ge2$ bound the maximum degree of~$G$ and put~$u=\ln\Delta$.
For every integer~$r\ge 1$, we construct a neighborhood cover in which each $r$-neighborhood lies in some cluster, each cluster has radius at most~$Cr^2u$, and each vertex belongs to at most~$Cru$ clusters.
Using the covers to combine local vertex orders, we obtain the bound~$\scol_r(G)\le C\Delta^2r^a$ on the strong coloring number.
If~$G$ contains no subdivision of~$K_h$ for some integer~$h\ge2$, we prove~$\scol_r(G)\le Ch^7r^a$ independently of the maximum degree of~$G$.
The constants~$C$ and $a$ depend only on~$c$ and $d$.
\end{abstract}

\clearpage

\begingroup
\small
\let\contentsvspace\addvspace
\renewcommand{\addvspace}[1]{\contentsvspace{0.4\dimexpr#1\relax}}
\tableofcontents
\endgroup
\newpage

\input{introduction}
%\input{preliminaries}
\input{local-closures}
\input{local-orders}
\input{local-moments}
\input{constructive-orders}
\input{covers}
\input{degree-enlargement}
\input{degree-order}
\input{topological-minors}

\input{conclusion-short}
\phantomsection
\addcontentsline{toc}{section}{References}
\newcommand{\bibformat}{\raggedright}
\bibliographystyle{manuscript}
\bibliography{references}

\clearpage
\appendix
\input{appendix-touching-pairs}
\input{appendix-torso-density}
\input{declaration}
\end{document}

%% file: introduction.tex
% !TEX root = main.tex
\section{Introduction}\label{sec:introduction}

A star can have thousands of leaves, yet every nonempty subgraph has a vertex of degree at most one.
The \emph{degeneracy} of a graph is the smallest~$k$ such that every nonempty subgraph has a vertex of degree at most~$k$~\cite{LickWhite1970}.
We can also describe degeneracy in terms of vertex orders.
In a star, putting the center as the first vertex gives every leaf just one earlier neighbor.
More generally, the degeneracy of a graph is the smallest~$k$ for which it has an order in which every vertex has at most~$k$ earlier neighbors.
We call the number of earlier neighbors of a vertex in a given order its \emph{backconnectivity}.

What happens if we can take several steps from a vertex before reaching an earlier one?
Kierstead and Yang introduced the strong and weak coloring numbers to measure reachability along short paths in an ordered graph~\cite{KiersteadYang}.
A vertex~$u$ is \emph{strongly $r$-reachable} from~$v$ if $u\le_L v$ and some path of length at most~$r$ from~$v$ to~$u$ has all its internal vertices later than~$v$.
Thus a path from~$v$ can witness strong reachability only as far as the first earlier vertex it meets.
For \emph{weak $r$-reachability}, we require only that~$u$ be the earliest vertex on the path.
The path of length zero makes~$v$ reachable from itself in both senses.
We write~$\SReach_r[G,L,v]$ for the set of vertices strongly~$r$-reachable from~$v$ in the order~$L$ and put~$s_r(G,L,v)=|\SReach_r[G,L,v]|$.
The \emph{width of~$L$ at radius~$r$} and the \emph{strong $r$-coloring number} of~$G$ are
\[
  \scol_r(G,L)=\max_{v\in V(G)}s_r(G,L,v),
  \qquad
  \scol_r(G)=\min_L \scol_r(G,L).
\]

Using weak reachability gives the \emph{weak $r$-coloring number}~$\operatorname{wcol}_r(G)$.
At radius one, a vertex reaches exactly itself and its earlier neighbors in both senses, so both numbers equal the degeneracy plus one.
This is the classical coloring number of Erd\H os and Hajnal~\cite{ErdosHajnal1966}, which bounds the chromatic number from above~\cite{SzekeresWilf}.
At radius two they can already count different vertices, as in \cref{fig:strong-path}.

\input{figures/strong-path}

A second way to measure sparsity at a larger radius is to contract disjoint connected pieces of a graph and ask how dense the resulting graph can be.
A \emph{depth-$s$ minor model} of~$H$ in~$G$ assigns to each vertex~$v$ of~$H$ a nonempty set~$B_v\subseteq V(G)$, called its \emph{branch set}, such that the sets~$B_v$ are pairwise disjoint, each~$G[B_v]$ is connected and has radius at most~$s$, and for every edge~$uv$ of~$H$ an edge of~$G$ joins~$B_u$ to~$B_v$.
We call~$H$ a \emph{depth-$s$ minor} of~$G$ if such a model exists.
When we allow arbitrary branch set radii we get the usual notion of a \emph{minor}.

We write~$\nabla_s(G)$ for the largest density~$|E(H)|/|V(H)|$ of a depth-$s$ minor~$H$ of~$G$.
For~$s=0$, this is the largest density of a subgraph of~$G$.
Ne\v set\v ril and Ossona de Mendez introduced \emph{classes of bounded expansion} as those classes whose graphs have a common upper bound on~$\nabla_s(G)$ for each depth~$s$~\cite{GradI,GradII,GradIII,NesetrilOssonaDeMendez2012}.
Following Dvo\v r\'ak and Norin~\cite{DvorakNorin}, we say that~$G$ has \emph{expansion bounded by~$f$} if~$\nabla_s(G)\le f(s)$ for every integer~$s\ge0$.
For~$c\ge1$ and~$d\ge0$, write
\begin{equation}\label{intro:expansion}
  f_{c,d}(s)=c(s+1)^d \qquad(s\ge0).
\end{equation}
A class~$\Cc$ has \emph{polynomial expansion} if there are~$c,d$ such that every graph in~$\Cc$ has expansion bounded by~$f_{c,d}$.
Every subgraph of~$G$ inherits the same expansion bound, since its minor models are also models in~$G$.

Several familiar classes of bounded expansion have polynomial expansion.
The most prominent examples are classes excluding a fixed minor, including planar graphs and graphs of bounded treewidth.
In fact, every shallow minor still excludes the same minor, so Mader's theorem bounds its average degree by a constant independent of the depth~\cite{MaderDensity1967}.
Further examples are graphs that can be drawn in the plane with at most a fixed number of crossings per edge, by the separator bounds of Dujmovi\'c, Eppstein, and Wood and the characterization of Dvo\v r\'ak and Norin~\cite{DujmovicEppsteinWoodCrossings,DvorakNorin}.
Geometric examples include intersection graphs of balls in a fixed Euclidean dimension when every point belongs to at most a fixed number of balls~\cite{HarPeledQuanrud}.

Zhu proved that a class has bounded expansion if and only if its strong coloring numbers are bounded at every radius~\cite{Zhu2009}.
In his bound, the exponent of the shallow-minor density grows rapidly with the radius.
Today, the best known general bounds in terms of shallow-minor density go through \emph{$r$-admissibility}, introduced by Dvo\v r\'ak~\cite{DvorakDomination2013}, which, in a given order, counts how many paths of length at most~$r$ can go from a vertex~$v$ to earlier vertices, with all internal vertices later than~$v$ and with the paths disjoint apart from~$v$.
We include the length-zero path by adding one to this count, and write~$\operatorname{adm}_r(G)$ for the minimum over orders of the largest resulting count~\cite{HeuvelEtAlSuccessor}.
Together with Grohe, Kreutzer, Rabinovich, and Stavropoulos, we built on Dvo\v r\'ak's approach to bound admissibility in terms of shallow-minor density~\cite{GroheEtAlColoringCovering}.
Combining this bound with Dvo\v r\'ak's comparison of the strong coloring number and admissibility~\cite[Lemma~5]{DvorakDomination2013}, we obtain
\[
  \scol_r(G)\le \bigl(6r\nabla_{r-1}(G)^3\bigr)^r
  \qquad(r\ge2).
\]

For a class of polynomial expansion these estimates give an exponential bound of the form~$2^{\mathcal O_{c,d}(r\ln r)}$.

Joret and Wood asked whether, for every class of polynomial expansion, there is a polynomial~$p$ such that~$\scol_r(G)\le p(r)$ for every graph~$G$ in the class and every radius~$r\ge1$~\cite[Problem~9]{EsperetRaymond2018}.
Conversely, Norin observed that strong coloring numbers bound the densities of shallow minors~\mbox{\cite[Observation~10]{EsperetRaymond2018}}.
In our notation, his argument gives~$\nabla_s(G)\le \scol_{4s+1}(G)$, as stated in our survey~\cite[Lemma~3.11 in the full version]{SiebertzSurvey}.
Thus a positive answer to the question of Joret and Wood would characterize classes of polynomial expansion as exactly those whose strong coloring numbers grow at most polynomially with the radius.
The analogous statement for weak coloring numbers fails even for linear expansion.
With Grohe, Kreutzer, Rabinovich, and Stavropoulos, we constructed such a class whose weak $r$-coloring numbers grow at least as fast as~$2^{\Omega(\sqrt r)}$~\cite{GroheEtAlColoringCovering}.

\pagebreak
The question of Joret and Wood remains open in general, but we prove that the desired polynomial bound holds at every vertex in expectation under a suitable distribution on orders, and we show that 
this weaker requirement already characterizes polynomial expansion.
We then answer the question positively for classes of polynomial expansion with bounded maximum degree and, more generally, for those that exclude a fixed topological minor.
%A graph~$H$ is a topological minor of~$G$ if~$G$ contains a subdivision of~$H$ as a subgraph, where a \emph{subdivision} replaces edges by paths with distinct new internal vertices.

\subsection{Random orders and polynomial expansion}

We study a relaxation of the requirement to find one order in which every vertex has a small strong reachability set.
Instead we ask whether we can choose several orders and probabilities for choosing among them so that every vertex has a small strong reachability set on average.
A large count at even one vertex gives the whole order a large width, though the same vertex may have a small count in other orders.
Our aim is to balance these counts so that the expected count is small at every vertex.
This leads us to introduce the \emph{fractional strong $r$-coloring number}.

% So the original problem about strong coloring numbers was asking for one order with a small count at every vertex, while the new fractional version asks for a single distribution on orders under which each vertex has a small strong reachability set in expectation.
% For a given graph and radius, we seek a \emph{distribution on orders}, meaning an assignment of nonnegative probabilities to the orders of~$V(G)$ that sum to one.
% A single order is a special case, obtained by giving that order probability one.

\paragraph{A bound that no single order can give.}
Consider a cycle~$C_n$ on~$n\ge3$ vertices.
For any vertex order~$L$ of the cycle, the set~$\SReach_1[C_n,L,v]$ consists of~$v$ and its neighbors that precede~$v$ in~$L$.
In every order, the last vertex has both neighbors before it and therefore has count three.
Thus no single order gives count at most two at every vertex.
Nevertheless, we can give every vertex \emph{expected} count two.
Fix a direction around the cycle, choose a starting vertex uniformly at random, and list the vertices in that direction from the chosen start.
The first vertex has count one, the last has count three, and every other vertex has count two.
Each fixed vertex is first with probability~$1/n$ and last with probability~$1/n$, so its expected count is
\[
 \frac1n\cdot1+\frac{n-2}{n}\cdot2+\frac1n\cdot3=2.
\]
\Cref{fig:random-orders-example} illustrates this for a cycle on four vertices.
Every order still has a vertex with count three, but no fixed vertex has expected count greater than two.
The bound two is also best possible for this example.
In every order, each edge contributes once to the count at its later endpoint, so the sum of all counts is~$|V(C_n)|+|E(C_n)|=2n$.
The expected counts therefore also sum to~$2n$.

\input{figures/random-orders-example}

\paragraph{Finding a distribution through vertex weights.}
For the cycle we could write down a suitable distribution directly.
There is also a way to obtain the same bound by assigning weights to the vertices.
Give each vertex a weight~$w(v)\ge0$, with~$\sum_{v\in V(G)}w(v)=1$.
We now seek an order for which the weighted average~$\sum_v w(v)s_r(G,L,v)$ is small.
A large weight asks us to pay particular attention to that vertex, while vertices of small weight can have larger counts at little cost.
The order may depend on the weights. 

On the cycle at radius one, we can always make this weighted average at most two.
Choose a vertex~$x$ of greatest weight and a distinct vertex~$y$ of least weight.
Put~$x$ first, then list the internal vertices of each of the two~$x$-$y$ paths along the cycle in their order from~$x$ towards~$y$, and put~$y$ last.
The count at~$x$ is one, the count at~$y$ is three, and all other counts are two.
The other vertices have total weight~$1-w(x)-w(y)$, so
\[
 \begin{aligned}
 \sum_v w(v)\,|\SReach_1[C_n,L,v]|
   &= w(x)+2\bigl(1-w(x)-w(y)\bigr)+3w(y)\\
   &= 2-w(x)+w(y)\le2,
 \end{aligned}
\]
where the inequality follows from~$w(y)\le w(x)$.
This order still has a vertex with count three, but we have placed that count at a vertex of least weight.

Consider all bounds~$B$ for which there is a distribution on vertex orders of~$G$ under which every vertex has expected count at most~$B$.
The \emph{fractional strong $r$-coloring number}~$\operatorname{fscol}_r(G)$ is the smallest such bound.
Von Neumann's minimax theorem~\cite{VonNeumann1928} gives a second expression for this number in terms of vertex weights.
\begin{equation}\label{eq:fractional-duality}
 \operatorname{fscol}_r(G)
 =\min_{\mathcal D}\max_{v\in V(G)}\mathbb E_{L\sim\mathcal D}s_r(G,L,v)
 =\max_w\min_L\sum_{v\in V(G)}w(v)s_r(G,L,v).
\end{equation}

Here~$\mathcal D$ ranges over probability distributions on vertex orders, and~$w$ ranges over nonnegative vertex weights of total one.
Thus, to prove that~$\operatorname{fscol}_r(G)\le B$, it suffices to find, for every choice of weights, one order with weighted average count at most~$B$.
On the cycle, this is precisely what the construction above gives for~$r=1$ and~$B=2$.
We explain von Neumann's theorem and its application to vertex orders in more detail in \cref{sec:local-fractional}.
For classes of polynomial expansion, we use the weighted formulation to obtain a polynomial bound in the radius and prove the following theorem. 

\begin{restatable}{theorem}{RandomOrderCharacterization}
\label{fractional:thm:fractional-characterization}
A graph class~$\mathscr C$ has polynomial expansion if and only if there is a polynomial~$F$ such that~$\operatorname{fscol}_r(G)\le F(r)$ for every~$G\in\mathscr C$ and every integer~$r\ge1$.
\end{restatable}

What if we allow a few vertices to be deleted before choosing an order?
Our second characterization uses a single random deletion set for all radii, although the order of the surviving vertices may depend on the radius.

\begin{restatable}{theorem}{ThinDeletionTheorem}
\label{fractional:thm:thin-deletion-arbitrary-log-power}
A graph class~$\mathscr C$ has polynomial expansion if and only if there is a polynomial~$P$ such that, for every~$G\in\mathscr C$ and every~$0<\varepsilon<1$, one can choose a random proper subset~$B$ of~$V(G)$ with~$\Pr(v\in B)\le\varepsilon$ for each vertex~$v$ and, in every outcome,
\[
  \scol_r(G-B)\le P(r)\ln(1/\varepsilon)\qquad\text{for all integers }r\ge1.
\]
\end{restatable}

\subsection{Neighborhood covers and strong coloring numbers}

We next consider graphs of maximum degree at most~$\Delta$.
For each radius~$r$, we seek a single order in which the reachability count is polynomially bounded in~$r$ at every vertex.
The random-order characterization gives a bound in expectation for each fixed vertex.
To obtain a bound that holds at all vertices in the same order, we first construct a \emph{sparse neighborhood cover}.
Every path of length at most~$r$ starting at~$v$ stays in its closed $r$-neighborhood~$N_r^G[v]=\{x\in V(G):\operatorname{dist}_G(v,x)\le r\}$.
For a vertex set~$X$, put~$N_r^G[X]=\bigcup_{v\in X}N_r^G[v]$.
When the graph is clear, we omit the superscript and write~$N_r[v]$ and~$N_r[X]$.
A \emph{cluster} is a nonempty vertex set inducing a connected graph.
A cluster \emph{pads} the $r$-neighborhood of~$v$ if it contains all of~$N_r[v]$.
An \emph{$r$-neighborhood cover} is a family of clusters that pads every $r$-neighborhood.
Its \emph{multiplicity} is the largest number of clusters containing any one vertex.
The \emph{radius} of a cluster~$X$ is the least~$R$ such that some vertex of~$X$ can reach every vertex of~$X$ in at most~$R$ steps within~$X$ (sometimes called \emph{strong radius} in the literature to stress that distances are measured in the induced subgraph~$G[X]$).

Awerbuch and Peleg introduced sparse covers to control both cluster radius and multiplicity~\cite{AwerbuchPelegPartitions}.
For every integer~$k\ge1$, their construction gives an $r$-neighborhood cover of any $n$-vertex graph with radius~$\mathcal O(kr)$ and multiplicity~$\mathcal O(kn^{1/k})$.
In our work with Grohe and Kreutzer on first-order model checking, we showed that every graph~$G$ has an $r$-neighborhood cover of radius at most~$2r$ and multiplicity at most its weak $2r$-coloring number~$\operatorname{wcol}_{2r}(G)$~\cite{GroheKreutzerSiebertz2017}.
On a class of bounded expansion, this bounds the multiplicity by a function of~$r$ alone.
For classes of polynomial expansion and bounded maximum degree, we obtain the following polynomial bounds on both the radius and the multiplicity.

\begin{restatable}{theorem}{BoundedDegreeCoverTheorem}
\label{covers-quadratic:thm:main}
For every~$c\ge1$ and~$d\ge0$ there is a constant~$C$ depending only on~$c,d$ with the following property.
Let~$G$ have expansion bounded by~$f_{c,d}$ and maximum degree at most~$\Delta$, and put~$u=\ln\Delta$.
For every integer~$r\ge1$, the graph~$G$ has an~$r$-neighborhood cover of radius at most~$Cr^2u$ and multiplicity at most~$Cru$.
\end{restatable}

Using these covers, we prove a polynomial bound on the strong coloring numbers and thus answer the question of Joret and Wood for classes of bounded maximum degree.

\begin{restatable}{theorem}{BoundedDegreeTheorem}
\label{degree:thm:joint-maximum-degree-strong-bound}
\label{degree:thm:bounded-degree-main}
For every~$c\ge1$ and~$d\ge0$, there are constants~$C>0$ and~$a\ge0$ depending only on~$c,d$ such that every graph~$G$ with expansion bounded by~$f_{c,d}$ and maximum degree at most~$\Delta$ satisfies
\[
 \scol_r(G)\le C\Delta^2r^a \qquad(r\ge1).
\]
\end{restatable}

Finally, we lift the bounded-degree result to classes that exclude a fixed topological minor.
We write~$K_h$ for the complete graph on~$h$ vertices.

\begin{restatable}{theorem}{ExcludedTopologicalMinorTheorem}
\label{degree:thm:topological-polynomial-strong}
For every~$c\ge1$ and~$d\ge0$, there are constants~$C>0$ and~$a\ge0$ depending only on~$c,d$ such that every graph~$G$ with expansion bounded by~$f_{c,d}$ and no subdivision of~$K_h$, where~$h\ge2$, satisfies
\[
 \scol_r(G)\le Ch^7r^a \qquad(r\ge1).
\]
\end{restatable}

\subsection{Proof outline for the characterizations}\label{sec:outline}\label{sec:local-fractional}

We now sketch our proofs. 
We first explain the role of minimax and show how both characterizations follow from a bound on weighted reachability counts.

\paragraph{Choosing a distribution on orders.}

Recall the two ways to bound~$\operatorname{fscol}_r(G)$.
We can choose a single distribution on orders and bound the expected count at every vertex, or we can start with arbitrary vertex weights of total one and find an order with a small weighted average count.
To see why these give the same bound, imagine writing down a table with one row for each order~$L$ and one column for each vertex~$v$.
The entry at their intersection is the count~$s_r(G,L,v)$.
Think of two people choosing an entry together.
The first chooses the row and wants the count to be small, while the second chooses the column and wants the count to be large.
In game theory this is called a zero-sum game because each additional vertex counted costs the first person one point and earns the second person one point.

Suppose the first person announces the probabilities with which an order will be drawn.
The second knows these probabilities when choosing a vertex, but the order itself has yet to be drawn.
For each vertex, the expected count is the average down its column using the announced probabilities.
The second person can choose the column with the largest such average.
The first person's aim is therefore to choose row probabilities that make this largest average as small as possible.

Now reverse who announces the probabilities.
The second person gives each vertex~$v$ a probability~$w(v)$, and the first chooses an order knowing these weights.
For a given order, the expected count is now the weighted average across its row, so the first person can choose a row with the smallest weighted average.
The second person's aim is to choose weights that make even this smallest average as large as possible.

Von Neumann's minimax theorem says that these two procedures give the same number for every finite table of real entries~\cite{VonNeumann1928}.
In matrix notation, write~$A_{ij}$ for the entry in row~$i$ and column~$j$, and let~$x_i$ and~$y_j$ be the probabilities of choosing them.
When the two choices are independent, their expected entry is~$x^{\mathsf T}Ay=\sum_{i,j}x_i y_j A_{ij}$.
The theorem states that
\[
 \min_x\max_y x^{\mathsf T}Ay=\max_y\min_x x^{\mathsf T}Ay.
\]

Here~$x$ ranges over probability distributions on rows and~$y$ over probability distributions on columns.
Once~$x$ is fixed, putting all the column probability on a column with largest average gives the maximum on the left.
Likewise, once~$y$ is fixed, choosing a single row of smallest average gives the minimum on the right.
Applying these observations to our table of reachability counts gives~\eqref{eq:fractional-duality}.

At radius one this identity gives~$\operatorname{fscol}_1(G)=1+\nabla_0(G)$.
Indeed, ordering vertices by nonincreasing weight minimizes the weighted backconnectivity, since each edge then contributes the smaller endpoint weight.
The resulting value is~$\sum_{uv\in E(G)}\min\{w(u),w(v)\}$.
To compare this weighted sum with the density of a subgraph, we use a common threshold for all vertices, as in Charikar's proof for densest subgraphs~\cite[Section~2]{Charikar2000}.
Choose~$t$ uniformly in~$(0,1)$ and put~$S_t=\{v:w(v)\ge t\}$.
A vertex~$v$ belongs to~$S_t$ precisely when~$t\le w(v)$, so it belongs with probability~$w(v)$.
An edge~$uv$ has both ends in~$S_t$ precisely when~$t$ is at most the smaller of their two weights, so it is counted with probability~$\min\{w(u),w(v)\}$.
For every~$t$, the number of edges with both ends in~$S_t$ is at most~$\nabla_0(G)|S_t|$ by the definition of~$\nabla_0(G)$, with both sides zero when~$S_t$ is empty.
Taking expectations gives
\[
 \sum_{uv\in E(G)}\min\{w(u),w(v)\}
 \le \nabla_0(G)\,\mathbb E|S_t|
 = \nabla_0(G)\sum_{v\in V(G)}w(v)
 = \nabla_0(G).
\]
Uniform weights on a densest induced subgraph give equality.
Adding one for the starting vertex proves the identity.
\medskip

In \cref{fractional:thm:thin-deletion-arbitrary-log-power}, we can take the exponent of~$\ln(1/\varepsilon)$ to be~$2/k$ for any integer~$k\ge1$, so choosing~$k$ large makes the exponent arbitrarily small.
The polynomial factor in~$r$ may depend on~$k$.
\pagebreak

\begin{precisedeletion}
A graph class~$\mathscr C$ has polynomial expansion if and only if it has the following property.
For every integer~$k\ge 1$ there is a polynomial~$P_k$ such that, for every~$G\in\mathscr C$ and every~$0<\varepsilon<1$, there is a probability distribution on proper subsets~$B\subsetneq V(G)$ satisfying both of the following conditions.
\begin{enumerate}
\item Each vertex~$v\in V(G)$ belongs to~$B$ with probability at most~$\varepsilon$.
\item For every~$B$ in the support of the distribution, the bound
\[
 \scol_r(G-B)\le P_k(r)\bigl(\ln(1/\varepsilon)\bigr)^{2/k}
\]
holds for every integer~$r\ge 1$.
\end{enumerate}
If every graph in~$\mathscr C$ has expansion bounded by~$f_{c,d}$, then~$P_k$ can be chosen to depend only on~$c,d,k$.
\end{precisedeletion}

\paragraph{Bounding weighted moments of reachability counts.}
To prove the two characterizations, we construct an order for any prescribed vertex weights.
For the forward implication of the random-order characterization (\cref{fractional:thm:fractional-characterization}), it is enough to bound the weighted average of the reachability counts.
Taking~$p=1$ in the following theorem gives this bound immediately.
For the deletion characterization (\cref{fractional:thm:thin-deletion-arbitrary-log-power}), we need to see how rarely a count can be large, so we bound the weighted average of its $p$th power.

\begin{restatable}{theorem}{WeightedOrderMoments}\label{thm:weighted-order-moments}
For every~$c\ge1$, every~$d\ge0$, and every integer~$k\ge1$, there is a polynomial~$U_k$ with the following property.
Let~$G$ have expansion bounded by~$f_{c,d}$, let~$r\ge1$ be an integer, and let~$p\ge1$ be real.
For every choice of nonnegative vertex weights with~$\sum_{v\in V(G)} w(v)=1$, there is an order~$L$ such that
\begin{equation}\label{eq:weighted-order-goal}
 \sum_{v\in V(G)} w(v)s_r(G,L,v)^p\le\bigl(U_k(r)p^{2/k}\bigr)^p.
\end{equation}
\end{restatable}

Applying minimax to the table with entries~$s_r(G,L,v)^p$, as in~\eqref{eq:fractional-duality}, gives a distribution on orders such that
\begin{equation}\label{eq:random-order-moments}
 \bigl(\mathbb E_L s_r(G,L,v)^p\bigr)^{1/p}\le U_k(r)p^{2/k}
 \qquad\text{for every }v\in V(G).
\end{equation}

We may choose a different distribution for each~$r,k,p$.

\paragraph{Deleting a few vertices to obtain polynomial strong coloring numbers.}
We show how to use~\eqref{eq:random-order-moments} to prove the forward implication of the deletion characterization (\cref{fractional:thm:thin-deletion-arbitrary-log-power}).
The bound of \cref{thm:weighted-order-moments} itself is proved in \cref{sec:local-moments}.
Fix an $n$-vertex graph~$G$ in a class of polynomial expansion, an integer~$k\ge1$, and~$0<\varepsilon<1$.
We will mark vertices separately for each radius and then delete the vertices marked at any radius.

For each~$1\le r\le n$, set~$\eta_r=\varepsilon/(r(r+1))$ and~$p_r=\ln(1/\eta_r)$.
Draw an order~$L_r$ from a distribution satisfying~\eqref{eq:random-order-moments} for radius~$r$ and exponent~$p_r$.
Let~$B_r$ be the set of vertices~$v$ for which~$s_r(G,L_r,v)>eU_k(r)p_r^{2/k}$.
For each fixed~$v$, Markov's inequality applied to the $p_r$th power of its count gives
\[
 \Pr(v\in B_r)
 \le \frac{\mathbb E\bigl[s_r(G,L_r,v)^{p_r}\bigr]}{(eU_k(r)p_r^{2/k})^{p_r}}
 \le e^{-p_r}\le\eta_r.
\]

Let~$B$ be the union of the marked sets, removing one vertex from~$B$ if all vertices were marked.
By the union bound, each vertex belongs to~$B$ with probability at most~$\sum_{r=1}^n\eta_r=\varepsilon(1-1/(n+1))\le\varepsilon$.

To bound~$\scol_r(G-B)$ for~$1\le r\le n$, restrict~$L_r$ to the surviving vertices.
Each witnessing path in~$G-B$ is also a path in~$G$, with the same relative order on its vertices.
Thus every vertex strongly~$r$-reachable in the restricted order was strongly~$r$-reachable from the same vertex in~$L_r$.
Unless all vertices were marked, every surviving vertex lies outside~$B_r$, so the maximum count in this order is at most~$eU_k(r)p_r^{2/k}$.
If all vertices were marked, the single surviving vertex has count one.
Since the strong coloring number is the minimum of the maximum count over all orders, the order just constructed witnesses the same upper bound for~$\scol_r(G-B)$.
Finally, $p_r\le4\ln(1/\varepsilon)\ln r$.
Choosing a nondecreasing polynomial~$P_k$ that bounds~$eU_k(r)(4\ln r)^{2/k}$ gives
\[
 \scol_r(G-B)\le P_k(r)(\ln(1/\varepsilon))^{2/k}
 \qquad\text{for every }r\ge1.
\]
This completes the proof of the forward implication of \cref{fractional:thm:thin-deletion-arbitrary-log-power}.

\paragraph{Why random orders force sparse shallow minors.}
To prove the bounds used in the two converse implications, suppose we have a depth-$s$ minor~$H$ of~$G$.
We want to bound its number of edges from a bound on the expected reachability count at each vertex of~$G$.
Following Dvo\v r\'ak's proof that fractional fragility with respect to bounded expansion implies bounded expansion~\cite{DvorakFragility2016}, we fix a center in each branch set and, for each edge~$e$ of~$H$, choose a path~$P_e$ joining the two centers.
The path follows at most~$s$ edges to a joining edge, crosses it, and follows at most~$s$ edges to the other center.
Keeping all vertices of~$P_e$ preserves the edge~$e$ in the minor model.
Within each branch set met by a surviving path, the surviving path segments form a connected set of radius at most~$s$, since each segment joins the center to an endpoint of a joining edge in at most~$s$ steps.

We use the standard counting argument that Esperet and Raymond attribute to Norin \mbox{\cite[Observation~10]{EsperetRaymond2018}}.
Given an order, list the branch sets by their earliest vertices.
From the earliest vertex of a branch set, walk to a joining edge, cross to an earlier neighboring set, and continue towards its earliest vertex until reaching a vertex earlier than the starting vertex.
Inside each branch set the walk needs at most~$2s$ steps, so counting the joining edge gives radius~$4s+1$.
Each earlier neighboring set gives a distinct strongly reachable vertex.
Thus if every vertex strongly~$(4s+1)$-reaches at most~$t$ vertices other than itself, counting the minor edges at their later ends gives~$|E(H)|\le t|V(H)|$.

\begin{lemma}\label{fractional:thm:fractional-shallow-minor-lower}
For every graph~$G$ and every integer~$s\ge0$,
\[
 \nabla_s(G)\le 4(s+1)\bigl(\operatorname{fscol}_{4s+1}(G)-1\bigr).
\]
\end{lemma}

\begin{proof}
The inequality holds for edgeless minors since every reachability count is at least one.
Write~$N=|V(H)|$ and~$m=|E(H)|$ for a depth-$s$ minor with at least one edge.
For a fixed order~$L$ put~$a(v)=s_{4s+1}(G,L,v)-1$ and give each edge~$e$ the value~$b(e)=\max_{v\in P_e}a(v)$.
List the edge values as~$b_1\le\cdots\le b_m$.
The paths for the first~$i$ edges lie entirely among vertices with~$a(v)\le b_i$, so those edges survive in a depth-$s$ minor of the subgraph induced by these vertices.
Restricting~$L$ can only decrease the counts, and Norin's argument therefore gives~$i\le Nb_i$.
In particular, every order satisfies~$\sum_e b(e)\ge m(m+1)/(2N)$.

Now draw~$L$ from a distribution with expected count at most~$f=\operatorname{fscol}_{4s+1}(G)$ at every vertex.
Each path~$P_e$ was fixed before we drew the order and has at most~$2s+2$ vertices.
Consequently~$\mathbb E b(e)\le\sum_{v\in P_e}\mathbb E a(v)\le(2s+2)(f-1)$.
Summing over edges and comparing with the lower bound gives~$m/N\le4(s+1)(f-1)$.
\end{proof}

\begin{proof}[Proof of \cref{fractional:thm:fractional-characterization}]
For a class of polynomial expansion, taking~$k=p=1$ in~\eqref{eq:weighted-order-goal} and applying~\eqref{eq:fractional-duality} gives~$\operatorname{fscol}_r(G)\le U_1(r)$.
Conversely, if~$\operatorname{fscol}_r(G)\le F(r)$ throughout the class, then \cref{fractional:thm:fractional-shallow-minor-lower} bounds its expansion by the polynomial~$4(s+1)(F(4s+1)-1)$.
\end{proof}

\pagebreak

The same minor paths give the converse for the random deletion characterization.

\begin{corollary}\label{cor:deletion-converse}
A class~$\mathscr C$ has polynomial expansion if and only if there is a polynomial~$Q$ with the following property.
For each~$G\in\mathscr C$ and every integer~$s\ge0$, we can delete a random proper subset~$B\subsetneq V(G)$ with~$\Pr(v\in B)\le1/(4s+4)$ at every vertex and~$\scol_{4s+1}(G-B)\le Q(s)$ in every outcome.
In this case~$\nabla_s(G)\le2(Q(s)-1)$.
\end{corollary}

\begin{proof}
For the forward implication, take~$k=2$ and~$\varepsilon=1/(4s+4)$ in the construction of the random deletion set above and evaluate the width bound at~$r=4s+1$.
For the converse, fix a depth-$s$ minor~$H$ with at least one edge.
Each path~$P_e$ meets~$B$ with probability at most~$(2s+2)/(4s+4)=1/2$ by the union bound, as in Dvo\v r\'ak's proof~\cite[Lemma~13]{DvorakFragility2016}.
Some outcome therefore keeps the paths for at least half the minor edges.
They form a depth-$s$ minor on at most~$|V(H)|$ vertices in~$G-B$, and Norin's count bounds their number by~$(Q(s)-1)|V(H)|$.
The claimed inequality follows, including for edgeless minors since~$Q(s)\ge1$.
\end{proof}

\begin{proof}[Proof of \cref{fractional:thm:thin-deletion-arbitrary-log-power}]
The construction of the random deletion set gives the forward implication from~\eqref{eq:random-order-moments}.
For the converse, the bound in the introductory statement already gives the hypothesis of \cref{cor:deletion-converse}.
Take~$\varepsilon=1/(4s+4)$ and~$r=4s+1$ and observe that~$P(4s+1)\ln(4s+4)$ is bounded by a polynomial in~$s$.
This proves the reverse implication of the all-radii characterization.
\end{proof}

To complete both characterizations, it remains to construct the order for prescribed weights in \cref{thm:weighted-order-moments}.

\subsection{Constructing an order for prescribed weights}\label{sec:ordering-pieces}

We now sketch the proof of the weighted estimate in \cref{thm:weighted-order-moments}, which we prove in full in \cref{sec:local-moments}.
Fix an integer~$k\ge1$.
Given vertex weights~$w$ of total one, a radius~$r$, and an exponent~$p\ge1$, we need a single order~$L$ for which the weighted average of the $p$th powers of the reachability counts is at most~$\bigl(U_k(r)p^{2/k}\bigr)^p$.
Choosing a larger~$k$ makes the exponent~$2/k$ smaller, at the cost of allowing the polynomial~$U_k$ to depend on~$k$.
The first step is to construct an order of the whole graph whose largest reachability count is bounded by a polynomial in~$r$ times~$(\ln n)^{1/k}$.
Using this maximum to bound the weighted average would still leave a factor depending on~$n$.
Once we have this width estimate, we will use it to prove a moment bound independent of~$n$, first for equal weights and then for prescribed vertex weights.

We prove this width estimate by induction on~$k$.
For each fixed~$k$, we construct the order in rounds.
At the start of each round we have a set~$A$, called the \emph{core}, and an order of the vertices outside~$A$.
Initially~$A=V(G)$ and the outside order is empty.
To divide the core, we form an auxiliary graph~$T_\ell(A)$ on~$A$, joining two distinct vertices whenever a path of length at most~$\ell$ in~$G$ connects them with all internal vertices outside~$A$.
Here~$M\le n$ is a target component size, and~$\ell$ is a radius chosen in terms of~$r$ and~$M$.
Whenever a component of the remaining auxiliary graph has more than~$M$ vertices, we remove a \emph{balanced separator} from it, leaving components of at most two thirds of its size.
Let~$S$ be the union of the separators removed in this round.
We call each connected component~$Q$ of~$T_\ell(A)-S$ a \emph{piece}.
By construction, each piece has at most~$M$ vertices.
In the whole graph~$G$, we build a radius-$\ell$ projection closure~$B$ of~$S$ and set~$B$ aside as the next core.
We define these projection closures below.
Their key property is that from any vertex outside~$B$, only a bounded number of vertices of~$B$ can be reached by paths of length at most~$\ell$ that enter~$B$ for the first time at their endpoint.
Note that~$Q$ is a component of~$T_\ell(A)-S$, whose vertex set is~$A\setminus S$, so a vertex of~$Q\setminus B$ may still have neighbors outside~$A$ in~$G-B$.
For each nonempty~$Q\setminus B$, we also take its radius-$r$ projection closure~$X_Q$ in~$G-B$.
This bounds the number of vertices of~$X_Q$ that any vertex outside~$B\cup X_Q$ can reach by a path of length at most~$r$ in~$G-B$ that first enters~$X_Q$ at its endpoint.

We additionally want the closures of distinct pieces to be more than~$2r$ apart in~$G-B$, so that any $r$-neighborhood can meet at most one closure.
This is why we use the larger radius~$\ell$ when dividing the core.
The standard projection closure of Drange et al.\ gives bounds on its size and on the number of first entries from each outside vertex~\cite[Lemma~2.2]{DrangeEtAl2016}.
In \cref{fractional:lem:short-closure} we also prove that when there are at most~$M$ seeds, every vertex of the radius-$r$ closure can reach a seed by a path of length at most~$\lambda_r(M)$ entirely within the closure.
This distance bound leads us to choose~$\ell=2\lambda_r(M)+2r$.
If two closures were within distance~$2r$, a path between them in~$G-B$ could be extended at each end by at most~$\lambda_r(M)$ steps to reach a seed in each piece.
The resulting walk would contain a path of length at most~$\ell$ between those seeds.
Reading off the vertices of~$A$ along this path would give a walk in the auxiliary graph avoiding~$S$, since~$S\subseteq B$.
This would join seeds in different components after the removal of~$S$.
Thus the closures are at distance greater than~$2r$, and a vertex of~$G-B$ can reach at most one of them within~$r$ steps.
\Cref{fig:intro-core-round} illustrates this separation for four pieces.

\input{figures/intro-core-round}

At the start of the round, the vertices of~$G-A$ already have an order.
We now choose an order for the vertices within each closure~$X_Q$.
For~$k=1$, any order suffices because the number of reachable vertices in~$X_Q$ is at most~$|X_Q|$, which in this case is polynomially bounded in~$r$.
In the induction step, the pieces can be larger.
To bound the width inside~$X_Q$, we apply the induction hypothesis for~$k-1$ at radius~$2r$ to a small subgraph that represents short paths between vertices of~$X_Q$, including paths that leave the closure and return.
Once these local orders are chosen, we concatenate them in any sequence, since a path of length at most~$r$ in~$G-B$ cannot join two distinct closures.
This list includes every vertex of~$A\setminus B$, since each is a seed in one of the closures.
We then read through the old order on~$G-A$, skipping vertices in~$B$ and vertices already listed in a closure, and place the others at the end in the order in which we encounter them.
The resulting order on~$G-B$ is the outside order for the next round.
The vertices of~$B$ have no positions in this order, as illustrated in \cref{fig:outside-order-round}.

\input{figures/outside-order-round}

We now give a few more details of the proof, explaining how the width changes in one round and how many rounds are needed.

\paragraph{What can a vertex in the old order reach?}
Consider a vertex~$v$ that keeps its old relative order and a path witnessing that it strongly~$r$-reaches a vertex of a closure~$X_Q$ in~$G-B$.
All vertices of the closures precede~$v$, so only the last vertex of the path can lie in a closure.
The possible endpoints in~$X_Q$ therefore belong to the \emph{projection}~$\operatorname{Proj}_r^{G-B}(v,X_Q)$, the set of vertices of~$X_Q$ reachable from~$v$ in at most~$r$ steps with all internal vertices outside~$X_Q$.

We use the projection closure lemma of Drange et al.~\cite[Lemma~2.2]{DrangeEtAl2016} (we prove a slightly stronger version in \cref{fractional:lem:short-closure} because we also need a bound on the distance from each closure vertex to a seed along a path inside the closure).
For each piece~$Q$ with~$Q\setminus B\ne\varnothing$, the lemma gives
\[
 |X_Q|\le D_r|Q\setminus B|
 \qquad\text{and}\qquad
 |\operatorname{Proj}_r^{G-B}(v,X_Q)|\le\beta_r
 \quad\text{for every }v\in V(G-B)\setminus X_Q,
\]
where~$D_r$ and~$\beta_r$ are polynomially bounded in~$r$.
Since~$v$ is within distance~$r$ of at most one closure, all the closures together contribute at most~$\beta_r$ endpoints to its count.
A path witnessing strong reachability from~$v$ to another vertex in the old part avoids every closure, so it was already available in the old order on~$G-A$.
Thus, if the old order has width~$h$ and the local orders have width at most~$t$, the new order on~$G-B$ has width at most~$\max\{t,h+\beta_r\}$.

\paragraph{How to order one closure.}
For a vertex inside~$X_Q$, a witnessing path can leave~$X_Q$ and return, since the vertices outside all the closures come later.
To record such paths, take~$F=G-B$ and~$X=X_Q$ in \cref{fig:intro-torso}.
For the separator step we only needed to know which pairs of vertices are joined by a short excursion outside the core.
To bound reachability at radius~$r$, we also need the total length of a sequence of excursions.
The \emph{exact weighted torso}~$\mathcal M_X(F)$ is an edge-weighted graph on vertex set~$X$.
Whenever two distinct vertices of~$X$ are joined in~$F$ by a path with all internal vertices outside~$X$, we give them a single torso edge whose weight is the length of a shortest such path.
Each edge weight is therefore a positive integer, and the length of a torso path is the sum of its edge weights.
Thus a torso path of total length at most~$r$ expands to a walk of length at most~$r$ in~$F$, as needed in the induction step below.
At this fixed radius we only use torso edges of length at most~$r$.
We write~$T_r^F(X)$ for the unweighted graph obtained from~$\mathcal M_X(F)$ by keeping only edges of length at most~$r$ and then forgetting their lengths.
In particular, the auxiliary graph~$T_\ell(A)$ used to divide the core is~$T_\ell^G(A)$.
When~$B$ becomes the core in the next round, we use~$T_\ell(B)$ in the same way, joining two distinct vertices of~$B$ whenever a path in~$G$ of length at most~$\ell$ joins them with all internal vertices outside~$B$.

\input{figures/intro-torso}

For the induction on~$k$, we need to order~$X_Q$ using the expansion bound of the original graph.
In \cref{fractional:lem:short-realizer-comparison} we show that a subgraph~$H_Q$ of~$G-B$ with at most~$C_r|X_Q|\le C_rD_rM$ vertices suffices.
An order of width~$w$ at radius~$2r$ in~$H_Q$ gives an order of width at most~$\beta_rw$ at radius~$r$ in the torso on~$X_Q$.
Here~$D_r$ bounds the increase in size when taking the closure, and~$C_r$ bounds the number of vertices needed in~$H_Q$ per vertex of that closure.
Both factors are polynomially bounded in~$r$.
For~$k>1$ we apply the induction hypothesis for~$k-1$ to~$H_Q$.
Throughout the induction, each graph to which we apply the hypothesis is a subgraph of the original graph~$G$, so the same expansion bound~$c(s+1)^d$ holds at every depth~$s$.
The short torso~$T_\ell(A)$ serves only to divide the current core, and its own expansion bound enters the separator estimate below.

If~$B$ is empty, the order on~$G-B$ already orders all of~$G$.
Otherwise we start the next round with the same~$k$, taking~$B$ as the current core and keeping the order just constructed outside it.
If~$|B|>M$, we divide~$T_\ell(B)$ into pieces as before and close their separating set in~$G$ to obtain the next core.
If~$|B|\le M$, we take the separating set to be empty, so this last round leaves an empty core and gives an order of all of~$G$.

\paragraph{How many rounds are needed?}
To bound the size of the next core~$B$, we need small balanced separators in~$T_\ell(A)$ and its subgraphs.
Using the bounded projections onto~$A$, we adapt the counting argument of Har-Peled and Quanrud~\cite[Section~3.3]{HarPeledQuanrud} to bound the depth-$s$ minor density of~$T_\ell(A)$ by~$K_\ell(s+1)^{d+1}$, where~$K_\ell$ is polynomially bounded in~$\ell$.
Dvo\v r\'ak and Norin observed that the separator theorem of Plotkin, Rao, and Smith gives strongly sublinear separators under such an expansion bound~\cite{DvorakNorin,PlotkinRaoSmith}.
In \cref{fractional:lem:short-quantitative-separator} we show that every $m$-vertex subgraph of~$T_\ell(A)$ has a balanced separator of size~$\mathcal O_d(K_\ell m^{1-\delta})$, with~$\delta=1/(2d+5)$.
The linear dependence on~$K_\ell$ lets us control the total size of the separators even after taking their closure.
For sufficiently large~$M$ this gives~$|B|\le |A|/M^{\delta/2}$.
Thus there are only~$\mathcal O(\ln n/\ln M)$ rounds, each adding at most~$\beta_r$ to the width once the local widths are accounted for.

For~$k=1$ we can choose~$M$ polynomially bounded in~$r$, so the size of each closure bounds its local width and the number of rounds gives the factor~$\ln n$.
For~$k>1$, increasing~$M$ reduces the number of rounds but increases the cost of ordering~$H_Q$.
The induction hypothesis gives a factor~$(\ln |V(H_Q)|)^{1/(k-1)}$ in the local width.
Writing~$N=\ln n$, we choose~$\ln M$ on the scale of~$N^{1-1/k}$, up to the threshold needed for the core to shrink and the cap~$M\le n$.
This balances the two contributions, since both~$(N^{1-1/k})^{1/(k-1)}$ and~$N/N^{1-1/k}$ equal~$N^{1/k}$.
Keeping track of the factors depending on~$r$ through the induction gives an order whose width is at most
\[
   \exp(Ck^2)r^{Ck}(\ln |V(G)|)^{1/k}
\]
for each integer~$k\ge1$, with~$C$ depending only on~$c,d$.

\paragraph{From a width bound to a weighted moment bound.}
We now have an order of the whole graph whose largest reachability count grows only as~$(\ln n)^{1/k}$ for fixed~$r$ and~$k$.
Our next goal is the weighted bound~\eqref{eq:weighted-order-goal}, which is independent of~$n$.
For convenience, we repeat it here after taking the $p$th root of both sides.
Given vertex weights~$w$ of total one and an exponent~$p\ge1$, we seek an order~$L$ for which
\[
  \left(\sum_{v\in V(G)} w(v)s_r(G,L,v)^p\right)^{1/p}
  \le U_k(r)p^{2/k}.
\]

A few vertices may have large counts, provided their contribution to this sum is small.
We first consider the case where all vertices have the same weight and the graph has bounded maximum degree.
To use the width bound without a factor depending on~$n$, we apply it separately to components of size at most~$M$, where~$M$ may depend on~$r$, $p$, the degree bound, and the expansion bound.
We obtain these components by repeatedly removing a balanced separator from any component of~$G$ that still has more than~$M$ vertices.
We place the union~$S$ of all the separators first in the order and then order each component of~$G-S$ using the width bound just proved.
For a vertex at distance greater than~$r$ from~$S$, every path of length at most~$r$ stays in its component, so the bound applies with~$\ln M$ in place of~$\ln n$.
To choose~$M$, let~$\nu_r=\Delta^{r+1}$, an upper bound on the size of every $r$-neighborhood.
At most~$\nu_r|S|$ vertices lie within distance~$r$ of~$S$, and each has reachability count at most~$\nu_r$.
Since each vertex has weight~$1/n$, these vertices contribute at most~$\nu_r^{p+1}|S|/n$ to the average of the $p$th powers.
Since each $m$-vertex component has a balanced separator of size at most~$a m^{1-\delta}$, we can split~$G$ into pieces of size at most~$M$ by removing at most a fraction~$C/M^\delta$ of its vertices.
Here~$C$ and~$\delta$ depend only on the expansion bound.
Thus~$|S|$ may grow with~$n$, while the contribution to the average is at most~$C\nu_r^{p+1}/M^\delta$ for every~$n$.
Taking~$M=\lceil(C\nu_r^{p+1})^{1/\delta}\rceil$ makes this contribution at most one and gives~$\ln M=\mathcal O_{c,d}(pr\ln\Delta)$.

For arbitrary degrees, let~$X$ be the radius-$r$ closure of the vertices of degree greater than a threshold~$\Delta$.
When~$X$ is nonempty, the expansion bound on~$G$ and the bound~$\beta_r$ on projections from outside~$X$ give a polynomial bound on~$\nabla_{r-1}(T_r(X))$ that depends only on~$c,d$ and~$r$.
The general exponential bound on the strong $r$-coloring number uses only~$r$ and this density, so it gives a width bound~$E_r$ independent of~$n$, but~$E_r$ can grow as~$\exp(\mathcal O_{c,d}(r\ln r))$.
Placing~$X$ first in this order gives the same upper bound on the counts at its vertices, since every witnessing path of length at most~$r$ between vertices of~$X$ compresses to a witnessing path of at most~$r$ edges in~$T_r(X)$.
The sum of the degrees is at most~$2cn$, so there are at most~$2cn/\Delta$ seeds, and taking their closure increases their number by a factor of at most~$D_r$.
Choosing~$\Delta=\lceil 2cD_rE_r^p\rceil$ therefore gives~$|X|/n\le 1/E_r^p$, so the vertices of~$X$ contribute at most one to the average of the $p$th powers.
We apply the bounded-degree estimate to~$G-X$, whose maximum degree is at most~$\Delta$.
Only~$\ln\Delta=\mathcal O_{c,d}(pr\ln r)$ enters that estimate, and each vertex outside~$X$ can strongly~$r$-reach at most~$\beta_r$ additional endpoints in~$X$.

For arbitrary weights, we process the distinct positive weights from largest to smallest.
At level~$\theta$, we keep all the blocks from the previous closure and add each vertex of original weight~$\theta$ still outside it as a new seed.
We then close the enlarged set again, which may bring in vertices of smaller original weight before we reach their own level.
We assign each vertex~$v$ the weight~$\rho(v)$ of the level at which it first enters the closure.
Thus a seed entering at its own level keeps its original weight, while a lighter vertex brought in by the closure receives the higher weight of the current level.
At every threshold, the number of vertices of raised weight at least~$\theta$ is at most~$D_r$ times the number of vertices of original weight at least~$\theta$.
Multiplying each count by the gap to the next lower weight (or to zero at the last level) and summing gives~$\sum_v\rho(v)\le D_r\sum_vw(v)=D_r$.
Within each new level the raised weights are equal.
We apply the equal-weight estimate to order its exact weighted torso in the graph left after removing the earlier levels.
This accounts for short paths that leave the level and return through vertices of later levels.
We list the levels in decreasing order of raised weight and append any vertices still of weight zero.
At each positive level the union of the earlier levels is a single closure, so every vertex of the current level can strongly~$r$-reach at most~$\beta_r$ additional endpoints in that union.
After taking the $p$th root, the extra weight costs at most a factor~$D_r^{1/p}$, which we absorb into the polynomial~$U_k(r)$ in~\eqref{eq:weighted-order-goal}.
This completes the outline of the proof of \cref{thm:weighted-order-moments}.

In \cref{sec:computing-distributions} we use the same estimate to construct the distribution of the random-order characterization explicitly, using the multiplicative weights method of Freund and Schapire~\cite{FreundSchapire1999}.
In each round we find an order for the current weights and then increase the weight of each vertex according to its reachability count in that order.
Choosing an entry of the resulting list uniformly at random gives every vertex the desired expected count up to a constant factor.
For fixed parameters we can compute lists of orders and deletion sets in deterministic polynomial time.

\subsection{From random partitions to neighborhood covers}

To construct the cover in \cref{covers-quadratic:thm:main}, we first partition the graph so that the cluster containing a fixed vertex has a good chance of padding its $r$-neighborhood and we prove the following lemma, which may be of independent interest.

\begin{restatable}{lemma}{PaddedPartitionTheorem}
\label{intro:prop:padded-partition}
Fix~$c\ge1$ and~$d\ge0$.
There is a constant~$C$ depending only on~$c,d$ such that the following holds.
Let~$G$ have expansion bounded by~$f_{c,d}$ and maximum degree at most~$\Delta$, and put~$u=\ln\Delta$.
For every integer~$r\ge1$ there is a random partition of~$V(G)$ into clusters of radius at most~$Cr^2u$.
For each fixed vertex, the probability that its entire $r$-neighborhood lies in one cluster is at least~$9/16$.
\end{restatable}

Dvo\v r\'ak introduced thin systems of overlays~\cite{DvorakThinOverlays} to extend Baker's technique for designing polynomial-time approximation schemes on planar graphs~\cite{Baker1994}.
His result for subgraph-closed classes of bounded maximum degree with strongly sublinear separators gives the starting point for our partition~\cite[Corollary~5.22]{DvorakThinOverlays}.
For any integers~$r,k\ge1$, his construction gives a finite family of overlays, each consisting of copies of connected induced subgraphs whose size is bounded in terms of~$r$, $k$, the maximum degree bound~$\Delta$, and the separator bound for the class.
For fixed~$r$ and~$\Delta$, the size of an $r$-neighborhood is already bounded, since at most~$\Delta^i$ vertices lie at distance~$i$ from its center.

\input{figures/intro-overlays}

In every overlay and for every vertex~$v$, at least one of its connected induced subgraphs contains the entire neighborhood~$N_r[v]$.
What makes the family thin is that, in a uniformly chosen overlay, the expected number of copies of each fixed vertex is at most~$1+1/k$.
\Cref{fig:intro-overlays} illustrates these two properties on a path.

For the given radius~$r$, we take a system of overlays from Dvo\v r\'ak's construction with~$k=4$ and choose an overlay uniformly at random from this system.
Each fixed vertex~$v$ has at least one copy, and its expected number of copies is at most~$5/4$, so it has exactly one copy with probability at least~$3/4$.
Fix a numbering of the subgraphs in each overlay before sampling.
Once the overlay is chosen, assign each vertex~$w$ to the first subgraph containing~$N_r[w]$ and split each group of vertices with the same assignment into connected components.
Suppose~$v$ has just one copy in the chosen overlay, and let~$H$ be the unique subgraph containing~$v$.
For every~$w\in N_r[v]$, we have~$v\in N_r[w]$, so any subgraph containing~$N_r[w]$ must contain~$v$.
At least one such subgraph exists, and the only possibility is~$H$.
Thus all vertices of~$N_r[v]$ are assigned to~$H$, and they stay in one part because~$N_r[v]$ is connected.
We then split each piece into clusters of small radius using the random shifts of Miller, Peng, and Xu~\cite{MillerPengXu}.
Conditional on the neighborhood surviving the first step, it survives the second with probability at least~$3/4$.
This gives a padding probability of at least~$9/16$.
\Cref{fig:intro-overlay-partition} illustrates the two steps.

\input{figures/intro-overlay-partition}

In a single partition, the cluster containing~$v$ pads~$N_r[v]$ precisely when it contains that entire neighborhood.
A partition may therefore pad some $r$-neighborhoods and cut others.
We run the partition construction~$m$ times on the same graph, choosing the overlay and the random shifts afresh and independently in each run.
For each fixed vertex~$v$, each run pads~$N_r[v]$ with probability at least~$9/16$.
As the runs are independent and~$9/16>1/2$, the probability that fewer than half of them pad~$N_r[v]$ decreases exponentially with~$m$.
For sufficiently large~$m$, this probability is less than~$1/|V(G)|$ for each~$v$, so by the union bound there is a choice of partitions that pads every $r$-neighborhood at least~$m/2$ times.
Taking all their clusters then gives an $r$-neighborhood cover, but its multiplicity can be as large as~$m$.

To reduce the multiplicity while keeping every $r$-neighborhood padded, we use a splitting lemma of Bollob\'as, Pritchard, Rothvoss, and Scott~\cite[Proposition~12]{BollobasEtAlCoverDecomposition}.
They studied how to divide a family of sets into as many subfamilies as possible, each of which still covers every point.
Their lemma splits the family in two so that, at each point, each half contains close to half the sets covering that point.
In our application, the split balances two counts at each vertex~$v$, namely the number of cluster copies containing~$v$ and the number containing all of~$N_r[v]$.
We keep one subfamily and repeat, stopping once the multiplicity is small while every $r$-neighborhood is still padded.
Each surviving cluster keeps its original vertex set and hence its radius.

For fixed~$c,d,r,\Delta$, we can sample the partition and compute the cover in expected time~$f(c,d,r,\Delta)n^{\mathcal O(1)}$ for a computable function~$f$ and~$n=|V(G)|$.

\subsection{From a cover to a single order}

Every $r$-neighborhood now lies in a cluster.
A short path may enter many other clusters before it ends, so we still need to control which of their vertices can become earlier endpoints.
We enlarge each cluster to bound the number of its vertices that a short path from outside can reach on first entering it.
To control the overlap, give each vertex a nonnegative price and count its price once for each enlarged cluster containing it.
To bound the total price, we use an order in which the vertices with large reachability counts carry little weight altogether.
This lets us choose the enlargements so that counting vertices repeatedly increases the total price by at most a factor polynomial in~$r$ and~$\ln\Delta$.
Minimax gives a distribution for each cluster from which we can sample its enlargement independently, with small expected multiplicity at each vertex.
For a suitable polynomial bound, the probability that a given vertex belongs to too many enlargements is small, and only nearby vertices can be affected by the same choice.
The Lov\'asz local lemma then gives positive probability that every vertex meets the bound at once.
The intersection graph of the enlarged clusters has bounded degeneracy, so we can order the clusters so that each meets few earlier ones.
We assign each vertex to the first cluster containing it and order the vertices assigned to each cluster by its local torso order.
Fix a cluster that pads~$N_r[v]$.
It contains~$v$, so it occurs at or after the cluster to which~$v$ is assigned.
Every endpoint strongly~$r$-reachable from~$v$ lies in this padding cluster, so only the few earlier clusters meeting it can contain endpoints assigned to earlier groups.
A path witnessing strong reachability to an endpoint in an earlier group must stop when it first enters that group's cluster.
The projection bound controls the number of such endpoints, and a local torso order controls the endpoints in the group of~$v$.
Together these bounds give the order promised by \cref{degree:thm:bounded-degree-main}.
\medskip

We can construct a witnessing order in expected time~$f(c,d,r,\Delta)n^{\mathcal O(1)}$.
\medskip

To prove \cref{degree:thm:topological-polynomial-strong}, we apply the bounded-degree result to suitable subgraphs associated with the bags of a tree decomposition.
A \emph{tree decomposition} assigns a nonempty vertex set, called a \emph{bag}, to each node of a tree.
The bags containing any one vertex form a nonempty subtree, and every edge has both ends in a common bag.
The \emph{treewidth} of a graph is the minimum, over all its tree decompositions, of the largest bag size minus one.
The intersection of two neighboring bags is their \emph{adhesion set}, and the \emph{adhesion} of the decomposition is the largest size of such an intersection, or zero for a single bag.
The \emph{ordinary torso} of a bag is the graph induced by that bag with each of its adhesion sets completed to a clique.
The structure theorem of Grohe and Marx, in the quantitative form of Erde and Wei\ss auer, gives a decomposition with small adhesion sets in which each ordinary torso either excludes a fixed clique minor or has bounded degree after a few vertices are removed~\cite{ErdeWeissauer,GroheMarx}.
In the first case we use the linear bound on strong coloring numbers for graphs excluding a clique minor~\cite{VanDenHeuvelEtAl2017}.
In the second case we put the exceptional vertices first and realize the necessary short paths in a bounded-degree subgraph of the original graph, where the polynomial expansion bound still holds.
We combine the bag orders from the root down using the ordering argument given in our survey~\cite[Theorem~4.2]{SiebertzSurvey}.
The resulting algorithm has expected running time~$f(c,d,r,h)n^{g(h)}$ for computable functions~$f,g$.

\subsection{Related work}\label{sec:related-work}

\paragraph{Vertex orders and expansion.}
Vertex orders based on short paths appeared in Ramsey theory~\cite{ChenSchelpRamsey}, coloring games~\cite{KiersteadCompetitive,KiersteadTrotterOriented,KiersteadTrotterPlanar}, and graph packing~\cite{KiersteadKostochkaPacking}.
When paths can have any length, the strong coloring number equals the treewidth plus one, and the weak coloring number equals the treedepth~\cite{SparsityLectures,SiebertzSurvey,VanDenHeuvelEtAl2017}.
A class is \emph{nowhere dense} if for each depth~$s$ some clique is excluded as a depth-$s$ minor of every graph in the class~\cite{NesetrilOssonaDeMendez2011}.
On classes closed under taking subgraphs, this is equivalent to~$\nabla_s(G)\le n^\varepsilon$ for every fixed depth~$s$, every~$\varepsilon>0$, and all sufficiently large~$n$-vertex graphs in the class~\cite{NesetrilOssonaDeMendez2011}.
Zhu's comparison of the coloring numbers and minor densities at fixed radii gives the same characterization using~$\operatorname{wcol}_r(G)$~\cite{Zhu2009}.

For classes closed under taking subgraphs, Dvo\v r\'ak and Norin characterized polynomial expansion by the existence of strongly sublinear balanced separators~\cite{DvorakNorin}.
Joret and Wood asked how the growth rates of the coloring numbers and the minor densities are related~\cite[Problem~9]{EsperetRaymond2018}.
Norin showed that polynomial strong coloring numbers imply polynomial expansion~\cite[Observation~10]{EsperetRaymond2018}.
The converse is also discussed by Joret and Micek~\cite{JoretMicekWeak} and in work on shallow brambles~\cite{ShallowBrambles}.
For the weak coloring numbers, Grohe, Kreutzer, Rabinovich, Siebertz, and Stavropoulos constructed a class of linear expansion with superpolynomial growth~\cite{GroheEtAlColoringCovering}.
A related quantitative question asks for a polynomial bound on~$\scol_r(G)$ in terms of~$r$, the maximum degree, and the density at the single depth~$r$~\cite[Problem~3.20 in the full version]{SiebertzSurvey}.

\paragraph{Deleting vertices.}
Our deletion result belongs to the theory of \emph{fractional fragility} introduced by Dvo\v r\'ak~\cite{DvorakFragility2016}.
One asks how rarely each vertex can be deleted while a chosen graph parameter stays bounded in every graph that remains.
Dvo\v r\'ak and Sereni studied the dependence on the deletion probability~\cite{DvorakSereniFragility}.

\paragraph{Excluded graphs and uniform orders.}
Van den Heuvel, Ossona de Mendez, Quiroz, Rabinovich, and Siebertz proved that excluding a fixed minor gives a linear bound on the strong coloring number in~$r$~\cite{VanDenHeuvelEtAl2017}.
When a fixed graph is excluded as a topological minor, Kreutzer, Pilipczuk, Rabinovich, and Siebertz constructed one order for all radii that gives a bound of the form~$(1+\gamma r)^r$, with~$\gamma$ depending only on the excluded graph~\cite{KreutzerEtAl2016}.
Van den Heuvel and Kierstead studied such uniform orders more generally~\cite{UniformOrderings}, and we discuss these orders in our survey~\cite{SiebertzSurvey}.

Bounds for particular classes include results on grids~\cite{MicekUeckerdtGrids}, geometric intersection graphs~\cite{DaviesSpheres,DvorakEtAlIntersection,DvorakMcCartyNorinGeometry,NederlofEtAlCoins}, and minor-closed classes~\cite{DujmovicGridMinor,HodorEtAlCenteredWeak,HodorEtAlMinorWeak,JoretMicekWeak,VanDenHeuvelWoodImproper}.
A related question concerns~$p$-centered colorings.
In such a coloring, every connected subgraph either uses more than~$p$ colors or contains a color that occurs exactly once.
They use polynomially many colors on classes excluding a fixed minor or topological minor~\cite{DebskiCentered,PilipczukSiebertzCentered2021}, while on some classes of polynomial expansion they require superpolynomially many~\cite{DuboisCenteredLower}.

\paragraph{Partitions and neighborhood covers.}
Awerbuch and Peleg developed sparse covers for distributed networks~\cite{AwerbuchPelegPartitions}, and Awerbuch, Berger, Cowen, and Peleg gave a near-linear-time construction~\cite{AwerbuchBergerCowenPelegCovers}.
Busch, LaFortune, and Tirthapura obtained covers for planar graphs and classes excluding a fixed minor, with applications to routing~\cite{BuschLaFortuneTirthapuraCovers}.
Filtser used covers in metric embeddings~\cite{FiltserMinorFreeCovers}, and Conroy and Filtser used them to construct random partitions that keep a given $r$-neighborhood in one part with high probability~\cite{ConroyFiltserPadded}.
Our construction combines Dvo\v r\'ak's thin overlays~\cite{DvorakThinOverlays} with the random shifts of Miller, Peng, and Xu~\cite{MillerPengXu}.
To choose a cover from the resulting partitions, we use the Lov\'asz local lemma of Erd\H os and Lov\'asz~\cite{AlonSpencer2016,ErdosLovasz1975} in a repeated halving argument related to work on cover decomposition~\cite{BollobasEtAlCoverDecomposition}.

Weak reachability gives an order-based construction of covers~\cite{GroheEtAlColoringCovering,GroheKreutzerSiebertz2017}.
For each vertex~$u$, take the cluster of vertices that weakly~$2r$-reach~$u$.
An $r$-neighborhood lies in the cluster of its earliest vertex, since the path through the center of the neighborhood has length at most~$2r$.
Every vertex on a witnessing path to~$u$ also weakly~$2r$-reaches~$u$, so the entire path lies in the cluster and its radius about~$u$ is at most~$2r$.
With an optimal order the multiplicity is at most~$\operatorname{wcol}_{2r}(G)$.
Grohe, Kreutzer, Rabinovich, Siebertz, and Stavropoulos characterized nowhere dense classes closed under taking subgraphs by the existence of sparse covers~\cite{GroheEtAlColoringCovering}.
Covers play a role in first-order model checking on such classes~\cite{GroheKreutzerSiebertz2013,GroheKreutzerSiebertz2017,SiebertzThesis2016} and on structurally nowhere dense and monadically stable classes~\cite{DreierEtAlStableCovers,DreierMaehlmannSiebertz}.

\paragraph{Applications of generalized coloring numbers.}
Applications include distance domination and independence~\cite{DvorakDomination2013,DvorakPacking2019,FabianskiEtAlProgressive}, including distributed algorithms~\cite{AmiriEtAlDistributedDomination,KublenzEtAlConstantRound}.
Orders and the decompositions obtained from them also give kernels for domination and packing~\cite{AhnKimKwonKernels,DrangeEtAl2016,EibenEtAlLossy,EickmeyerEtAl2017,EinarsonReidlKernels,KreutzerRabinovichSiebertz2019,PilipczukSiebertzIndependence2021,SiebertzLossy}, and algorithms for reconfiguration and subgraph hitting~\cite{DvorakHitting,SiebertzReconfiguration}.
They have been used to count induced subgraphs and patterns with distance constraints~\cite{LokshtanovEtAlPatterns,ReidlSullivanCounting}, to count neighborhoods and types~\cite{BeaudouEtAlProfiles,JoretRambaudNeighborhood,PilipczukSiebertzTorunczykTypes,ReidlNeighborhood2019}, and in first-order model checking and query enumeration~\cite{DreierMaehlmannSiebertz,DvorakKralThomas,EickmeyerEtAlOrdered,GroheKreutzerSiebertz2017,KazanaSegoufin,HeuvelEtAlSuccessor}.

In structural graph theory, generalized coloring numbers have been used for exact-distance colorings~\cite{ExactDistanceColoring}, graph powers~\cite{BrianskiEtAlPowers,CortesSubchromatic,GraphPowerColoring,KimKimKwonRainbow,KwonEtAlRankwidth,ClusteringPowers,SokolowskiHalfGraphs}, poset dimension and boxicity~\cite{EsperetWiechertBoxicity,JoretEtAlNowhereDimension,JoretMicekWiechertDimension}, and neighborhood discrepancy~\cite{GroblerEtAl2024}.
They also connect to twin-width~\cite{DreierEtAlTwinWidth} and have extensions to directed graphs~\cite{KreutzerEtAlDirectedDom,KreutzerEtAlSparseDigraphs,LiNesetrilYangDirected,YangDirected}.
Hickingbotham related strong coloring numbers to Toru\'nczyk's bounded-speed version of the graph-searching game of Seymour and Thomas~\cite{HickingbothamCopWidth,SeymourThomasSearching,TorunczykFlipWidth}.

\paragraph{Computing vertex orders.}
At radius one, we can find an optimal order by repeatedly placing a vertex of minimum degree last, as shown by Matula and independently by Finck and Sachs~\cite{FinckSachs,MatulaMinMax}.
Matula, Marble, and Isaacson described this smallest-last algorithm, and Matula and Beck gave a linear-time implementation~\cite{MatulaBeck,MatulaMarbleIsaacson}.
Kierstead and Yang already gave methods for constructing orders when they introduced the generalized coloring numbers~\cite{KiersteadYang}.
At larger radii, even deciding whether an order of a given quality exists can be hard.
Grohe, Kreutzer, Rabinovich, Siebertz, and Stavropoulos proved NP-hardness for the weak coloring number at every fixed radius~$r\ge3$~\cite{GroheEtAlColoringCovering}.
Breen-McKay, Lavallee, and Sullivan showed that for both the strong and the weak coloring number the problem is NP-hard at every fixed radius~$r\ge2$, even for a fixed target value, and gave a greedy approximation algorithm for both numbers~\cite{BreenMcKayHardness}.
Writing~$s=\scol_r(G)$, Lokshtanov, Panolan, Saurabh, Xue, and Zehavi found an order in which each vertex strongly~$r$-reaches at most~$s^{\mathcal O(r)}$ vertices, in time~$s^{\mathcal O(r)}|V(G)|$~\cite[Theorem~4]{LokshtanovEtAlPatterns}.

Dvo\v r\'ak approached the problem through admissibility, which he could approximate within a factor of~$r$ in polynomial time and compute exactly in polynomial time for fixed radius and target value~\cite{DvorakDomination2013}.
On classes of bounded expansion, his algorithm finds an order of minimum~$r$-admissibility in linear time for fixed~$r$, using the data structure of Dvo\v r\'ak, Kr\'al', and Thomas~\cite{DvorakDomination2013,DvorakKralThomas}.
For radii two and three, Awofeso, Greaves, Lachish, and Reidl gave practical exact algorithms for admissibility on arbitrary graphs, with running time linear in the input size for each fixed target value~\cite{AwofesoAdmissibilityTwo,AwofesoAdmissibilityThree}.

For planar graphs, the study of orders at radius two goes back to Chen and Schelp's work on arrangeability~\cite{ChenSchelpRamsey}.
Kierstead and Trotter brought the upper bound on~$\scol_2$ down to ten and constructed a planar graph for which eight is necessary~\cite{KiersteadTrotterPlanar}.
Kierstead, Mohar, \v Spacapan, Yang, and Zhu improved the upper bound to nine~\cite{KiersteadEtAlPlanarTwo}, and Dvo\v r\'ak, Kabela, and Kaiser proved the matching upper bound of eight~\cite{DvorakKabelaKaiser}.
For bounds at all radii, Nederlof, Pilipczuk, and W\k{e}grzycki ordered the vertices of a planar graph by the radii of the disks in a circle packing~\cite{NederlofEtAlCoins}.
Van den Heuvel, Ossona de Mendez, Quiroz, Rabinovich, and Siebertz constructed orders that work at every radius for graphs excluding a fixed minor~\cite{VanDenHeuvelEtAl2017}.
Kreutzer, Pilipczuk, Rabinovich, and Siebertz gave a polynomial-time construction for graphs excluding a fixed topological minor~\cite{KreutzerEtAl2016}.
For general graphs, van den Heuvel and Kierstead showed how to compute in polynomial time a single order with guarantees at all radii, and our survey gives another construction through admissibility~\cite{SiebertzSurvey,UniformOrderings}.

Another way to find orders uses Ne\v set\v ril and Ossona de Mendez's \emph{transitive fraternal augmentations}~\cite{GradII}.
Yang used augmentations to give constructive bounds on the strong coloring numbers, and Reidl introduced a version that keeps track of path lengths~\mbox{\cite{ReidlThesis,YangDirected}}.
Using augmentations, Grohe, Kreutzer, and Siebertz computed orders witnessing \mbox{$\operatorname{wcol}_r(G)\le n^\varepsilon$} in time~$\mathcal O(n^{1+\varepsilon})$ on nowhere dense classes, for fixed~$r$ and~$\varepsilon>0$ and all sufficiently large~$n$~\cite{GroheKreutzerSiebertz2013,GroheKreutzerSiebertz2017,SiebertzThesis2016}.
On classes of bounded expansion, Akhoondian Amiri, Ossona de Mendez, Rabinovich, and Siebertz showed how Ne\v set\v ril and Ossona de Mendez's distributed algorithm gives weak coloring orders in~$\mathcal O(r^2\ln n)$ communication rounds~\cite{AmiriEtAlDistributedDomination,DistributedLowTreedepth}.
Pilipczuk, Siebertz, and Toru\'nczyk gave a parallel algorithm for computing such orders on classes with a computable expansion bound~\cite{PilipczukSiebertzTorunczykCircuits2018}.
Nadara, Pilipczuk, Rabinovich, Reidl, and Siebertz compared several ways to find orders in practice, and Dobler, Sorge, and Villedieu improved these heuristics by using exact search to complete or revise parts of an order~\cite{DoblerHeuristics,NadaraEtAlUQW}.

\subsection{Organization of the paper}

In \cref{chap:fractional}, we develop the projection closures and torso bounds needed to control short paths through a prescribed set.
We use these tools in \cref{sec:local-orders} to construct orders whose width has only a small dependence on the number of vertices.
In \cref{sec:local-moments}, we turn this bound into the weighted moment estimate that completes the proofs of the random-order and random-deletion characterizations outlined above.
\Cref{sec:computing-distributions} explains how to compute the distributions.

We then turn to finding a single order of polynomial width.
In \cref{chap:covers-quadratic}, we construct random partitions and neighborhood covers.
\Cref{sec:degree-enlargement} shows how to enlarge the cover members while controlling their projections and overlap, and \cref{chap:degree} uses these enlargements to construct an order for graphs of bounded degree.
Finally, in \cref{sec:topological-minors} we extend this result to classes of polynomial expansion that exclude a fixed topological minor.

%% file: figures/strong-path.tex
% !TEX root = ../main.tex
\begin{figure}[htbp]
\centering
\begin{tikzpicture}[manuscript illustration,
  vertex/.style={circle,draw,minimum size=6.6mm,inner sep=1pt},
  reachable/.style={fill=blue!16},
  source/.style={fill=orange!24},
  used/.style={draw=blue!65!black,line width=1.05pt}]
\foreach \height/\panel/\zfill in {0/Strong reachability/white,-2.50/Weak reachability/blue!16}{
  \begin{scope}[yshift=\height cm]
    \node[anchor=west,font=\small\bfseries] at (-.45,1.0) {\panel};
    \foreach \i/\name/\fillcolor in {0/z/\zfill,1/u/blue!16,2/w/blue!16,3/v/orange!24,4/x/white}{
      \node[vertex,fill=\fillcolor] (\name) at (1.55*\i,0) {$\name$};
    }
    \draw[edge] (z) to[bend left=24] (w);
    \ifdim\height pt<0pt
      \draw[used] (z) to[bend left=24] (w);
    \fi
    \draw[used] (u) to[bend right=21] (x);
    \draw[used] (w)--(v)--(x);
    \draw[arr] (0,-.83)--(6.2,-.83) node[right,font=\footnotesize] {order};
  \end{scope}
}
\end{tikzpicture}
\caption{Strong and weak reachability from the orange vertex~$v$ at radius two.
Both figures show the same path with the vertices placed in order from left to right.
Blue vertices are reachable along the highlighted edges.
The path through~$x$ makes~$u$ strongly reachable, since~$x$ comes after~$v$.
The path through~$w$ makes~$z$ only weakly reachable, since~$w$ comes before~$v$ while~$z$ comes first on that path.}
\label{fig:strong-path}
\end{figure}
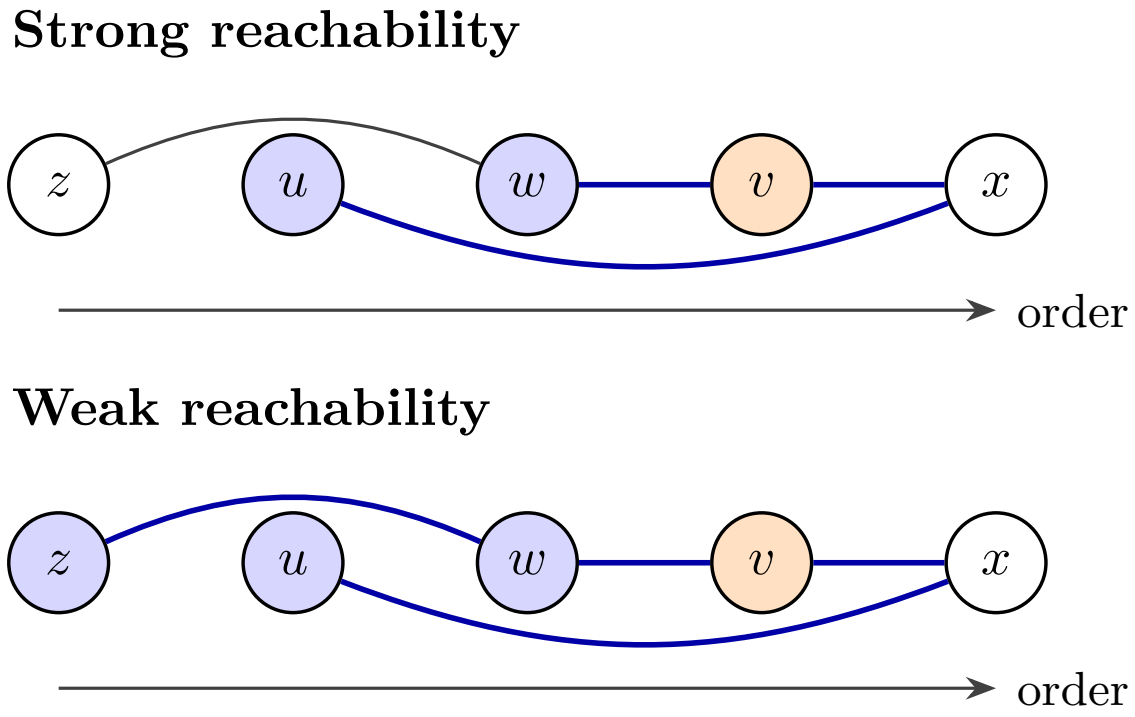

%% file: figures/random-orders-example.tex
% !TEX root = ../main.tex
\begin{figure}[htbp]
\centering
\begin{tikzpicture}[manuscript illustration,
  vertex/.style={circle,draw=black!65,fill=white,minimum size=9mm,inner sep=1pt,font=\footnotesize},
  title/.style={font=\small,align=center}]
  \foreach \offset/\panel/\va/\vb/\vc/\vd/\order in
    {0/1/1/2/2/3/{a<b<c<d},3.5/2/3/1/2/2/{b<c<d<a},7/3/2/3/1/2/{c<d<a<b},10.5/4/2/2/3/1/{d<a<b<c}} {
    \begin{scope}[xshift=\offset cm]
      \node[title] at (.7,1.05) {$\order$};
      \node[vertex] (a\panel) at (0,0) {$a:\va$};
      \node[vertex] (b\panel) at (1.4,0) {$b:\vb$};
      \node[vertex] (c\panel) at (1.4,-1.4) {$c:\vc$};
      \node[vertex] (d\panel) at (0,-1.4) {$d:\vd$};
      \draw[edge] (a\panel) -- (b\panel) -- (c\panel) -- (d\panel) -- (a\panel);
      \foreach \name/\val in {a/\va,b/\vb,c/\vc,d/\vd} {
        \ifnum\val=1
          \node[vertex,fill=blue!15,draw=blue!65!black] at (\name\panel) {$\name:\val$};
        \fi
        \ifnum\val=3
          \node[vertex,fill=orange!25,draw=orange!70!black] at (\name\panel) {$\name:\val$};
        \fi
      }
      \node[note] at (.7,-2.12) {probability $1/4$};
    \end{scope}
  }
  \node[note] at (5.95,-2.9) {At each fixed vertex: $\displaystyle\mathbb E s_1=\frac14(1+2+2+3)=2$.};
\end{tikzpicture}
\caption{A mixture of orders improves on every single order of the cycle.
The number next to each vertex is its strong reachability count at radius one (including the vertex itself).
In each order the first vertex has count one (blue), and the last has count three (orange).
Choosing these four orders with equal probabilities gives expected count two at every vertex, although no order has all counts at most two.}
\label{fig:random-orders-example}
\end{figure}
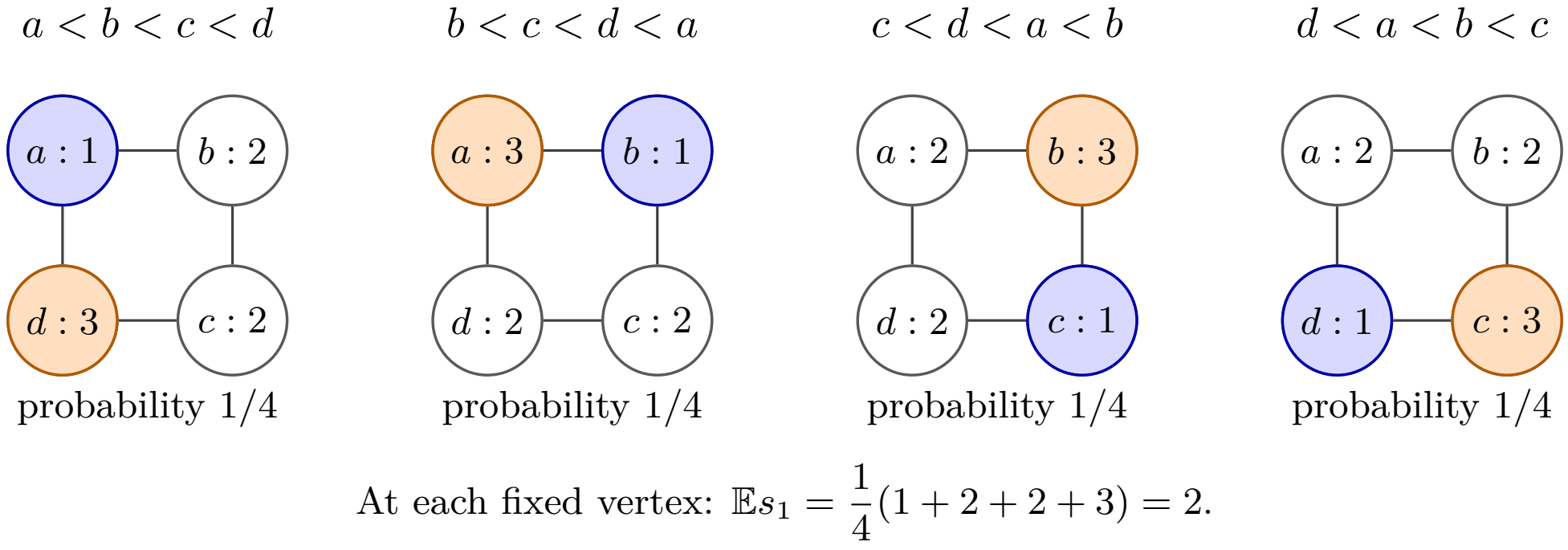

%% file: figures/intro-core-round.tex
% !TEX root = ../main.tex
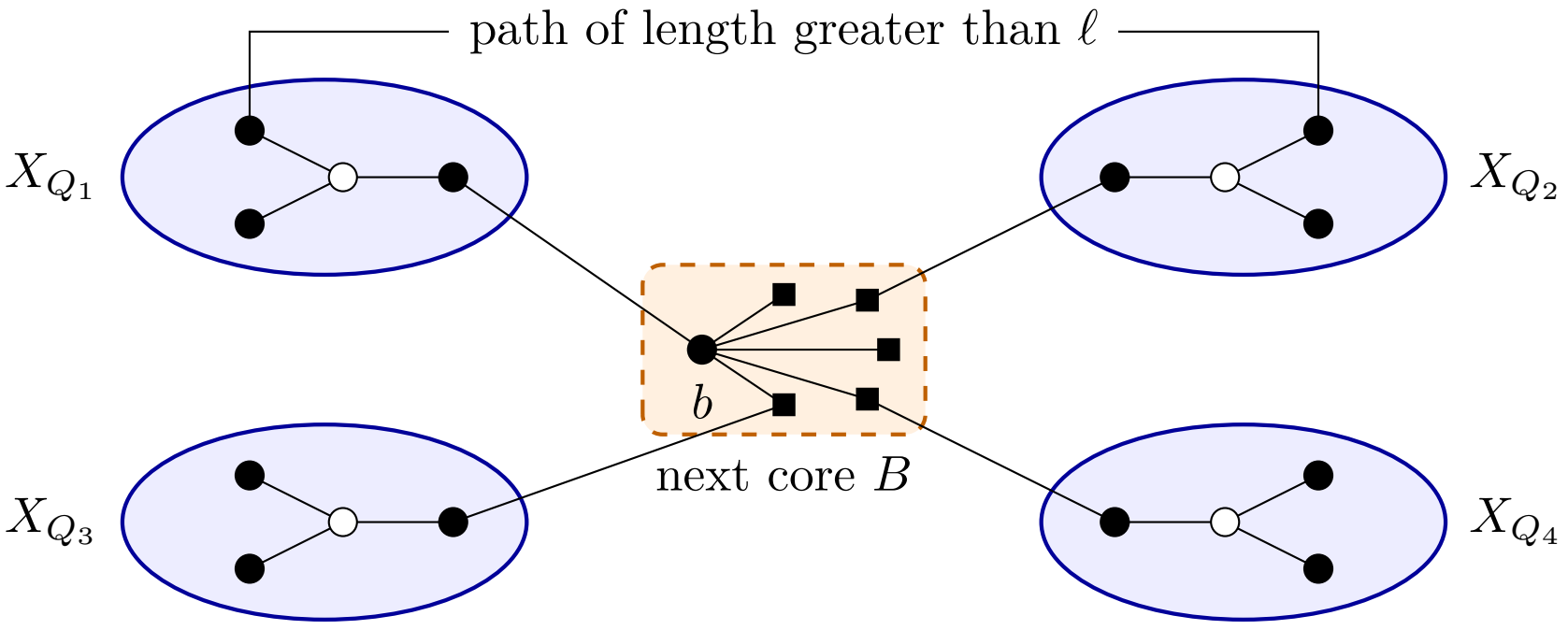
\begin{figure}[H]
\centering
\begin{tikzpicture}[x=1cm,y=1cm,
  closure/.style={draw=blue!60!black,fill=blue!7,thick},
  seed/.style={circle,draw=black,fill=black,inner sep=2pt},
  added/.style={circle,draw=black,fill=white,inner sep=2pt}]
  \path[draw=orange!75!black,fill=orange!12,dashed,thick,rounded corners]
    (-1,-.60) rectangle (1,.60);
  \coordinate (b) at (-.58,0);
  \coordinate (s1) at (0,.39);
  \coordinate (s2) at (.59,.35);
  \coordinate (s3) at (.74,0);
  \coordinate (s4) at (.59,-.35);
  \coordinate (s5) at (0,-.39);
  \foreach \i/\side/\level in {1/-1/1,2/1/1,3/-1/-1,4/1/-1}{
    \begin{scope}[xscale=\side,yscale=\level]
      \path[closure] (3.25,1.22) ellipse (1.43 and .69);
      \coordinate (inner\i) at (2.34,1.22);
      \coordinate (outer\i) at (3.78,1.55);
      \coordinate (third\i) at (3.78,.89);
      \coordinate (extra\i) at (3.12,1.22);
      \draw (inner\i)--(extra\i)--(outer\i) (extra\i)--(third\i);
      \node[seed] at (inner\i) {};
      \node[seed] at (outer\i) {};
      \node[seed] at (third\i) {};
      \node[added] at (extra\i) {};
      \node[font=\small] at (5.18,1.22) {$X_{Q_{\i}}$};
    \end{scope}
  }
  \draw (inner1)--(b) (inner2)--(s2) (inner3)--(s5) (inner4)--(s4);
  \foreach \i in {1,...,5}{
    \draw (b)--(s\i);
    \node[rectangle,draw,fill=black,inner sep=2.1pt] at (s\i) {};
  }
  \node[seed,label=below:{\small $b$}] at (b) {};
  \node[below,font=\small] at (0,-.62) {next core $B$};
  \draw (outer1)--(-3.78,2.25)--(3.78,2.25)--(outer2);
  \node[fill=white,inner xsep=4pt,font=\small] at (0,2.25) {path of length greater than $\ell$};
\end{tikzpicture}
\caption{A round with four pieces, for~$r=1$, $M=4$ and~$\ell=8$.
The black vertices form~$A$, and the five squares form~$S$.
Deleting~$S$ from~$T_\ell(A)$ leaves~$b$ in the upper left piece~$Q_1$.
Closing~$S$ in~$G$ adds~$b$ to the next core~$B$.
In~$G-B$, each piece has three surviving seeds, and closing them adds the open circle in their oval.
The upper two closures are still joined by a long path with all internal vertices outside~$A$, but no $1$-neighborhood in~$G-B$ meets two closures.}
\label{fig:intro-core-round}
\end{figure}

%% file: figures/outside-order-round.tex
% !TEX root = ../main.tex
\begin{figure}[H]
\centering
\begin{tikzpicture}[x=1cm,y=1cm,font=\small,
  core/.style={rounded corners=3pt,draw=orange!80!black,dashed,fill=orange!8},
  block/.style={rounded corners=2pt,draw=blue!65!black,fill=blue!7},
  old/.style={rounded corners=2pt,draw=black!50,fill=black!4}]
  \node[anchor=west,font=\small\bfseries] at (0,2.4) {Start of the round};
  \path[core] (0,1.35) rectangle (4.25,2.05);
  \node at (2.125,1.70) {$s,a_1,a_2,a_3,a_4\in A$};
  \node[font=\footnotesize] at (2.125,1.11) {current core};
  \path[old] (4.85,1.35) rectangle (11.8,2.05);
  \node at (8.325,1.70) {$u\prec x\prec v\prec y\prec w$};
  \node[font=\footnotesize] at (8.325,1.11) {existing order on $G-A$};
  \node[anchor=west,font=\small\bfseries] at (0,.51) {End of the round};
  \path[core] (0,-.55) rectangle (2.15,.17);
  \node at (1.075,-.19) {$s,y\in B$};
  \node[font=\footnotesize] at (1.075,-.84) {set aside};
  \foreach \i/\left/\lab in {1/2.85/{a_1\prec x},2/4.55/{a_2},3/6.00/{a_3},4/7.45/{a_4}}{
    \path[block] (\left,-.55) rectangle (\left+1.23,.17);
    \node at (\left+.615,-.19) {$\lab$};
    \node[font=\footnotesize] at (\left+.615,-.84) {$X_{Q_{\i}}$};
  }
  \path[old] (9.0,-.55) rectangle (11.8,.17);
  \node at (10.4,-.19) {$u\prec v\prec w$};
  \node[font=\footnotesize] at (10.4,-.84) {from the old order};
  \draw[->,semithick] (2.85,-1.23)--(11.8,-1.23)
    node[midway,below,font=\footnotesize] {order on $G-B$, from first to last};
\end{tikzpicture}
\caption{Selected vertices in one round with four pieces, each with a surviving seed~$a_i$.
The diagram shows their relative positions in the two orders.
The new core~$B$ includes the previously ordered vertex~$y$, while~$x$ joins the closure of the first piece.
After the four closure orders come~$u,v,w$, in their old relative order.
The next round starts with this order outside~$B$.}
\label{fig:outside-order-round}
\end{figure}
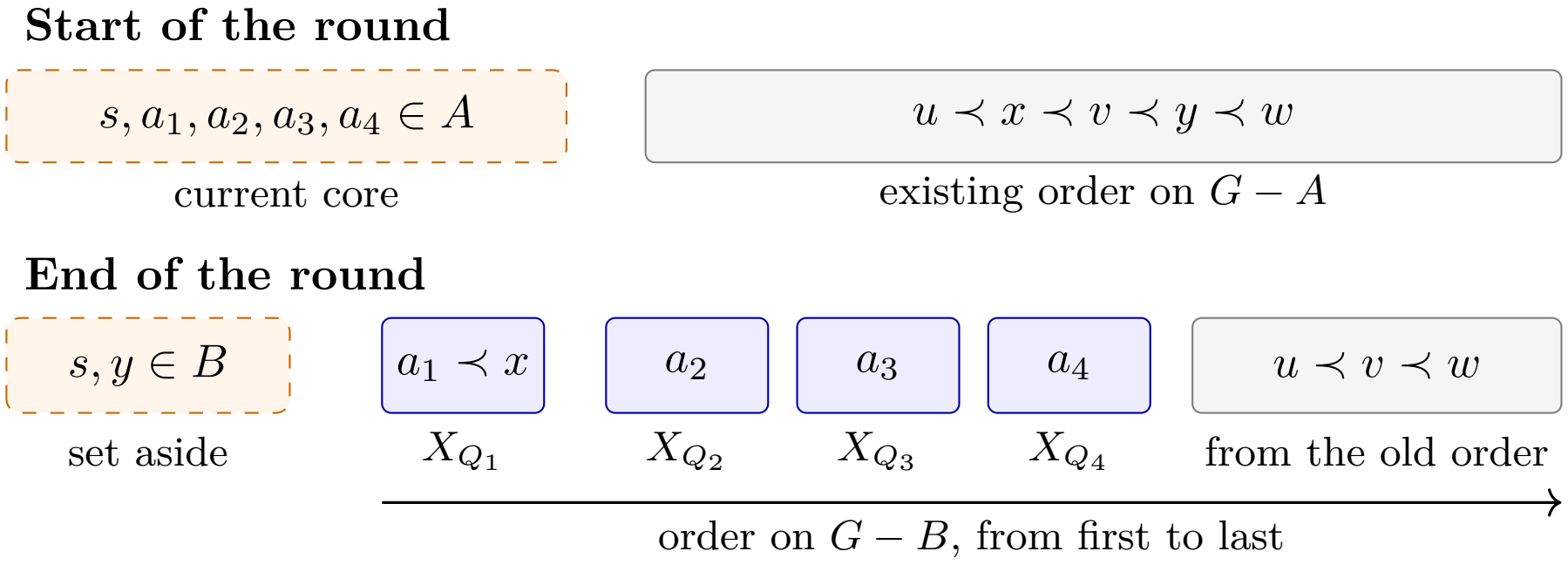

%% file: figures/intro-torso.tex
% !TEX root = ../main.tex
\begin{figure}[htbp]
\centering
\begin{tikzpicture}[manuscript illustration,
  site/.style={circle,draw=blue!65!black,fill=blue!12,minimum size=6mm,inner sep=1pt},
  other/.style={circle,draw=black!60,fill=white,minimum size=3.5mm,inner sep=0pt},
  route/.style={draw=orange!85!black,line width=1.15pt},
  length/.style={fill=white,inner sep=2pt,font=\footnotesize},
  title/.style={font=\small\bfseries,align=center}]
  \foreach \offset/\panel in {0/1,4.6/2,9.2/3}{
    \begin{scope}[xshift=\offset cm]
      \coordinate (a) at (-1.15,1.15);
      \coordinate (b) at (1.15,1.15);
      \coordinate (c) at (1.15,-1.15);
      \coordinate (d) at (-1.15,-1.15);
      \ifnum\panel=1
        \node[title] at (0,2.1) {Ambient graph $F$};
        \node[note] at (0,1.68) {$X=\{a,b,c,d\}$};
        \draw[edge] (a)--(b)--(c)--(d)--cycle;
        \foreach \pos in {.5} {\node[other] at ($(a)!\pos!(b)$) {};}
        \foreach \pos in {.333,.667} {\node[other] at ($(b)!\pos!(c)$) {};}
        \foreach \pos in {.25,.5,.75} {\node[other] at ($(c)!\pos!(d)$) {};}
        \draw[route] (a)--(c);
        \node[other,fill=orange!18,draw=orange!80!black,minimum size=5.5mm] at (0,0) {$p$};
        \node[note] at (0,-1.82) {$\operatorname{Proj}_2^F(p,X)=\{a,c\}$};
      \else\ifnum\panel=2
        \node[title] at (0,2.1) {Weighted torso $\mathcal M_X(F)$};
        \node[note] at (0,1.68) {edge labels are lengths};
        \draw[edge] (a)--node[length] {$2$} (b);
        \draw[edge] (b)--node[length] {$3$} (c);
        \draw[edge] (c)--node[length] {$4$} (d);
        \draw[edge] (d)--node[length] {$1$} (a);
        \draw[route] (a)--node[length] {$2$} (c);
        \node[note] at (0,-1.94) {Shortest excursion\\lengths};
      \else
        \node[title] at (0,2.1) {Short torso $T_2^F(X)$};
        \node[note] at (0,1.68) {unweighted};
        \draw[edge] (b)--(a)--(d);
        \draw[route] (a)--(c);
        \node[note] at (0,-1.94) {Only edges of length\\at most two};
      \fi\fi
      \foreach \v in {a,b,c,d}{\node[site] at (\v) {$\v$};}
    \end{scope}
  }
\end{tikzpicture}
\caption{Projections and the two torsos on the same set~$X$.
Blue vertices belong to~$X$, and white vertices lie outside~$X$.
From the orange vertex~$p$, the two highlighted edges lead directly to~$a$ and~$c$, its only projections onto~$X$ at radius two.
In the middle, paths with internal vertices outside~$X$ become edges labelled by their minimum lengths.
In particular, the orange path~$a,p,c$ becomes an edge of length two.
The graph~$T_2^F(X)$ on the right keeps precisely the torso edges of length at most two and forgets their lengths.
There is no torso edge~$bd$, since every~$b$\,-\,$d$ path has an internal vertex in~$X$.}
\label{fig:intro-torso}
\end{figure}
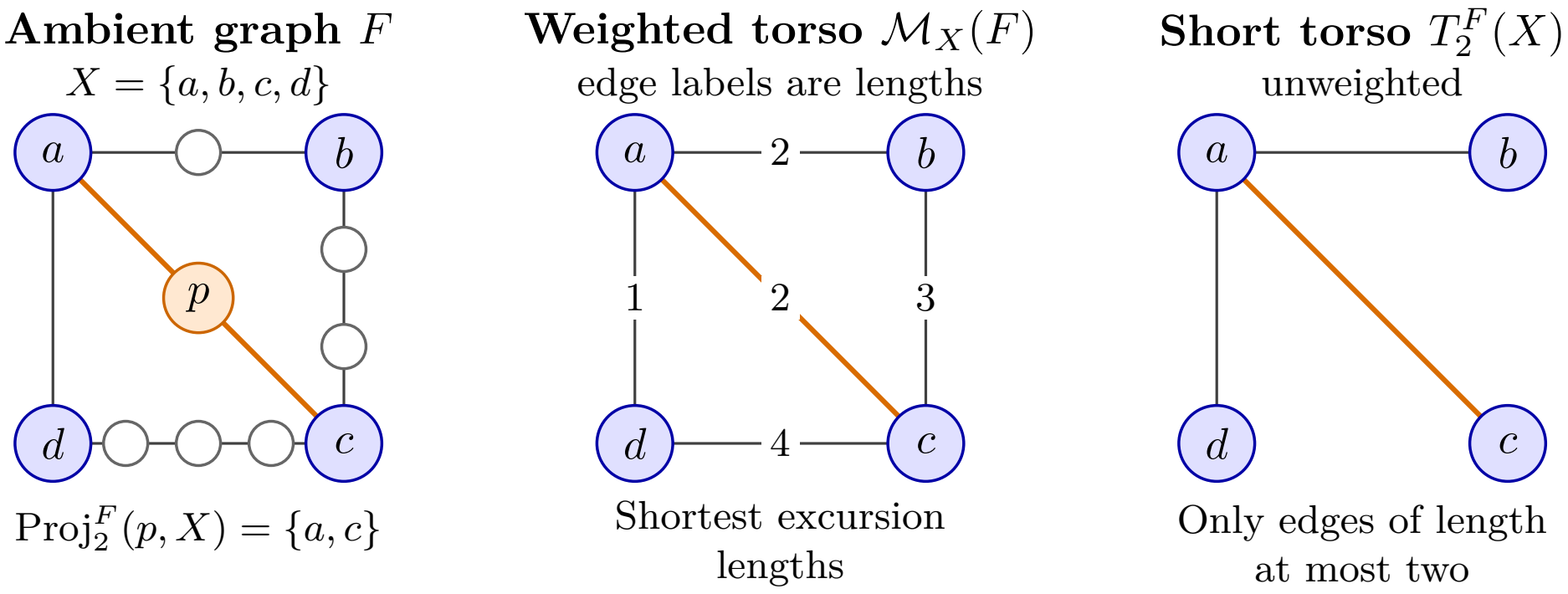

%% file: figures/intro-overlays.tex
% !TEX root = ../main.tex
\begin{figure}[H]
\centering
\begin{tikzpicture}[manuscript illustration,
  vertex/.style={circle,draw=black!65,fill=white,minimum size=5.5mm,inner sep=0pt,font=\footnotesize},
  component/.style={draw=blue!45,fill=blue!5,rounded corners=5pt},
  labeltext/.style={align=left,font=\small},
  ball/.style={draw=blue!65!black,fill=blue!18,rounded corners=4pt}]
  % All copies of a vertex share their horizontal coordinate.
  \node[labeltext,anchor=west] at (0,0) {Original graph $G$};
  \draw[ball] (4.4,-.37) rectangle (6.8,.37);
  \node[note,text=blue!65!black] at (5.6,.68) {$N_1[4]=\{3,4,5\}$};
  \draw[edge] (3.2,0)--(8.8,0);
  \foreach \i in {1,...,8} {
    \node[vertex] at ({2.4+.8*\i},0) {$\i$};
  }
  \node[vertex,fill=orange!25,draw=orange!80!black] at (5.6,0) {$4$};

  \node[labeltext,anchor=west] at (0,-1.7) {Overlay $H_1$\\probability $1/2$};
  \draw[component] (2.8,-1.55) rectangle (6,-.85);
  \draw[component] (4.4,-2.55) rectangle (9.2,-1.85);
  \draw[ball] (4.45,-2.52) rectangle (6.75,-1.88);
  \draw[edge] (3.2,-1.2)--(5.6,-1.2);
  \draw[edge] (4.8,-2.2)--(8.8,-2.2);
  \foreach \i in {1,...,4} {\node[vertex] at ({2.4+.8*\i},-1.2) {$\i$};}
  \foreach \i in {3,...,8} {\node[vertex] at ({2.4+.8*\i},-2.2) {$\i$};}
  \foreach \yy in {-1.2,-2.2} {\node[vertex,fill=orange!25,draw=orange!80!black] at (5.6,\yy) {$4$};}
  \node[labeltext,anchor=west] at (9.65,-1.7) {Two copies\\of vertex $4$};

  \node[labeltext,anchor=west] at (0,-4) {Overlay $H_2$\\probability $1/2$};
  \draw[component] (2.8,-3.85) rectangle (7.6,-3.15);
  \draw[component] (6,-4.85) rectangle (9.2,-4.15);
  \draw[ball] (4.45,-3.82) rectangle (6.75,-3.18);
  \draw[edge] (3.2,-3.5)--(7.2,-3.5);
  \draw[edge] (6.4,-4.5)--(8.8,-4.5);
  \foreach \i in {1,...,6} {\node[vertex] at ({2.4+.8*\i},-3.5) {$\i$};}
  \foreach \i in {5,...,8} {\node[vertex] at ({2.4+.8*\i},-4.5) {$\i$};}
  \node[vertex,fill=orange!25,draw=orange!80!black] at (5.6,-3.5) {$4$};
  \node[labeltext,anchor=west] at (9.65,-4) {One copy\\of vertex $4$};

  \node[note] at (5.7,-5.5) {At vertex $4$: expected number of copies $=\tfrac12\cdot2+\tfrac12\cdot1=\tfrac32$.};
\end{tikzpicture}
\caption{A thin overlay system on a path for~$r=1$ and~$k=2$.
Each rounded box is a copy of an induced subpath.
In each overlay every $1$-neighborhood lies in one box, as shown for~$N_1[4]$.
No vertex appears twice in both overlays, so each has at most~$3/2$ copies in expectation.}
\label{fig:intro-overlays}
\end{figure}
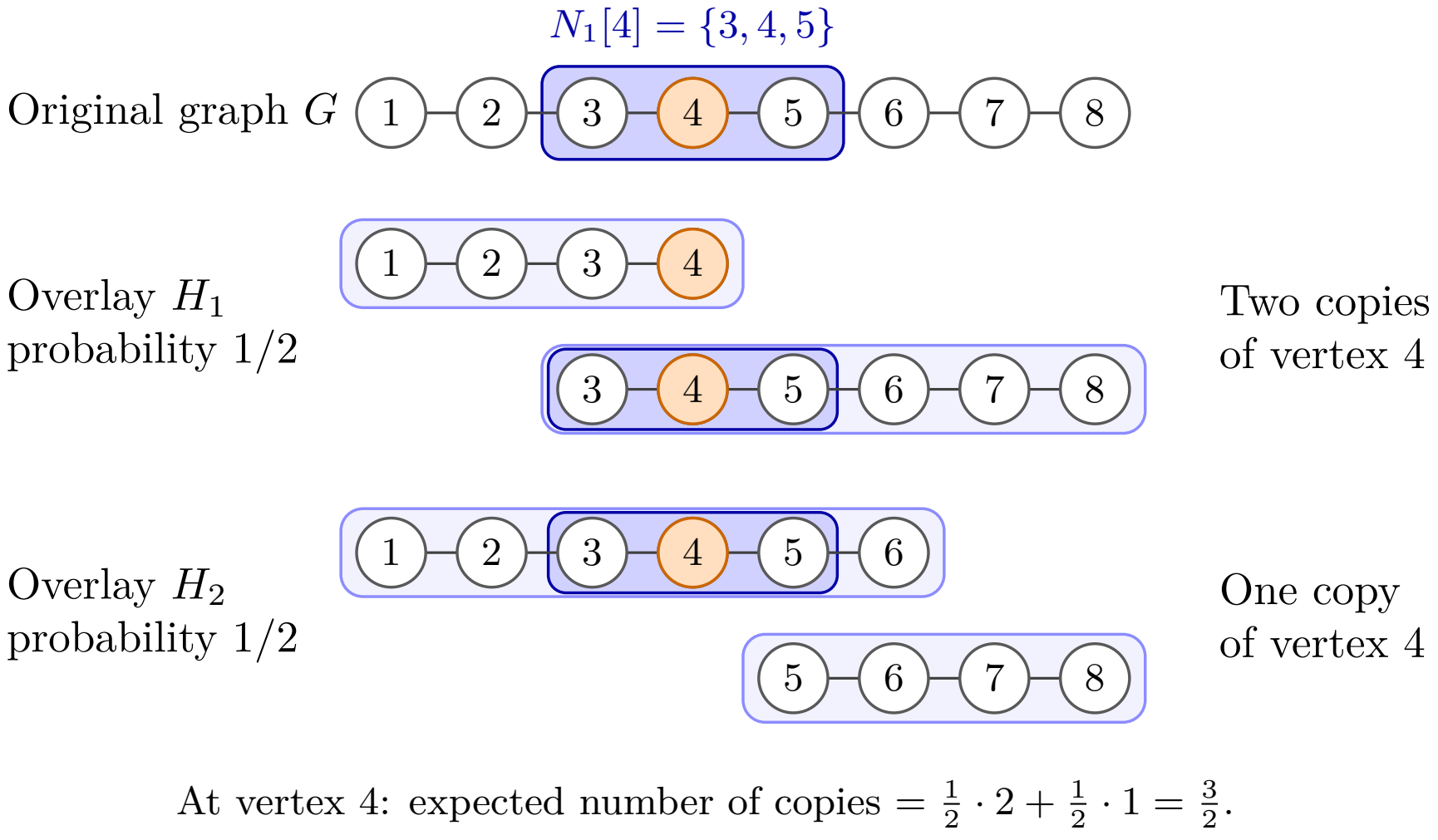

%% file: figures/intro-overlay-partition.tex
% !TEX root = ../main.tex
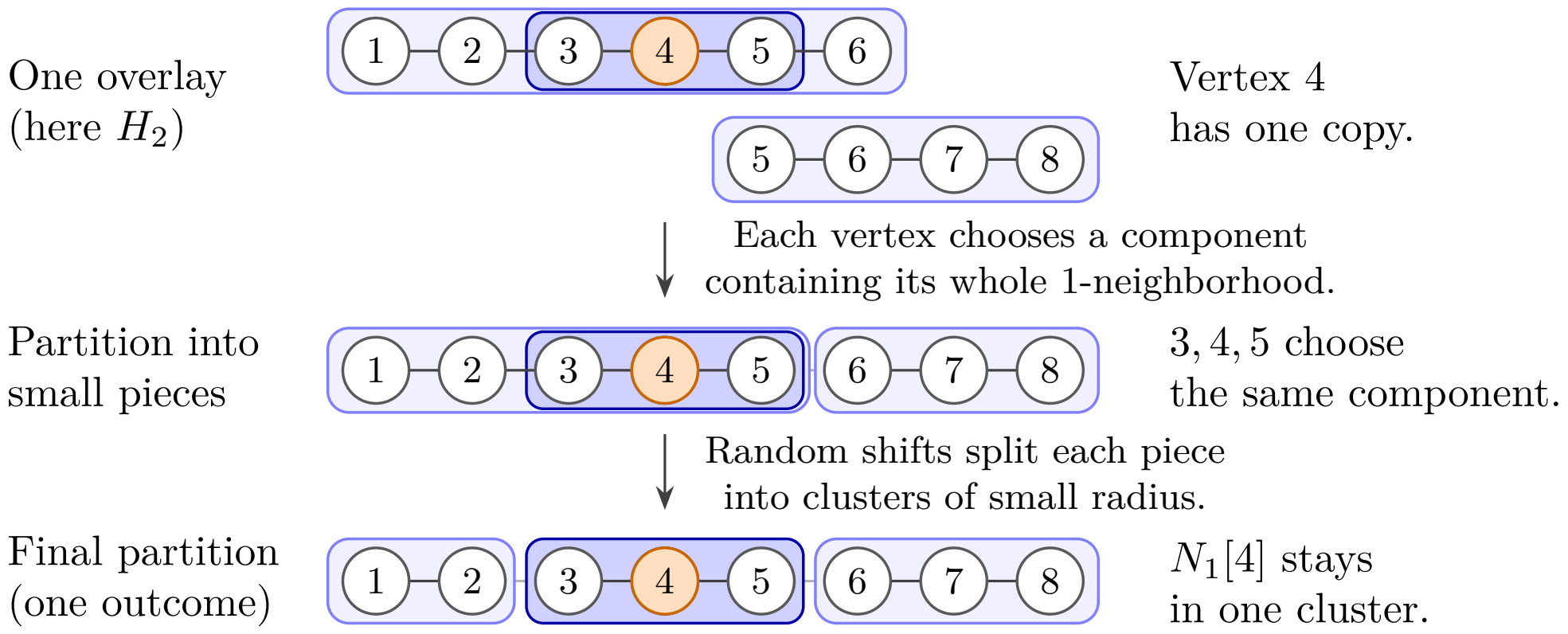
\begin{figure}[htbp]
\centering
\begin{tikzpicture}[manuscript illustration,
  vertex/.style={circle,draw=black!65,fill=white,minimum size=5.5mm,inner sep=0pt,font=\footnotesize},
  part/.style={draw=blue!50,fill=blue!6,rounded corners=5pt},
  ball/.style={draw=blue!65!black,fill=blue!18,rounded corners=4pt},
  labeltext/.style={align=left,font=\small}]
  \node[labeltext,anchor=west] at (0,-.45) {One overlay\\(here $H_2$)};
  \draw[part] (2.8,-.35) rectangle (7.6,.35);
  \draw[part] (6,-1.25) rectangle (9.2,-.55);
  \draw[ball] (4.45,-.32) rectangle (6.75,.32);
  \draw[edge] (3.2,0)--(7.2,0);
  \draw[edge] (6.4,-.9)--(8.8,-.9);
  \foreach \i in {1,...,6} {\node[vertex] at ({2.4+.8*\i},0) {$\i$};}
  \foreach \i in {5,...,8} {\node[vertex] at ({2.4+.8*\i},-.9) {$\i$};}
  \node[vertex,fill=orange!25,draw=orange!80!black] at (5.6,0) {$4$};
  \node[labeltext,anchor=west] at (9.65,-.45) {Vertex $4$\\has one copy.};

  \draw[arr] (5.6,-1.42)--(5.6,-2.05);
  \node[note,anchor=west] at (5.85,-1.74) {Each vertex chooses a component\\containing its whole $1$-neighborhood.};

  \node[labeltext,anchor=west] at (0,-2.65) {Partition into\\small pieces};
  \draw[edge,draw=black!30] (3.2,-2.65)--(8.8,-2.65);
  \draw[part] (2.8,-3) rectangle (6.8,-2.3);
  \draw[part] (6.85,-3) rectangle (9.2,-2.3);
  \draw[ball] (4.45,-2.97) rectangle (6.75,-2.33);
  \draw[edge] (3.2,-2.65)--(6.4,-2.65);
  \draw[edge] (7.2,-2.65)--(8.8,-2.65);
  \foreach \i in {1,...,8} {\node[vertex] at ({2.4+.8*\i},-2.65) {$\i$};}
  \node[vertex,fill=orange!25,draw=orange!80!black] at (5.6,-2.65) {$4$};
  \node[labeltext,anchor=west] at (9.65,-2.65) {$3,4,5$ choose\\the same component.};

  \draw[arr] (5.6,-3.18)--(5.6,-3.81);
  \node[note,anchor=west] at (5.85,-3.5) {Random shifts split each piece\\into clusters of small radius.};

  \node[labeltext,anchor=west] at (0,-4.4) {Final partition\\(one outcome)};
  \draw[edge,draw=black!30] (3.2,-4.4)--(8.8,-4.4);
  \draw[part] (2.8,-4.75) rectangle (4.35,-4.05);
  \draw[ball] (4.45,-4.75) rectangle (6.75,-4.05);
  \draw[part] (6.85,-4.75) rectangle (9.2,-4.05);
  \draw[edge] (3.2,-4.4)--(4,-4.4);
  \draw[edge] (4.8,-4.4)--(6.4,-4.4);
  \draw[edge] (7.2,-4.4)--(8.8,-4.4);
  \foreach \i in {1,...,8} {\node[vertex] at ({2.4+.8*\i},-4.4) {$\i$};}
  \node[vertex,fill=orange!25,draw=orange!80!black] at (5.6,-4.4) {$4$};
  \node[labeltext,anchor=west] at (9.65,-4.4) {$N_1[4]$ stays\\in one cluster.};
\end{tikzpicture}
\caption{From an overlay to a padded partition, continuing the path example of \cref{fig:intro-overlays}.
Vertex~$4$ has only one copy in~$H_2$.
Every $1$-neighborhood centered at~$3$, $4$, or~$5$ contains~$4$, so each of these vertices must choose the component containing that copy.
The resulting partition has parts~$\{1,2,3,4,5\}$ and~$\{6,7,8\}$.
The last row illustrates a further split in which~$N_1[4]$ stays together.
In the general construction with~$k=4$, the first step keeps a fixed $r$-neighborhood together with probability at least~$3/4$, and the second does so with conditional probability at least~$3/4$, giving~$9/16$ overall.}
\label{fig:intro-overlay-partition}
\end{figure}

%% file: local-closures.tex
% !TEX root = main.tex
\section{Short paths through a prescribed set}\label{chap:fractional}

Our graphs are finite, simple, undirected, and nonempty.
We tacitly use the unique order for a one-vertex graph, whose width is one at every radius.
Throughout the paper we take logarithms to be at least one and degree bounds~$\Delta$ to be at least two.
In upper bounds involving~$\nabla_s(G)$ we tacitly take this density to be at least one.
Indeed, if~$\nabla_s(G)<1$, then~$G$ is a forest and ordering each tree from its root gives~$\scol_r(G)\le2$ at every radius.
When bounding~$\scol_r(G)$ for a single radius we may assume that~$r\ge2$, since~$\scol_1(G)$ is exactly the degeneracy of~$G$ plus one.
We include radius one in the weighted and fractional statements.

\subsection{Closing a set under short projections}

For a set~$X\subseteq V(G)$, a vertex~$v\notin X$, and an integer~$r\ge1$, the \emph{$r$-projection of~$v$ onto~$X$}, denoted by~$\operatorname{Proj}_r^G(v,X)$, is the set of all~$x\in X$ for which there is a path in~$G$ from~$v$ to~$x$ of length at most~$r$ with all internal vertices outside~$X$.

We use the projection closure of Drange et al.~\cite[Lemma~2.2]{DrangeEtAl2016}, but we also need to know how far the construction can extend from the vertices we start with, called the \emph{seeds}.
For a closure at radius~$r$ with~$m$ seeds, we show that every vertex of the closure can reach a seed in at most~$\lambda_r(m)=(2r-1)\lfloor\log_2(2m)\rfloor$ steps within the closure.
Following the proof of Drange et al., we start with one block for each seed and enlarge the set whenever an outside vertex can reach too many different blocks by paths of length at most~$r$ that first enter the set at their endpoint.
We add the outside vertex and the interiors of selected paths, as in \cref{fig:local-closure}.
Throughout this section, assume that~$G$ has expansion bounded by~$f_{c,d}$ as defined in~\eqref{intro:expansion}.
To see why the resulting set stays small, we keep track of a shallow minor in which each addition creates many edges.
The expansion bound limits the density of this minor and hence the number of additions.
This gives the standard bounds on the size of the closure and on the number of projections from outside.
The additional distance bound follows by tracing paths through successively older blocks until we reach a seed.
In the ordering construction, each piece contributes at most~$M$ seeds, so we use~$\lambda_r(M)$ to bound the distance to a seed.
This determines the larger radius~$\ell=2\lambda_r(M)+2r$ used to form the auxiliary graph and close its separator in~$G$ (\cref{fractional:lem:arbitrary-core-intrinsic-exchange}).

\input{figures/local-closure}

\begin{lemma}\label{fractional:lem:short-closure}
Fix an integer radius~$r\ge1$.
Set
\[
 \xi_r=\lceil2cr^d\rceil,\quad m_r=1+(r-1)\xi_r,\quad
 D_r=1+m_r,\quad \beta_r=\xi_r m_r.
\]
Every nonempty~$A\subseteq V(G)$ has a superset~$X$ of size at most~$D_r|A|$ such that \mbox{$|\operatorname{Proj}_r^G(v,X)|\le\beta_r$} for all~$v\notin X$.
Moreover, every vertex of~$X$ has a path in~$G[X]$ to~$A$ of length at most
\[
 \lambda_r(|A|)=(2r-1)\lfloor\log_2(2|A|)\rfloor .
\]
We call a set~$X$ obtained by this construction a \emph{radius-$r$ closure} of~$A$.
We take the closure of the empty set to be empty.
The same construction works in any subgraph of~$G$.
\end{lemma}

\begin{proof}
We begin with one block for each seed, containing only that seed.
Call a block visible from an unassigned vertex~$v$ when it contains the first assigned vertex on some path of length at most~$r$ from~$v$.
If~$v$ sees more than~$\xi_r$ blocks, choose~$\xi_r$ of them and a witnessing path to each.
The union of these paths with their last vertices removed is a new block.
It is disjoint from all previous blocks, has radius at most~$r-1$ about~$v$, and has at most~$m_r$ vertices.
It has an edge to each of the~$\xi_r$ chosen older blocks, all of which we keep for the next step.
The process terminates since each step assigns at least one new vertex.

Contract the blocks to form a graph~$Q$.
For each new block mark the~$\xi_r$ edges to its chosen older blocks and direct them towards the older block.
Each edge is marked at most once.
Writing~$a=|A|$ and~$t$ for the number of new blocks, we have
\[
 \xi_rt\le |E(Q)|\le cr^d(a+t)
\]
since~$Q$ is a depth-$(r-1)$ minor.
Thus there are at most~$a$ new blocks and their union with the seeds has size at most~$(1+m_r)a$.
Denote this union by~$X$.
At termination every outside vertex sees at most~$\xi_r$ blocks, so it has at most~$\xi_rm_r$ projections.

Following the marked edges from a new block always takes us to an older one and eventually to a seed.
Let~$F_j$ consist of the blocks whose shortest such path has length at least~$j$.
If a block belongs to~$F_j$ for~$j\ge1$, then every older block it points to belongs to~$F_{j-1}$, since taking that edge uses just one step towards a seed.
Thus the~$\xi_r|F_j|$ marked edges leaving blocks in~$F_j$ all lie in~$Q[F_{j-1}]$, which has at most~$cr^d|F_{j-1}|$ edges.
Since~$\xi_r\ge2cr^d$, we have~$|F_j|\le |F_{j-1}|/2$.
The set~$F_0$ contains all blocks, at most~$2a$ in total, so iterating gives~$|F_j|\le 2a/2^j$.
Now take any block and let~$h$ be its shortest directed distance to a seed.
The block belongs to~$F_h$, so~$1\le |F_h|\le 2a/2^h$, and hence~$h\le\lfloor\log_2(2a)\rfloor$.
To lift one step to~$G[X]$, walk inside the current block to its contact vertex and cross the contact edge.
This takes at most~$2(r-1)+1$ steps.
\end{proof}

For example, the graph in \cref{fig:intro-core-round} has only one cycle, so every minor has density at most one.
Taking~$c=1$ and~$d=1/3$ gives~$\xi_8=4$ and~$\xi_1=2$.
The vertex~$b$ sees all five blocks of~$S$ and joins~$B$.
In~$G-B$, each open circle sees the three seed blocks in its own piece and joins their closure.

We can also introduce the seeds in several stages, as we shall do when their weights determine the order in which they arrive.

\begin{corollary}\label{fractional:lem:cumulative-frozen-seeds}
Given nested seed sets~$A_1\subseteq\cdots\subseteq A_j$, there are nested supersets~$X_i\supseteq A_i$ with~$|X_i|\le D_r|A_i|$ and outside projection bound~$\beta_r$ at radius~$r$.
\end{corollary}

\begin{proof}
At stage~$i$, introduce the vertices of~$A_i$ still unassigned as singleton blocks, keep every older block, and resume the construction.
At this stage there are at most~$|A_i|$ seed blocks.
Every other block still has its~$\xi_r$ marked edges to older blocks, so the same density argument bounds the number of these other blocks by~$|A_i|$.
\end{proof}

\subsection{Measuring paths that leave the set}

To combine the orders on different pieces, consider any vertex set~$A$ placed first in an order of~$G$.
A path witnessing strong reachability from outside~$A$ to a vertex in~$A$ must end where it first enters~$A$.
A path starting in~$A$ can leave and return before reaching an earlier vertex.
Recall that the exact weighted torso~$\mathcal M_A(G)$ is the weighted graph on~$A$ in which two distinct vertices are adjacent if some path in~$G$ joins them with all internal vertices outside~$A$.
The weight of the edge is the minimum length of such a path.

\begin{lemma}\label{fractional:lem:short-insertion}
Let~$L$ place~$A$ first and write~$L|_Y$ for the restriction of~$L$ to~$Y$.
For~$v\in A$, its count~$s_r(G,L,v)$ equals its count in the exact weighted torso on~$A$ ordered by~$L|_A$.
For~$v\notin A$, its count satisfies
\[
 s_r(G,L,v)\le s_r(G-A,L|_{V(G)\setminus A},v)+|\operatorname{Proj}_r^G(v,A)|.
\]
\end{lemma}

\begin{proof}
From a source in~$A$ every strongly reachable endpoint lies in~$A$.
Compressing each excursion outside~$A$ into a torso edge preserves the order on the visited vertices of~$A$ and can only shorten the path.
Conversely, expand each torso edge into a path of its length and erase any loops.
All added internal vertices come after~$A$, so the resulting path witnesses strong reachability in~$G$.
From a source outside~$A$, each reachable vertex in~$A$ is a projection, and every strong path to an endpoint outside~$A$ avoids~$A$.
\end{proof}

When we replace torso edges by paths in~$G$, several of these paths may pass through the same vertex.
The unweighted graph~$T_\ell(A)$ on~$A$ keeps exactly the torso edges of length at most~$\ell$.
Two sets \emph{touch} when they meet or an edge joins them.
For an indexed family of sets, the graph of touching pairs has one vertex for each index and an edge between two distinct indices whenever their sets touch.
For sets of radius at most~$s$, with each vertex in at most~$b$ sets, Har-Peled and Quanrud bounded the density of this graph by~$b+2b^2(s+1)^2\nabla_s(G)$~\cite[Lemma~3.3.3 in the full version]{HarPeledQuanrud}.
The estimate of Har-Peled and Quanrud already gives polynomial expansion for~$T_\ell(A)$ when~$G$ has polynomial expansion and the projections onto~$A$ are bounded.
We present a refinement with linear dependence on~$b$ and~$s+1$, since it gives the torso expansion exponent~$d+1$ when~$G$ has expansion exponent~$d$.
We give the proof in \cref{app:touching-pairs}.

\begin{restatable}{lemma}{TouchingPairDensity}\label{fractional:lem:short-touching-density}
Let~$s\ge0$ be an integer and let~$(C_i)_{i\in I}$ be a nonempty finite indexed family of clusters of radius at most~$s$ in~$G$, with each vertex in at most~$b$ clusters.
The graph of touching pairs has edge-to-vertex ratio at most~$b(1+8(s+1)\nabla_s(G))$.
This holds for every nonempty subfamily.
\end{restatable}

The standard argument for bounding the shallow-minor densities of~$T_\ell(A)$ represents each minor edge by a pair of touching sets in~$G$.
We give the proof in \cref{app:torso-density}, using the preceding lemma to obtain the stated dependence on~$b$ and~$\ell$.

\begin{restatable}{lemma}{ShortTorsoDensity}\label{fractional:lem:short-torso-density}
Let~$A$ be nonempty and suppose every vertex outside~$A$ has at most~$b\ge1$ radius-$\ell$ projections onto~$A$, where~$\ell\ge1$ is an integer.
Then for every integer~$q\ge0$,
\[
 \nabla_q(T_\ell(A))
 \le b\bigl(1+8\ell(q+1)\nabla_{\ell(q+1)-1}(G)\bigr)
 \le 9bc\,\ell^{d+1}(q+1)^{d+1}.
\]
\end{restatable}

The lemma raises the expansion exponent from~$d$ to~$d+1$.
Since we will need to order smaller and smaller pieces, we want to avoid paying this increase at every step.
We therefore choose the order on a small subgraph of~$G$ itself and use it to order the torso.
The next lemma compares the reachability counts one vertex at a time, which will later let us bound averages of their powers.
Its hypothesis is exactly that of \cref{fractional:lem:short-torso-density} with~$\ell=r$.

\begin{lemma}\label{fractional:lem:short-realizer-comparison}
Let~$r\ge1$ be an integer and let~$A$ be a nonempty subset of~$V(G)$.
Suppose that every vertex outside~$A$ has at most~$b\ge1$ radius-$r$ projections onto~$A$.
Then there is an induced subgraph~$H$ of~$G$ containing~$A$ such that
\[
 |V(H)|\le [1+(r-1)b(1+8r\nabla_{r-1}(G))]|A|.
\]
For every order~$L$ of~$H$ there are an order~$L_A$ of the exact torso and representatives~$p_a\in V(H)$ such that each vertex represents at most~$b$ vertices of~$A$ and
\[
 s_r(\mathcal M_A(G),L_A,a)\le b\,s_{2r}(H,L,p_a)\qquad(a\in A).
\]
In particular~$\scol_r(\mathcal M_A(G))\le b\,\scol_{2r}(H)$.
For~$b=\beta_r$ we write~$C_r=1+(r-1)\beta_r(1+8cr^{d+1})$, so that~$|V(H)|\le C_r|A|$.
\end{lemma}

\begin{proof}
For each edge of~$T_r(A)$, choose a shortest path between its endpoints in~$G$ with all internal vertices outside~$A$.
Let~$H$ be the subgraph induced by~$A$ and the vertices of these paths.
The preceding lemma at~$q=0$ bounds the number of paths, and each adds at most~$r-1$ vertices.
All torso edges of weight at most~$r$ thus have their original weights in~$H$.

For each~$a\in A$, let~$C_a$ consist of~$a$ and the first~$\lfloor j/2\rfloor$ vertices after~$a$ on each chosen path of length~$j$ incident with~$a$.
Each vertex outside~$A$ that lies in~$C_a$ projects onto~$a$, so every vertex belongs to at most~$b$ of the sets~$C_a$.
Let~$p_a$ be the first vertex of~$C_a$ in~$L$.
Order~$A$ by these representatives, breaking ties arbitrarily.
We use the earliest-representative argument that Hickingbotham and Wood used to compare strong coloring numbers across a shallow minor~\cite{HickingbothamWood}.
Here the representing sets may overlap, so we must also bound how many times a vertex can be used.
Suppose that~$y$ is strongly~$r$-reachable from~$x$ in this torso order.
If~$p_x=p_y$, charge~$y$ to~$p_x$.
Otherwise~$p_y<_L p_x$.
Lift a witnessing torso path to~$H$, starting with a path from~$p_x$ to~$x$ inside~$C_x$ and finishing with one from~$y$ to~$p_y$ inside~$C_y$.
The two end pieces have length at most~$\lfloor r/2\rfloor$ each, so the walk has length at most~$2r$.
Every vertex of this walk lies in~$C_z$ for some torso vertex~$z$ on the witnessing path.
For~$z=x$ or an internal torso vertex, every member of~$C_z$ is at least~$p_z\ge_L p_x$.
Thus the first vertex earlier than~$p_x$ belongs to~$C_y$.
Charge~$y$ to this vertex, as in \cref{fig:closure-representatives}.
Erasing loops in the walk up to that vertex gives a strong path from~$p_x$ to it.
Thus each endpoint~$y$ contributes to a vertex strongly~$2r$-reachable from~$p_x$.
That vertex belongs to~$C_y$, so it can receive contributions from at most~$b$ endpoints.
Counting them proves the inequality.
The same multiplicity bounds the number of vertices with any given representative.
\end{proof}

\input{figures/closure-representatives}

%% file: figures/local-closure.tex
% !TEX root = ../main.tex
\begin{figure}[H]
\centering
\begin{tikzpicture}[manuscript illustration,
  seed/.style={rectangle,draw=black!70,fill=orange!25,inner sep=2.4pt},
  block/.style={circle,draw=blue!70!black,fill=blue!23,inner sep=2.5pt},
  title/.style={font=\small\bfseries},
  chosen/.style={blue!65!black,line width=1.1pt}]
  \foreach \x/\titletext in {0/See the seeds,4.12/Choose two paths,8.24/Contract the block}{
    \node[title] at (\x+1.24,1.73) {\titletext};
  }
  \foreach \shift in {0,4.12}{
    \begin{scope}[xshift=\shift cm]
      \foreach \x/\i in {0/1,1.24/2,2.48/3}{
        \draw[edge] (\x,.94)--(\x,.21)--(1.24,-.66);
        \node[seed,label=above:{\footnotesize $a_\i$}] at (\x,.94) {};
        \node[dot] at (\x,.21) {};
      }
      \node[dot,label=below:$v$] at (1.24,-.66) {};
    \end{scope}
  }
  \begin{scope}[xshift=4.12cm]
    \foreach \x in {0,1.24}{
      \draw[chosen] (1.24,-.66)--(\x,.21);
      \node[block] at (\x,.21) {};
    }
    \node[block] at (1.24,-.66) {};
  \end{scope}
  \foreach \x in {2.83,6.95}\draw[arr] (\x,.13)--(\x+.84,.13);
  \begin{scope}[xshift=8.24cm]
    \draw[edge] (1.02,-.42)--(2.48,.21)--(2.48,.94);
    \foreach \x in {0,1.24}
       \draw[chosen,-{Stealth[length=1.7mm]},shorten >=3pt] (1.02,-.42)--(\x,.94);
    \foreach \x/\i in {0/1,1.24/2,2.48/3}
       \node[seed,label=above:{\footnotesize $a_\i$}] at (\x,.94) {};
    \node[dot] at (2.48,.21) {};
    \node[block,minimum size=8pt,label=below:{\footnotesize new block}] at (1.02,-.42) {};
  \end{scope}
\end{tikzpicture}
\caption{One step of the closure construction at radius two with threshold~$\xi_2=2$.
The squares are the seeds.
From~$v$ we can see three seed blocks.
The interiors of two chosen paths, together with~$v$, form the blue block.
After contraction the two marked edges lead from this block to older blocks.}
\label{fig:local-closure}
\end{figure}
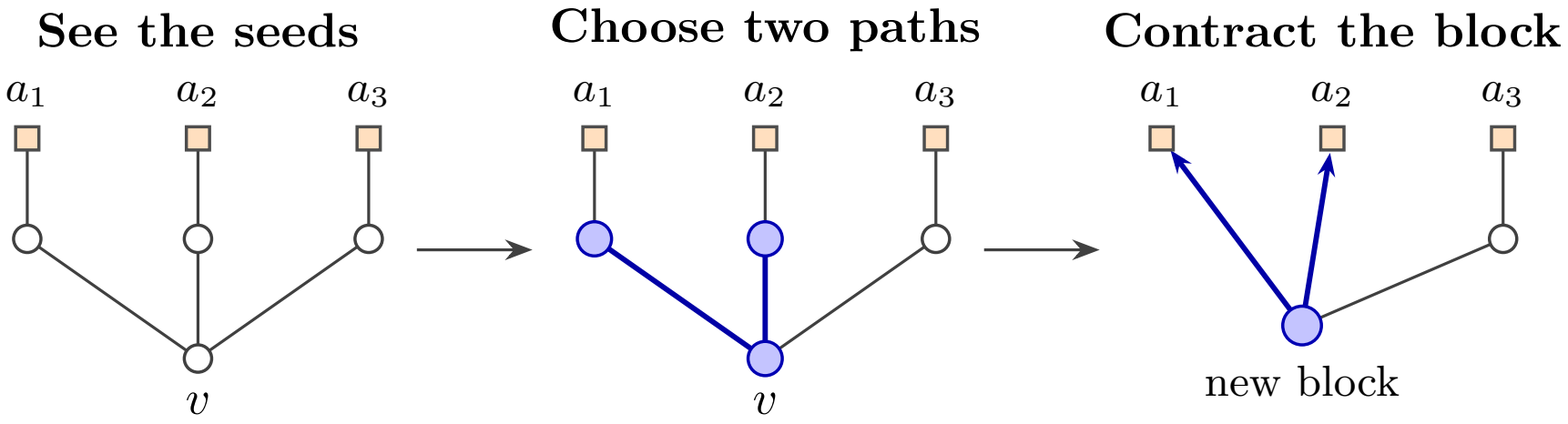

%% file: figures/closure-representatives.tex
% !TEX root = ../main.tex
\begin{figure}[htbp]
\centering
\begin{tikzpicture}[manuscript illustration,
  name/.style={font=\small},
  head/.style={font=\small\bfseries,anchor=west},
  source/.style={circle,draw=blue!70!black,fill=blue!18,inner sep=2.7pt},
  end/.style={circle,draw=orange!80!black,fill=orange!35,inner sep=2.7pt}]
 \node[head] at (0,1.4) {In the torso};
 \draw[edge] (.35,.5)--(1.8,.5)--(3.25,.5);
 \foreach \x/\v in {.35/x,1.8/z,3.25/y}
   \node[dot,label=below:$\v$] at (\x,.5) {};
 \node[note] at (1.06,.84) {$3$};
 \node[note] at (2.53,.84) {$3$};
 \node[note] at (1.8,-.36) {$y<_{L_A}x<_{L_A}z$};
 \draw[arr] (3.78,.5)--(4.4,.5);
 \node[head] at (4.85,1.4) {In the realizing subgraph};
 \fill[blue!10,rounded corners=3pt] (4.73,.14) rectangle (6.09,.9);
 \fill[black!7,rounded corners=3pt] (6.16,.14) rectangle (8.41,.9);
 \fill[orange!17,rounded corners=3pt] (8.48,.14) rectangle (9.86,.9);
 \draw[edge] (5,.5)--(9.59,.5);
 \foreach \v/\x in {x/5,b/6.53,z/7.3,c/8.06,y/9.59}
   \node[dot,label=above:$\v$] at (\x,.5) {};
 \node[source,label=above:$a$] at (5.76,.5) {};
 \node[end,label=above:$d$] at (8.83,.5) {};
 \draw[blue!65!black,very thick,-{Stealth[length=2mm]}]
    (5.76,.32) to[out=-32,in=212] (8.83,.32);
 \node[note] at (5.43,-.41) {$C_x$};
 \node[note] at (7.3,-.41) {$C_z$};
 \node[note] at (9.17,-.41) {$C_y$};
\end{tikzpicture}
\caption{Following a strong torso path from~$x$ through~$z$ to~$y$.
Each edge lifts to a path of length three.
For the order~$y<d<a<c<x<b<z$, the representatives of~$x,z,y$ are~$a,c,y$, respectively.
Starting at~$a$, the first earlier vertex on the lifted route is~$d\in C_y$.
We count~$y$ at~$d$.}
\label{fig:closure-representatives}
\end{figure}
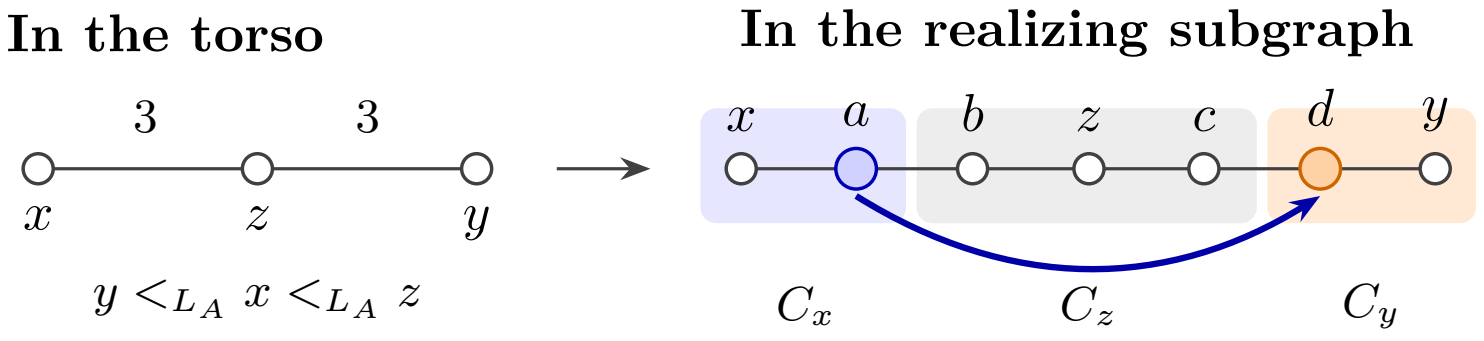

%% file: local-orders.tex
% !TEX root = main.tex
\section{An order with a small dependence on the graph size}\label{sec:local-orders}

We now construct an order of an entire graph whose width grows as slowly as a prescribed power of the logarithm of its size.
This logarithmic dependence on size will matter when we apply the bound to individual pieces.
Even in a graph of maximum degree three, an $r$-neighborhood can have exponentially many vertices.
If an upper bound on the width of an order depends only on the logarithm of the number of vertices, we can still hope for a polynomial bound in~$r$ when we apply it inside such a neighborhood.
The following theorem gives us this control and also applies to graphs of arbitrary degree.

\begin{theorem}\label{fractional:thm:main-short}
Fix~$c\ge1$ and~$d\ge0$, and let~$G$ be an~$n$-vertex graph with expansion bounded by~$f_{c,d}$.
There is a constant~$C>0$ depending only on~$c,d$ such that for all integers~$r,k\ge1$ we have
\[
 \scol_r(G)\le \exp(Ck^2)r^{Ck}(\ln n)^{1/k}.
\]
\end{theorem}

We prove the bound by induction on~$k$.
For~$k=1$, we choose the pieces small enough that their closures have size polynomial in~$r$, so any order within each closure suffices.
In the induction step, our goal is to construct one order of~$G$ for parameter~$k+1$, and this parameter stays fixed throughout the rounds on~$G$.
We use the case~$k$ to choose the local orders within a round.
For each piece~$Q$ with a nonempty closure, we apply the induction hypothesis at radius~$2r$ to a subgraph~$H_Q$ that represents short paths between vertices of its closure~$X_Q$.
The resulting order of~$H_Q$ gives an order on~$X_Q$, which we use when assembling the order on~$G$.
The logarithmic factor in this local bound is~$(\ln |V(H_Q)|)^{1/k}$.
Choosing the piece size to balance the local width against the number of rounds gives the factor~$(\ln n)^{1/(k+1)}$ for the whole graph.

For each~$k$, we build the order in rounds, starting with the core~$A=V(G)$ and an empty order outside it.
In one round we give the pieces local orders and use these to extend the construction from an order outside~$A$ to an order outside the next core.
If each round reduces the size of the core by a factor~$M^\varepsilon$ for some fixed~$\varepsilon>0$ and~$2\le M\le n$, there are only~$\mathcal O(\ln n/\ln M)$ rounds.
A larger~$M$ means fewer rounds, while a smaller~$M$ gives us smaller pieces to order.
To balance these two costs, we first need a division that takes short paths across the boundary into account.

\subsection{Dividing a torso}

To divide a core~$A$ into pieces, we remove balanced separators from the auxiliary graph~$T_\ell(A)$.
As~$\ell$ grows, the coefficient in the expansion bound for~$T_\ell(A)$ grows with it, while the exponent stays fixed.
Dvo\v r\'ak and Norin proved that every $m$-vertex graph with expansion bounded by~$A(q+1)^D$ has a balanced separator of size at most~$C m^{1-\delta}$, where~$\delta=1/(4D+3)$ and~$C$ depends on~$A$ and~$D$~\cite[Corollary~2]{DvorakNorin}.
For fixed~$A$ and~$D$, Har-Peled and Quanrud~\cite[Theorem~2.2.6 in the full version]{HarPeledQuanrud} give the stronger bound~$\mathcal O_{A,D}((m\ln m)^{1-1/(2D+2)})$ by following the argument of Ne\v set\v ril and Ossona de Mendez~\cite{GradII}.
In our application~$A$ depends on~$\ell$, so we follow the argument of Dvo\v r\'ak and Norin and choose the parameters so that the bound is linear in~$A$ and~$\delta=1/(2D+3)$.

\begin{lemma}\label{fractional:lem:short-quantitative-separator}
Let~$F$ be an $m$-vertex graph with expansion bounded by~$f_{A,D}(q)=A(q+1)^D$, where~$A\ge1$ and~$D\ge0$.
Put~$\delta=1/(2D+3)$.
There is a constant~$a_D$ depending only on~$D$ such that every such~$F$ has a balanced separator of size at most~$a_D A m^{1-\delta}$.
\end{lemma}

\begin{proof}
By the separator theorem of Plotkin, Rao and Smith~\cite{PlotkinRaoSmith}, in the form given by Wulff-Nilsen~\cite[Theorem~1 in the full version]{WulffNilsen2014}, for integers~$L,h\ge1$ we either find a~$K_h$ minor of depth at most~$R=\lceil aL\ln m\rceil$ or a balanced separator of size at most~$a(m/L+Lh^2\ln m)$, for an absolute constant~$a$.
If~$A\ge m^\delta$, the full vertex set is already a separator of size at most~$A m^{1-\delta}$.
Otherwise take~$L=\lceil m^\delta/A\rceil$ and~$h=\lfloor2A(R+1)^D\rfloor+2$.
The density~$(h-1)/2$ excludes a depth-$R$ model of~$K_h$.
Since~$m/L\le A m^{1-\delta}$ and~$L\le 2m^\delta/A$, the separator size is at most
\[
 \mathcal O_D\!\left(A m^{1-\delta}
       + A m^{(2D+1)\delta}(\ln m)^{2D+1}\right).
\]
The logarithmic factor is~$\mathcal O_D(m^\delta)$, and~$(2D+2)\delta=1-\delta$.
\end{proof}

The following standard lemma bounds the total number of vertices removed when we repeatedly take balanced separators until every remaining component has at most~$M$ vertices.

\begin{lemma}\label{fractional:lem:short-division}
Suppose every nonempty~$m$-vertex subgraph of~$F$ has a balanced separator of size at most~$C m^{1-\delta}$, where~$0<\delta<1$.
For each integer~$M\ge1$, there is a set~$S$ of at most~$C M^{-\delta}|V(F)|/(1-(2/3)^\delta)$ vertices such that every component of~$F-S$ has at most~$M$ vertices.
\end{lemma}

\begin{proof}
Whenever a component has~$m>M$ vertices, remove a balanced separator and charge its size uniformly to the~$m$ vertices.
A vertex in this component receives a charge of at most~$Cm^{-\delta}$.
At its next charge it belongs to a component of size at most~$2m/3$.
Reading its charges in reverse order bounds their sum by~$CM^{-\delta}\sum_{j\ge0}(2/3)^{j\delta}$.
Summing these charges over all vertices counts each removed separator exactly once.
\end{proof}

Call the vertices that we still have to order the \emph{core}~$A$.
At the start of the round, we regard every vertex outside~$A$ as later than every vertex of~$A$, and the vertices outside~$A$ already have a relative order.
We apply the division lemma to the auxiliary graph~$T_\ell(A)$ and take the radius-$\ell$ closure of its separator~$S$ in~$G$.
The new core~$B$ contains~$S$, but it may also contain vertices outside~$A$.
Our task in this round is to order~$G-B$.
We first order small pieces around~$A\setminus B$, then use the order we already have on~$G-A$ for all remaining vertices.

\begin{lemma}\label{fractional:lem:arbitrary-core-intrinsic-exchange}
Let~$G$ have expansion bounded by~$f_{c,d}$.
Let~$r,M\ge1$ and~$\ell\ge2\lambda_r(M)+2r$ be integers, with~$\lambda_r(M)$ as in \cref{fractional:lem:short-closure}.
Suppose~$S\subseteq A\subseteq V(G)$, where~$A$ is nonempty, and every component~$Q$ of~$T_\ell(A)-S$ has at most~$M$ vertices.
Let~$S\subseteq B\subsetneq V(G)$, and suppose we have ordered the vertices outside~$A$ so that each strongly~$r$-reaches at most~$h$ vertices in this order.
In~$G-B$, take a radius-$r$ closure~$X_Q$ of each nonempty~$Q\setminus B$.
Suppose each~$\mathcal M_{X_Q}(G-B)$ has strong $r$-coloring number at most~$t$.
Then
\[
 \scol_r(G-B)\le\max\{t,\,h+\beta_r\}.
\]
\end{lemma}

\begin{proof}
Every~$X_Q$ lies within distance~$\lambda_r(M)$ of its seeds in~$G-B$.
If the closures of two different components were within distance~$2r$, we could join a seed of one to a seed of the other in~$G-B$ by a path of length at most~$2\lambda_r(M)+2r$.
Consecutive visits to~$A$ give edges of~$T_\ell(A)$, so this path would join different components of~$T_\ell(A)-S$, a contradiction (\cref{fig:order-exchange}).
The sets~$X_Q$ are therefore disjoint, and the distance between any two of them in~$G-B$ is greater than~$2r$.

Put~$X=\bigcup_Q X_Q$.
If~$X$ is empty, then~$A\subseteq B$ and restricting the old order to~$G-B$ gives width at most~$h$.
Otherwise, choose an order of width at most~$t$ for each of the local torsos.
A vertex of~$(G-B)-X$ can project at radius~$r$ onto at most one of the sets~$X_Q$, and has at most~$\beta_r$ projections there.
Concatenate the orders on the nonempty sets~$X_Q$.
No torso edge of length at most~$r$ joins two of these sets.
Within each~$X_Q$ the edge weights up to~$r$ agree with those computed for~$X_Q$ alone, since a realizing path of length at most~$r$ cannot visit another set.
Hence every vertex of~$X$ has count at most~$t$ in the torso order.
After listing the closures, read through the old order on~$G-A$, skipping the vertices of~$B$ and those already listed.
These remaining vertices all lie outside~$A$, since~$A\subseteq B\cup X$.
Restricting the old order to these vertices can only decrease their counts, so \cref{fractional:lem:short-insertion} gives the bound.
\end{proof}

\input{figures/order-exchange}

\subsection{Balancing the local width and the number of exchanges}

We use the larger radius~$\ell$ when we close the new core, because we shall need to divide it again in the next round.
In the current round we only order the vertices outside this core.
There it suffices to close each piece at radius~$r$, so each exchange adds at most~$\beta_r$ to the previous width once the local widths have been taken into account.

\begin{proof}[Proof of \cref{fractional:thm:main-short}]
Fix~$r$, and for an integer~$M\ge2$ put~$\ell=2\lambda_r(M)+2r$.
Thus~$\ell=\mathcal O(r\ln M)$.
When the current core~$A$ is a radius-$\ell$ closure in~$G$, \cref{fractional:lem:short-torso-density} gives~$T_\ell(A)$ expansion at most
\[
 9\beta_\ell c\ell^{d+1}(q+1)^{d+1}\quad\text{at depth }q.
\]

The same estimate holds initially for~$A=V(G)$.
Put~$\delta=1/(2d+5)$.
For some constants~$a,C_0>0$ depending only on~$c,d$, the last two separator lemmas, applied also in subgraphs, give a set~$S\subseteq A$ leaving components of~$T_\ell(A)-S$ of size at most~$M$, with
\[
 D_\ell |S|\le C_0\ell^a M^{-\delta}|A|.
\]

Indeed the separator coefficient and the closure multiplier~$D_\ell$ are all polynomial in~$\ell$.
There is consequently an integer threshold~$M_0(r)\ge2$, polynomially bounded in~$r$, above which~$C_0\ell^a\le M^{\delta/2}$.
To see this, use~$(\ln M)^a=\mathcal O_{a,\delta}(M^{\delta/4})$ and take~$M_0(r)$ at least a sufficiently large power of~$r+1$.

\smallskip\noindent\emph{One round.}
Start with~$A=V(G)$.
If~$n<M_0(r)$, use~$M=n$ so that a single round suffices.
Otherwise choose~$M_0(r)\le M\le n$.
If~$|A|>M$, choose~$S$ as above and let~$B$ be its radius-$\ell$ closure in~$G$, using the empty closure if~$S$ is empty.
Then~$|B|\le M^{-\delta/2}|A|$.
If~$|A|\le M$, take both~$S$ and~$B$ empty.
In either case apply \Cref{fractional:lem:arbitrary-core-intrinsic-exchange}.
Each small closure~$X_Q$ used in the exchange has at most~$D_rM$ vertices in~$G-B$.
By \cref{fractional:lem:short-realizer-comparison} there is a subgraph~$H_Q$ of~$G-B$ for which
\[
 |V(H_Q)|\le C_rD_rM,\qquad
 \scol_r(\mathcal M_{X_Q}(G-B))\le\beta_r\scol_{2r}(H_Q).
\]
Here~$C_r$ is the size factor per vertex of~$X_Q$ in \cref{fractional:lem:short-realizer-comparison}.
Since~$H_Q$ is a subgraph of~$G$, we can use the original expansion bound with exponent~$d$ when we order it.

Use~$B$ as the current core in the next round.
The process ends with an empty core after at most~$6\ln n/(\delta\ln M)$ rounds.
If~$t$ bounds the width of all the small torsos, the first exchange uses only these local orders, since initially every vertex belongs to~$A$.
Each later exchange replaces an outside width~$h$ by at most~$\max\{t,h+\beta_r\}$.
At the end we have an order of~$G$ of width at most
\begin{equation}\label{eq:local-balance}
 t+\beta_r\frac{6\ln n}{\delta\ln M}.
\end{equation}

\smallskip\noindent\emph{Choice of piece size.}
Write~$N=\ln n$.
We first show that the width is at most~$W_k(r)N^{1/k}$ for polynomials~$W_k$.
For~$k=1$, take~$M=\min\{n,M_0(r)\}$ and use~$t=D_rM$, an upper bound on the size of each small torso.
Substituting these choices in~\eqref{eq:local-balance} bounds the width by a polynomial in~$r$ times~$N$.
For the step from~$k$ to~$k+1$, apply the width estimate for~$k$ in each~$H_Q$ at radius~$2r$.
We may take
\[
 t=\beta_r W_k(2r)(\ln(C_rD_rM))^{1/k}.
\]

Increasing~$M$ makes this term grow like~$(\ln M)^{1/k}$, while the second term of~\eqref{eq:local-balance} falls like~$N/\ln M$.
Take~$M=\min\{n,\max\{M_0(r),\lceil\exp(N^{k/(k+1)})\rceil\}\}$.
The second term is then~$\mathcal O_{c,d}(\beta_r N^{1/(k+1)})$.
For the first term, polynomial bounds for~$C_rD_r$ and~$M_0(r)$ give a constant~$C_1$ independent of~$k$ such that
\[
 \ln(C_rD_rM)\le C_1\ln r+N^{k/(k+1)}.
\]

Taking the~$k$th root gives at most~$C_2 rN^{1/(k+1)}$.
Both terms in~\eqref{eq:local-balance} are now bounded by a polynomial in~$r$ times~$N^{1/(k+1)}$, as needed for the next induction step.

Finally, if~$W_k(r)\le K_k r^{p_k}$, the preceding calculation allows~$p_{k+1}=p_k+b+1$ and~$K_{k+1}=C_3\,2^{p_k}K_k$, where~$\beta_r=\mathcal O_{c,d}(r^b)$ and~$C_3$ depends only on~$c,d$.
The factor~$2^{p_k}$ comes from evaluating~$W_k$ at~$2r$.
Thus~$p_k=\mathcal O_{c,d}(k)$ and~$\ln K_k=\mathcal O_{c,d}(k^2)$, as asserted.
\end{proof}

%% file: figures/order-exchange.tex
% !TEX root = ../main.tex
\begin{figure}[htbp]
\centering
\begin{tikzpicture}[manuscript illustration,
    title/.style={font=\small\bfseries,anchor=west},
    seed/.style={rectangle,draw=blue!70!black,fill=blue!30,inner sep=2.7pt},
    path/.style={blue!65!black,thick}]
 \node[title] at (0,1.26) {A possible short connection in \(G-B\)};
 \fill[blue!9,rounded corners=4pt] (0,-.15) rectangle (3.2,.79);
 \fill[blue!9,rounded corners=4pt] (7,-.15) rectangle (10.2,.79);
 \node[note,anchor=west] at (.08,.57) {$X_Q$};
 \node[note,anchor=east] at (10.12,.57) {$X_{Q'}$};
 \foreach \x/\y/\v in {.5/.18/a,1.2/.37/b,1.96/.13/c,2.72/.32/u,7.48/.32/v,8.24/.13/e,9/.37/f,9.7/.18/g}
    \coordinate (\v) at (\x,\y);
 \draw[path] (a)--(b)--(c)--(u);
 \draw[path] (v)--(e)--(f)--(g);
 \draw[orange!80!black,thick,dashed] (u)--(v);
 \node[seed] at (a) {};
 \node[seed] at (g) {};
 \foreach \v in {b,c,u,v,e,f}\node[dot] at (\v) {};
 \node[note] at (5.1,.57) {at most \(2r\)};
 \node[note] at (1.6,-.42) {at most \(\lambda_r(M)\)};
 \node[note] at (8.6,-.42) {at most \(\lambda_r(M)\)};
 \node[title] at (0,-1.08) {Successive visits to \(A\) in the short torso};
 \draw[edge] (.5,-1.72)--(2.9,-1.72)--(6.2,-1.72)--(9.7,-1.72);
 \foreach \x in {2.9,6.2}\node[dot] at (\x,-1.72) {};
 \node[seed,label=below:{\footnotesize seed in \(Q\)}] at (.5,-1.72) {};
 \node[seed,label=below:{\footnotesize seed in \(Q'\)}] at (9.7,-1.72) {};
 \node[note,fill=white] at (4.55,-1.72) {\(\cdots\)};
\end{tikzpicture}
\caption{If the two closures were within distance~\(2r\), their seeds could be joined by a walk of length at most~\(2\lambda_r(M)+2r\) avoiding~\(B\).
Compressing each excursion outside~\(A\) would give a walk in~\(T_\ell(A)-S\), joining two different components.}
\label{fig:order-exchange}
\end{figure}
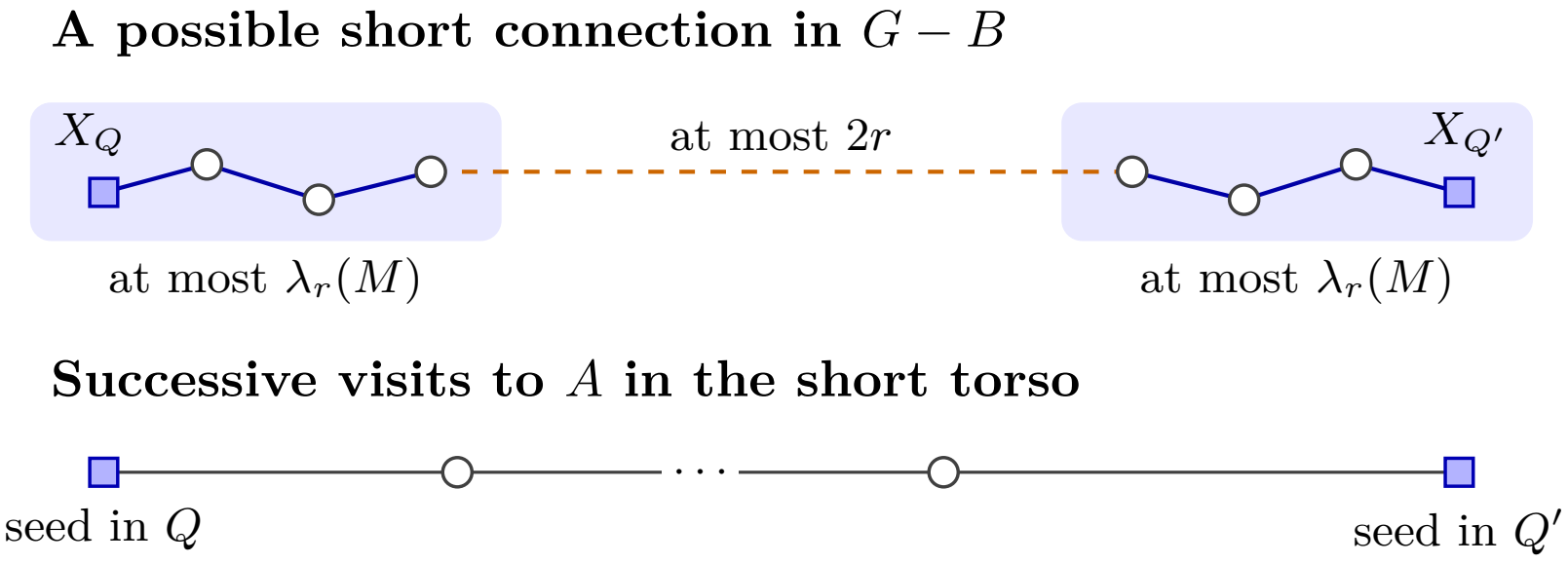

%% file: local-moments.tex
% !TEX root = main.tex
\section{Ordering vertices with prescribed weights}\label{sec:local-moments}

We now prove \cref{thm:weighted-order-moments}, the weighted estimate used in both characterizations.
For given vertex weights we need an order in which the vertices with many strongly reachable endpoints carry little weight.
Write~$s(v)=s_r(G,L,v)$ in an order~$L$.
A bound of the form~$\sum_v w(v)s(v)^p\le A^p\sum_v w(v)$ implies that the vertices with~$s(v)>4A$ carry at most a~$4^{-p}$ fraction of the weight.

We first consider equal weights, so it is enough to bound the number of vertices with large counts.
We then close the sets of vertices above each weight level and order the resulting layers in turn.
Raising the weight of each vertex to the level at which it enters its closure will also give the nonincreasing weights needed in the bounded-degree application.
Throughout this section we fix an integer~$k\ge1$ and assume that~$G$ has expansion bounded by~$f_{c,d}$.
The polynomials below may depend on~$c,d,k$.

\subsection{Uniform weights}

\begin{lemma}\label{fractional:lem:strong-moments-general}
There is a polynomial~$R_k$ such that for every graph~$G$ as above, integer~$r\ge1$, and real~$p\ge1$, some order~$L$ satisfies
\[
 \left(\frac{1}{|V(G)|}\sum_{v\in V(G)}s_r(G,L,v)^p\right)^{1/p}
 \le R_k(r)p^{2/k}.
\]
\end{lemma}

\begin{proof}
\emph{First suppose the maximum degree is at most~$\Delta$.}

The left-hand side of the lemma is the \emph{normalized~$p$-norm} of the counts, the~$p$th root of their average~$p$th power.
We will bound it by~$Q_k(r)[p\ln\Delta]^{1/k}$ for a polynomial~$Q_k$ depending only on~$c,d,k$.
Every $r$-neighborhood has at most~$\nu_r=\Delta^{r+1}$ vertices.
For a target size~$M$, repeatedly remove a balanced separator from each component of~$G$ that still has more than~$M$ vertices, and let~$S$ be the union of the separators.
By \cref{fractional:lem:short-quantitative-separator,fractional:lem:short-division}, there are constants~$C\ge1$ and~$\delta>0$ depending only on the expansion bound such that~$|S|\le C M^{-\delta}n$, where~$n=|V(G)|$.
Choose~$M=\lceil(C\nu_r^{p+1})^{1/\delta}\rceil$, so that~$|S|\le n/\nu_r^{p+1}$.

Place~$S$ first, then order each component of~$G-S$ by \cref{fractional:thm:main-short} and concatenate the component orders.
If~$v$ lies at distance greater than~$r$ from~$S$, every path of length at most~$r$ starting at~$v$ stays in its component.
Our order on the component therefore gives~$s_r(G,L,v)\le t=W_k(r)(\ln M)^{1/k}$, where~$W_k$ is a polynomial and~$L$ denotes the order on~$G$.
The remaining vertices lie in the union of the $r$-neighborhoods of vertices in~$S$.
There are at most~$\nu_r|S|$ such vertices, and for each one we have~$s_r(G,L,v)\le \nu_r$.
The sum of the~$p$th powers is at most~$t^pn+\nu_r^{p+1}|S|\le(t^p+1)n$.
The asserted bound follows since~$\ln M=\mathcal O_{c,d}(pr\ln\Delta)$.

\smallskip\noindent\emph{Removing the degree bound.}
We will put the vertices of very high degree, together with their closure, at the front of the order.
To choose the degree threshold, we first estimate how many vertices can be strongly~$r$-reachable from a vertex in this initial set.
We use the following consequence of the estimates that we proved with Grohe, Kreutzer, Rabinovich, and Stavropoulos \mbox{\cite[Theorem~3.1]{GroheEtAlColoringCovering}}.
For every graph~$F$ and every~$r\ge2$,
\[
 \scol_r(F)\le \bigl(6r\nabla_{r-1}(F)^3\bigr)^r.
\]

The cited theorem bounds~$r$-admissibility in terms of the maximum density of a topological depth-$(r-1)$ minor, in which each edge is replaced by a path of length at most~$2r-1$.
Splitting each such path at a middle edge gives a depth-$(r-1)$ minor model, so we may use~$\nabla_{r-1}(F)$ in this bound.
Put~$a=6r\nabla_{r-1}(F)^3$.
The theorem gives an order in which at most~$a$ paths are counted at each vertex when we leave out the path of length zero.
By Dvo\v r\'ak's comparison~\cite[Lemma~5]{DvorakDomination2013} (see also~\cite{SiebertzSurvey}), the width of this order is at most~$a(a-1)^{r-1}+1\le a^r$, since~$a\ge2$ and~$r\ge2$.

Apply this bound to~$F=T_r(X)$ for a nonempty radius-$r$ closure~$X$.
By \cref{fractional:lem:short-torso-density}, we may bound the right-hand side uniformly over~$X$ by
\[
 E_r=\bigl(6r(9\beta_r c r^{2d+2})^3\bigr)^r.
\]

At radius one the torso is simply~$G[X]$.
Since every subgraph of~$G[X]$ has average degree at most~$2c$, we have~$\scol_1(G[X])\le2c+1\le E_1$.
Every path of total length at most~$r$ in the exact weighted torso uses only edges of~$T_r(X)$ and has at most~$r$ edges, so the same order works for the exact weighted torso.
Even though~$E_r$ can be large, its logarithm is only~$\mathcal O_{c,d}(r\ln r)$.
This suffices because the bounded-degree estimate involves only the logarithm of the degree cutoff.

Set~$\Delta=\lceil2cD_rE_r^p\rceil$, and let~$X$ be a radius-$r$ closure of the vertices of degree greater than~$\Delta$, taking~$X=\varnothing$ if there are none.
The sum of degrees is at most~$2cn$, so~$|X|\le D_r\,2cn/\Delta\le n/E_r^p$.
If~$X$ is nonempty, order it first by a torso order of width at most~$E_r$.
The vertices of~$X$ together contribute at most~$n$ to the sum of~$p$th powers.
Since~$E_r>1$, fewer than~$n$ vertices belong to~$X$, so we can apply the bounded-degree argument to~$G-X$.
When we put~$X$ first, \cref{fractional:lem:short-insertion} shows that at most~$\beta_r$ additional endpoints become strongly~$r$-reachable from each vertex outside~$X$.
Extend the counts on~$X$ and those on the remaining vertices by zero off their respective sets.
The first vector has normalized~$p$-norm at most one, and adding the new endpoints increases the norm of the second by at most~$\beta_r$.
By the triangle inequality the total normalized~$p$-norm is at most
\[
 1+\beta_r+Q_k(r)[p\ln\Delta]^{1/k}.
\]
Since~$\ln\Delta=\mathcal O_{c,d}(pr\ln r)$, this is at most~$R_k(r)p^{2/k}$ for a polynomial~$R_k$.
\end{proof}

\begin{corollary}\label{fractional:lem:strong-moments-closed-torso}
Let~$X$ be a nonempty set of vertices with outside radius-$r$ projection bound~$\beta_r$.
For each~$p\ge1$ there is an order~$L$ of the exact torso~$F=\mathcal M_X(G)$ such that the normalized~$p$-norm of~$s_r(F,L,v)$ over~$v\in X$ is at most~$T_k(r)p^{2/k}$, for a polynomial~$T_k$ independent of~$p$.
\end{corollary}

\begin{proof}
By \cref{fractional:lem:short-realizer-comparison}, there is an induced subgraph~$H$ of size at most~$C_r|X|$, where~$C_r$ is polynomially bounded in~$r$.
Choose an order of~$H$ by the preceding lemma at radius~$2r$.
Order~$X$ by the representatives in~$H$.
The number of vertices strongly~$r$-reachable from~$v$ in the torso is at most~$\beta_r$ times the number strongly~$2r$-reachable from its representative in~$H$, and each representative is used at most~$\beta_r$ times.
Thus the normalized~$p$-norm on~$X$ is at most~$\beta_r^{1+1/p}C_r^{1/p}R_k(2r)p^{2/k}$.
The coefficient is bounded by a polynomial independent of~$p$.
\end{proof}

\subsection{Ordering weight levels}

We process the positive weights from largest to smallest.
At each weight~$\theta$, we add the vertices of weight~$\theta$ still outside the closure as seeds and resume the construction with all existing blocks in place.
Every vertex that enters at this stage receives weight~$\theta$, even if its original weight was smaller.
At the end of the stage, the closure has at most~$D_r$ times as many vertices as there are vertices of original weight at least~$\theta$.
Summing over the weight levels shows that the total weight increases by at most the same factor.

\begin{theorem}\label{degree:thm:monotone-dominating-moments}
There is a polynomial~$A_k$ such that for every~$G$,~$r\ge1$,~$p\ge1$ as above and every nonnegative vertex weight~$w$, there are an order~$L$ and weights~$\rho\ge w$ nonincreasing along~$L$ with
\[
 \sum_v\rho(v)\le D_r\sum_v w(v),\qquad
 \sum_v \rho(v)s_r(G,L,v)^p
       \le \bigl(A_k(r)p^{2/k}\bigr)^p\sum_v\rho(v).
\]
\end{theorem}

\begin{proof}
For~$w=0$ take~$\rho=0$ and choose any order.
Otherwise write~$\theta_1>\cdots>\theta_m>0$ for the distinct positive weights, and set~$A_i=\{v:w(v)\ge\theta_i\}$.
Let~$X_i$ be the nested supersets of~$A_i$ from \cref{fractional:lem:cumulative-frozen-seeds} at radius~$r$.
Set~$X_0=\varnothing$ and~$Z_i=X_i\setminus X_{i-1}$.
Give every vertex of~$Z_i$ weight~$\rho(v)=\theta_i$ and the vertices outside~$X_m$ weight zero.
Every vertex of greater input weight was already in~$X_{i-1}$, so~$\rho\ge w$.
With~$\theta_{m+1}=0$, we have
\[
 \sum_v\rho(v)=\sum_{i=1}^m(\theta_i-\theta_{i+1})|X_i|
 \le D_r\sum_{i=1}^m(\theta_i-\theta_{i+1})|A_i|
 =D_r\sum_vw(v).
\]
The identities follow by counting how much of the weight of each vertex lies between adjacent levels.

In~$G-X_{i-1}$ the set~$Z_i$ has outside projection bound~$\beta_r$.
Indeed, each path that first enters~$Z_i$ in this graph first enters~$X_i$ at the same vertex in~$G$.
Use the preceding corollary to order the exact torso on each nonempty~$Z_i$ in~$G-X_{i-1}$.
Concatenate these orders in increasing~$i$ and append the remaining vertices arbitrarily.
The weights~$\rho$ are nonincreasing in the resulting order.
A source in~$Z_i$ can reach at most~$\beta_r$ vertices of the earlier prefix~$X_{i-1}$.
Its strong paths to other vertices of~$Z_i$ avoid this prefix and compress into the local torso.
Hence the number of vertices strongly~$r$-reachable from this source in~$G$ exceeds the corresponding number in its torso by at most~$\beta_r$.

The weight~$\rho$ is constant on each~$Z_i$, so multiplying the local moment bounds by the total weight of each~$Z_i$ and summing gives the same normalized bound over their union.
Adding~$\beta_r$ increases the normalized~$p$-norm by at most~$\beta_r$.
Any polynomial~$A_k$ majorizing~$\beta_r+T_k(r)$ now gives the conclusion.
\end{proof}

The weighted moment bound in \cref{thm:weighted-order-moments} now follows directly from the preceding theorem.
We restate it for convenience.

\WeightedOrderMoments*

\begin{proof}
Given weights~$w$ of total one, take the order~$L$ and the dominating weights~$\rho$ from \cref{degree:thm:monotone-dominating-moments}.
Since~$w\le\rho$ and~$\sum_v\rho(v)\le D_r$, we have
\[
 \sum_v w(v)s_r(G,L,v)^p
 \le \sum_v\rho(v)s_r(G,L,v)^p
 \le D_r\bigl(A_k(r)p^{2/k}\bigr)^p.
\]
As~$D_r\ge1$ and~$p\ge1$, any polynomial upper bound~$U_k(r)$ on~$D_r A_k(r)$ gives~\eqref{eq:weighted-order-goal}.
\end{proof}

%% file: constructive-orders.tex
% !TEX root = main.tex
\section{Computing the distributions}\label{sec:algorithms}\label{sec:computing-distributions}

We now show how to compute both distributions in deterministic polynomial time.
We describe each distribution by a list from which we choose one entry uniformly.
To build the list, we repeatedly choose an order for the current vertex weights.
After each choice we give more weight to vertices with large reachability counts, or to deleted vertices when building the second list.
The next choice must then pay more attention to these vertices, as in \cref{fig:app-weights}.
This is the multiplicative weights method of Freund and Schapire~\cite{FreundSchapire1999}.

\input{figures/app-weights}

\begin{theorem}\label{thm:computable-random-orders}
Fix~$c,d$ and an integer~$k\ge1$.
On an $n$-vertex graph with expansion bounded by~$f_{c,d}$, the following lists can be computed in deterministic polynomial time.
\begin{enumerate}
\item For any fixed integer~$q\ge1$ and any given integer~$r\ge1$, we can find~$\mathcal O(n^{1/q}\ln n)$ orders such that, for every vertex, the average number of strongly~$r$-reachable vertices is at most~$q^2F(r)$, where the polynomial~$F$ depends only on~$c,d$.
\item Given a rational~$0<\varepsilon<1$, we can find~$t=\mathcal O(\varepsilon^{-1}\ln n)$ sets~$B_1,\ldots,B_t$.
Each vertex occurs in at most~$\varepsilon t$ of them, and every~$G-B_i$ is nonempty and satisfies~$\scol_r(G-B_i)\le P_k(r)(\ln(1/\varepsilon))^{2/k}$ for all integers~$r\ge1$, for a polynomial~$P_k$ depending only on~$c,d,k$.
For each set the algorithm also gives~$\mathcal O(\ln n)$ orders that witness the bounds for all radii.
\end{enumerate}
\end{theorem}

\begin{proof}
We first explain how to compute the orders used in the weighted moment bound.
The closures and the paths realizing torso edges in \cref{chap:fractional} can be found by breadth-first search.
The algorithm of Plotkin, Rao and Smith finds the separators in \cref{sec:local-orders} in polynomial time~\cite{PlotkinRaoSmith,WulffNilsen2014}.
Each round uses at most~$n$ small pieces, and there are~$\mathcal O(\ln n)$ rounds.
Computing the local orders on the realizing subgraphs adds at most~$k-1$ levels of recursion, each on subgraphs of the input.
Thus for fixed~$k$ the number of calls is polynomial in~$n$.

To order a nonempty closure~$X$ of the high-degree vertices in \cref{fractional:lem:strong-moments-general}, we use a degeneracy order of~$G[X]$ at radius one.
For~$r\ge2$ we apply Dvo\v r\'ak's polynomial-time algorithm~\cite{DvorakDomination2013} to~$T_r(X)$.
Counting only paths of positive length, the $r$-admissibility of the resulting order is at most~$r$ times the optimum.
Thus we replace~$6r$ by~$6r^2$ in the formula for~$E_r$.
Its logarithm is still~$\mathcal O_{c,d}(r\ln r)$, as required in the proof.
There are at most~$n$ positive weight levels.
Consequently, for any positive rational weights, integer~$p\ge1$ and radius~$r\le 2n$, we can compute an order~$L$ with
\[
 \sum_v w(v)s_r(G,L,v)^p
 \le \bigl(U_k(r)p^{2/k}\bigr)^p\sum_v w(v)
\]
for a nondecreasing polynomial~$U_k$.
Here we may enlarge the polynomial in the weighted estimate~\eqref{eq:weighted-order-goal}.
Below, the moment exponent~$p$ is either fixed or of order~$\mathcal O(\ln n)$.
For completeness, we may start with integral upper bounds for~$c,d$ and for the constants and polynomial degrees in the cutoffs.
In the piece-size calculation at induction step~$j$ of \cref{fractional:thm:main-short}, take the larger of the polynomial threshold~$M_0(r)$ and
$ 2^{\lceil(\lceil\log_2 n\rceil)^{j/(j+1)}\rceil}$.
Its logarithm has the same bounds used in that proof, and the rounded power can be computed by integer comparisons.
In the separator calculation we may likewise bound~$\ln m$ by~$\lceil\log_2(2m)\rceil$.
The remaining cutoffs use integer powers or rounded roots with fixed denominator.
A degree or piece-size cutoff larger than the current graph can be replaced by its number of vertices when testing that cutoff.
All these calculations use polynomially many bits.
The moment construction itself uses the input weights only to sort their levels.

\smallskip\noindent\emph{A list of orders.}
Replace~$r$ by~$\min\{r,n\}$ and start with weight one at every vertex.
In each round let~$W=\sum_v w(v)$ be the current total weight and use the auxiliary weights~$w(v)+W/n$ to choose the next order.
Apply the weighted estimate with~$k=1$ and~$p=q$ to these auxiliary weights, whose sum is~$2W$.
Write~$s(v)$ for the count in the resulting order, put~$D=\lceil(2n)^{1/q}\rceil$ and~$H=q^2U_1(r)$.
The estimate gives
\[
 \frac{1}{W}\sum_v w(v)s(v)\le 2^{1/q}H,
 \qquad \max_v s(v)\le DH.
\]

For the first inequality, use~$w(v)\le w(v)+W/n$ to get~$\sum_v w(v)s(v)^q\le 2WH^q$, then apply the power mean inequality.
For the second, use that each increased weight is at least~$W/n$.
The extra weight thus prevents a single count from being too large in any round.

In this round take~$A$ to be the least integer such that
\[
 \frac{1}{W}\sum_v w(v)s(v)\le 2A
 \qquad\text{and}\qquad
 \max_v s(v)\le DA .
\]

We can compute~$A$ directly from the counts by a search from each vertex that stops at earlier vertices or at the prescribed radius.
The two inequalities just proved give~$1\le A\le\lceil H\rceil\le 2H$ in every round.

Add the order to the list and multiply~$w(v)$ by~$1+s(v)/(DA)$.
The choice of~$A$ bounds the growth factor at every vertex by two and the growth factor of the total weight by~$1+2/D$.
Since~$1+x\ge2^x$ for~$0\le x\le1$, the weight of~$v$ grows by a factor of at least~$2^{s(v)/(2DH)}$ in this round.
Run~$t=D\lceil\log_2 n\rceil$ rounds and let~$a_v$ be the resulting average count at~$v$.
The final weight of~$v$ is at most the final total weight, so
\[
 2^{t a_v/(2DH)}\le n e^{2t/D}\le e^{3t/D}.
\]

This gives~$a_v\le6H\log_2 e$.
The auxiliary weights are used only to choose the order.
For integer arithmetic, multiply all updated weights by~$DA$ in each round, since this common factor leaves the normalized weights unchanged.
Every count is at most~$n$, so the updated weights have polynomial bit length.

\smallskip\noindent\emph{A list of deletion sets.}
We use the radii~$R=1,2,4,\ldots,2^{\lceil\log_2 n\rceil}$.
Every radius~$r\le n$ is at most one of these radii~$R<2r$, and the last radius covers every longer path as well.
If~$\varepsilon\le1/n$, take the single deletion set~$\varnothing$.
At each of the chosen radii, the algorithm from \cref{fractional:thm:main-short} gives an order of width at most a polynomial in~$R$ times~$(\ln n)^{1/k}$.
This gives the claimed bound because~$\ln n\le\ln(1/\varepsilon)$.

Suppose now that~$\varepsilon>1/n$.
Given positive weights of total mass~$W$, we first find a single deletion set of weight at most~$\varepsilon W/4$.
At each of our radii~$R$, put~$\eta_R=\varepsilon/(8R)$ and compute a weighted order with~$p=\lceil\log_2(1/\eta_R)\rceil$.
List the vertices in decreasing order of their reachability counts in this order and delete the longest initial segment of weight at most~$\eta_RW$.
If~$q$ is the largest count among the vertices left, the vertices with count at least~$q$ have weight greater than~$\eta_RW$.
The weighted moment bound implies
\[
 q\le U_k(R)p^{2/k}\eta_R^{-1/p}\le 2U_k(R)p^{2/k}.
\]

Let~$B$ be the union of the segments deleted at the different radii.
Their total weight is at most~$W\sum_R\eta_R\le\varepsilon W/4<W$, so at least one vertex survives.
Restrict the order for each~$R$ to~$G-B$.
Its width can only decrease under these further deletions.
Since~$p=\mathcal O(\ln R+\ln(1/\varepsilon))$, the displayed estimate gives the bound in \cref{fractional:thm:thin-deletion-arbitrary-log-power}, after enlarging~$P_k$.

Start again with all weights one.
In each round find such a set~$B$ and double the weight of every vertex in it.
After~$t=\lceil4\lceil\log_2 n\rceil/\varepsilon\rceil$ rounds a vertex deleted~$h$ times has weight~$2^h$, while the total weight is at most~$n(1+\varepsilon/4)^t$.
Hence
\[
 2^h\le n e^{t\varepsilon/4}\le 2^{t\varepsilon(1+\log_2 e)/4}\le 2^{t\varepsilon},
\]
which gives~$h\le\varepsilon t$.
In this case~$1/\varepsilon<n$, so both the number of rounds and the bit lengths of all weights are polynomial in the input size.
\end{proof}

%% file: figures/app-weights.tex
% !TEX root = ../main.tex
\begin{figure}[htbp]
\centering
\begin{tikzpicture}[manuscript illustration,
  head/.style={font=\small\bfseries,anchor=west},
  labelrow/.style={font=\footnotesize,anchor=west}]
 \node[head] at (0,1.28) {Choose an order};
 \draw[edge] (.3,.28)--(1.43,.28)--(2.56,.28);
 \foreach \x/\l in {.3/a,1.43/b,2.56/c}
   \node[dot,label=above:{\footnotesize $\l$}] at (\x,.28) {};
 \node[note,below] at (1.43,-.1) {$a < c < b$};
 \draw[arr] (3.05,.28)--(3.83,.28);
 \begin{scope}[shift={(4.13,0)}]
   \node[head] at (0,1.28) {Count earlier neighbors and the vertex itself};
   \node[labelrow] at (0,.66) {vertex};
   \node[labelrow] at (0,.07) {first count};
   \node[labelrow] at (0,-.52) {weight factor};
   \foreach \x/\l/\n in {2.82/a/1,4.36/b/3,5.90/c/1}{
     \node[note] at (\x,.66) {$\l$};
     \node[note] at (\x,.07) {$\n$};
     \node[note] at (\x,-.52) {$1+\ifnum\n=1\relax\else\n\fi h$};
   }
   \draw[orange!65!black,rounded corners=3pt] (3.73,-.81) rectangle (4.99,.95);
 \end{scope}
\end{tikzpicture}
\caption{A possible first round on the path~$abc$ at radius one, with step size~$h=1/(DA)$.
The middle vertex~$b$ comes last and reaches all three vertices.
Its weight grows fastest, so in the next round an order putting~$b$ first has a smaller weighted cost than one putting it last.}
\label{fig:app-weights}
\end{figure}
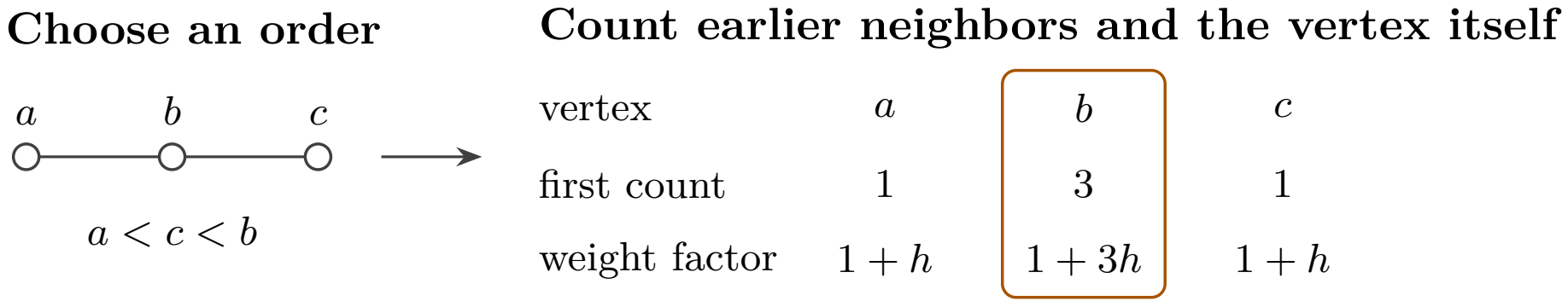

%% file: covers.tex
% !TEX root = main.tex
\section{Random partitions and neighborhood covers}\label{chap:covers-quadratic}

In this section we prove that, for graphs of polynomial expansion and bounded maximum degree, there is a random partition into clusters of small radius such that, for each fixed vertex~$v$, its cluster contains~$N_r[v]$ with probability at least~$9/16$.
We use these partitions to construct an $r$-neighborhood cover of small multiplicity.

\PaddedPartitionTheorem*

We first partition the graph into parts with few vertices and then split each part into clusters of small radius.
The first step keeps any fixed $r$-neighborhood together with probability at least~$3/4$, and conditional on that event the second step does so with probability at least~$3/4$.
In the last part of the section, we use the bound on the number of vertices in a cluster a second time to cover every $r$-neighborhood at once.

\subsection{A random partition into small pieces}

We use Dvo\v r\'ak's construction of thin overlays~\cite{DvorakThinOverlays}.
In the version we use, an overlay consists of disjoint copies of connected induced subgraphs of~$G$, so the same vertex of~$G$ may appear in several copies.
For every vertex~$v$, at least one copy of~$v$ has the following property.
Whenever a path of length at most~$r$ starts at~$v$ in~$G$, we can follow the same sequence of vertices from that copy within its component.
We say that this copy \emph{lifts} the path.
The component containing this copy maps onto one of the connected induced subgraphs of~$G$ used in the overlay, and this subgraph therefore contains~$N_r[v]$.
When we choose an overlay at random, thinness bounds the expected number of copies of each vertex.
We count clusters by their indices, so two clusters with the same vertex set count separately towards the multiplicity.
We keep track of~$\Delta$ in the component size bound because, when~$G$ excludes~$K_h$ as a topological minor, we apply the bounded-degree result to auxiliary graphs of maximum degree at most~$2h^4$.

We now use thin overlays to first construct a random cover that pads every $r$-neighborhood in every outcome.
We will still need to improve the radius bound and control the multiplicity at all vertices simultaneously.
Indeed, a bound of~$t$ vertices per cluster gives only a radius bound of~$t-1$, and the lemma bounds the multiplicity at each vertex only in expectation.

\begin{lemma}\label{covers-quadratic:lem:overlay}
Let~$c\ge1$ and~$d\ge0$, and let~$G$ have expansion bounded by~$f_{c,d}$.
Let~$\Delta$ bound the maximum degree of~$G$ and put~$u=\ln\Delta$.
For every integer~$r\ge1$, there is a random $r$-neighborhood cover of~$G$ by a finite indexed family of clusters.
Thus in every outcome, each~$N_r[v]$ is contained in at least one cluster.
Each cluster has at most~$t$ vertices, with~$\ln t=\mathcal O_{c,d}(ru)$, and the expected multiplicity at each vertex is at most~$5/4$.
\end{lemma}

\begin{proof}
Consider the subgraph-closed class of graphs with expansion bounded by~$f_{c,d}$ and maximum degree at most~$\Delta$.
By \cref{fractional:lem:short-quantitative-separator} every~$n$-vertex member has a balanced separator of size~$\mathcal O_{c,d}(n^{1-\eta})$, where~$\eta=1/(2d+3)$.
We separate each component in turn, making a bag at each step from its separator and all the separators above it.
These bags form a tree decomposition.
An edge with an end in an ancestor separator is covered when its other end occurs, and every separator vertex persists throughout its descendants.
Since successive component sizes decrease by a factor of at most~$2/3$, the sum of the separator sizes along a branch is~$\mathcal O_{c,d}(n^{1-\eta})$.

To see how the degree enters Dvo\v r\'ak's construction, we start with this treewidth bound.
Lemma~5.17 of the full version gives a rooted binary tree decomposition of bag size~$\mathcal O_{c,d}(\Delta n^{1-\eta})$ in which the bags containing a given vertex span a subtree of depth at most~$a=\mathcal O(u)$.
His Corollary~5.20 uses a layering, a partition into a sequence of layers in which the ends of an edge lie in the same or consecutive layers.
In its proof, a component on~$b$ consecutive layers occurs in a binary subtree of depth at most~$a(b+2)$.
Such a subtree has at most~$2^{1+a(b+2)}$ bags, so multiplying by the bag size bounds the number of vertices in the component.
Thus in that corollary the component bound can be written as~$C^b n^\delta$ for~$b\geq1$, with~$\delta=1-\eta$ and~$\ln C=\mathcal O_{c,d}(u)$~\cite{DvorakThinOverlays}.

Take~$k=4$ in Dvo\v r\'ak's Lemma~5.21 and Corollary~5.22.
Here~$k$ controls the expected number of copies of a vertex, which is at most~$1+1/k$.
In his notation, with \mbox{$\varepsilon=\min\{1/\delta-1,1/2\}$} and \mbox{$\alpha=\varepsilon(1-\varepsilon)/2$}, the cutoff in the base case is
\[
 t=\left\lceil\max\left\{3,
       \bigl(C^{2r}(C^{8rk/\alpha})^{(1+\alpha)^2}\bigr)^{2/\varepsilon}
                   \right\}\right\rceil .
\]

Both exponents~$\varepsilon$ and~$\alpha$ depend only on~$d$, so~$\ln t=\mathcal O_{c,d}(ru)$.
In the base case each overlay component has at most~$t$ vertices.
The recursive construction relabels vertices and takes disjoint unions of overlays on intervals of layers, so every final component still comes from a single base component.
Its image induces a connected subgraph of~$G$.

Choose an overlay uniformly from Dvo\v r\'ak's system and take these component images as our indexed clusters.
At each~$v$, one copy lifts every path of length at most~$r$ starting there, giving a cluster containing~$N_r[v]$.
The thickness bound in Corollary~5.22 gives expected multiplicity at most~$1+1/k=5/4$.
\end{proof}

We have now constructed a random cover that pads every $r$-neighborhood and has expected multiplicity at most~$5/4$ at each vertex.
Our goal, however, is a single cover of radius~$\mathcal O_{c,d}(r^2u)$ in which every vertex belongs to at most~$\mathcal O_{c,d}(ru)$ clusters.
We first use the expected multiplicity bound to obtain a random partition that keeps each fixed $r$-neighborhood together with probability at least~$3/4$.
We will then split the parts into clusters of small radius.

To do this, fix a numbering of the clusters in each overlay and assign each vertex~$w$ to the first cluster containing~$N_r[w]$.
Group together the vertices that choose the same cluster and split each group into its connected components.
Each part now has at most~$t$ vertices, since it lies in one of the original clusters.

Fix a vertex~$v$ and consider the number of original clusters containing it.
If~$v$ belongs to just one of the original clusters, every~$w\in N_r[v]$ must choose that cluster, since~$v\in N_r[w]$.
All vertices in the neighborhood then make the same choice, and the neighborhood stays in one part because it is connected.
The multiplicity at~$v$ is always at least one, so its expected excess over one is at most~$1/4$.
Its probability of exceeding one is therefore at most~$1/4$.
Thus each fixed neighborhood survives with probability at least~$3/4$.

\subsection{From small size to small radius}

Even a part with~$t$ vertices can have diameter~$t-1$.
Bartal's argument~\cite{Bartal1996} shows that every graph on~$t$ vertices admits a random partition into clusters of radius~$\mathcal O(r\ln t)$ such that each fixed $r$-neighborhood is contained in a single cluster with probability at least~$3/4$ (see also~\cite{FiltserStrongPadding}).
For completeness, we give a short proof using an integer version of the random-shift method of Miller, Peng, and Xu~\cite{MillerPengXu}.
Each possible center receives a random head start.
If a center wins at~$v$ by more than~$2r$, no other center can catch up anywhere in~$N_r[v]$.

\begin{lemma}\label{covers-quadratic:lem:localize}
Let~$F$ be a connected graph of order at most~$t$, and let~$r\ge1$ be an integer.
There is a distribution on partitions of~$V(F)$ into clusters of radius at most
\[
 10r\ln(20t)
\]
such that, for each~$v\in V(F)$, the neighborhood~$N_r[v]$ is contained in its cluster with probability at least~$3/4$.
\end{lemma}
\begin{proof}
Put~$\alpha=1-1/(10r)$ and choose an independent nonnegative integer shift~$S_x$ at each vertex~$x$, with~$\Pr(S_x\ge j)=\alpha^j$ for integers~$j\ge0$.
Assign~$u$ to the center maximizing~$S_x-\operatorname{dist}_F(x,u)$, breaking ties by a fixed order of the centers.
If~$x$ wins at~$u$, it also wins at every vertex of a shortest path from~$u$ to~$x$.
Indeed, each step toward~$x$ raises its score by one and raises every other score by at most one.
Also~$\operatorname{dist}_F(x,u)\le S_x$ since~$u$ itself has nonnegative score at~$u$.
Thus every nonempty cluster has radius at most its center's shift.

Fix~$v$ and, for the moment, fix the shifts of all centers except~$x$.
There is a smallest integer~$b\ge0$ for which~$x$ wins at~$v$.
If~$S_x\ge b+2r$, then~$x$ wins throughout~$N_r[v]$, since moving from~$v$ to another vertex of the neighborhood can decrease its score relative to any competitor by at most~$2r$.
The fixed tie order also applies when the entire advantage of~$2r$ is used.
The probability of this sufficient event is~$\alpha^{b+2r}$, or~$\alpha^{2r}$ times the probability that~$x$ wins at~$v$.
Averaging over the other shifts and summing over centers gives padding probability at least~$\alpha^{2r}\ge1-2r/(10r)=4/5$, since exactly one center wins at~$v$.
\Cref{fig:app-shift} illustrates the score comparison.

\input{figures/app-shift}

To bound all radii, cap the shifts at the smallest integer~$R\ge0$ with~$t\alpha^{R+1}\le1/20$.
We have~$R\le10r\ln(20t)$ since~$\alpha^j\le e^{-j/(10r)}$.
The cap changes some shift with probability at most~$t\alpha^{R+1}\le1/20$.
Thus the capped construction still pads each fixed neighborhood with probability at least~$4/5-1/20=3/4$.
\end{proof}

Apply \cref{covers-quadratic:lem:localize} independently inside the parts of the first partition.
If a part~$K$ contains~$N_r^G[v]$, then~$N_r^{G[K]}[v]=N_r^G[v]$ because every shortest path from~$v$ to a vertex of the neighborhood stays in the neighborhood.
The first partition keeps the neighborhood together with probability at least~$3/4$.
Conditional on any first partition that does so, the second partition keeps the neighborhood together with probability at least~$3/4$ again.
The probability that the neighborhood survives both steps is therefore at least~$(3/4)^2=9/16$.
Each cluster in the final partition has radius~$\mathcal O(r\ln t)=\mathcal O_{c,d}(r^2u)$.
This proves the partition bound.
We will also use the fact that every resulting cluster still has at most~$t$ vertices.

\subsection{Padding all neighborhoods at once}

We now select clusters from several sampled partitions to obtain a cover that pads every $r$-neighborhood and has small multiplicity.

\BoundedDegreeCoverTheorem*

We can sample enough partitions that each $r$-neighborhood lies in a cluster in at least half of the sampled partitions.
This already covers the graph, but the number of samples can depend on its size.
We keep roughly half of the cluster copies in each round.
A cluster of size at most~$t$ affects the counts at only~$t$ vertices.
This lets us continue until the multiplicity is of order~$\ln t$.

\begin{lemma}\label{covers-quadratic:lem:rounding}
Suppose a graph has a distribution on partitions into clusters of size at most~$t\ge1$, in which every fixed $r$-neighborhood is padded with probability at least~$9/16$.
There is a family of clusters from these partitions that pads every $r$-neighborhood and has multiplicity at most~$C_0\ln t$ for an absolute constant~$C_0$.
\end{lemma}

\begin{proof}
Put~$M=\lceil K\ln t\rceil$, where we will choose the absolute constant~$K$ below.
Take~$N=2^jM$ independent samples.
For large enough~$j$, with positive probability each $r$-neighborhood is padded in at least~$N/2$ samples.
Indeed, the padding frequency for each vertex converges in probability to a number at least~$9/16$, and there are finitely many vertices.
Fix such samples and keep all their clusters, counting repeated clusters separately.
At each vertex~$v$, count both the copies containing~$v$ and the copies padding~$N_r[v]$.
Initially the first count equals~$N$ and the second is at least~$N/2$.

At a round with scale~$m$, divide each count by~$m$.
The scale starts at~$N$ and halves after each round, ending at~$M$.
Suppose each vertex belongs to at most~$2m$ copies, as we will verify throughout.
To halve both counts at once, form a hypergraph with two vertices for each~$v\in V(G)$.
For each cluster copy take one hyperedge, containing the first vertex for~$v$ when the cluster contains~$v$, and the second when it pads~$N_r[v]$.
The vertex degrees in this hypergraph are exactly our counts.
Each hyperedge has at most~$2t$ vertices, and every vertex has degree at most~$2m$.

The splitting lemma of Bollob\'as, Pritchard, Rothvoss, and Scott~\cite[Proposition~12]{BollobasEtAlCoverDecomposition} divides the edges of a hypergraph of maximum edge size~$s$ and maximum degree~$D$ into two families.
In each family the degree at each vertex differs from half its previous value by at most~$\sqrt{D\ln(sD)}$ when~$sD>1$.
The proof colors each edge independently and applies the Lovász local lemma (see Alon and Spencer~\cite[Chapter~5]{AlonSpencer2016}) to the degree deviations, so it applies to indexed copies as well.
In the trivial case~$sD\le1$ either family has error at most one.
Keeping one family, we therefore change each count from its half by at most~$z=\sqrt{2m\ln(16tm)}$.
With the new scale~$m/2$, each normalized count changes by at most~$2z/m$.

Over all rounds this total change is at most
\[
 2\sqrt{2}\sum_{i=1}^{j}\sqrt{\frac{\ln(16tM2^i)}{M2^i}}
 \le C_1\sqrt{\frac{\ln(16tM)}{M}},
\]
where~$C_1$ is absolute, since~$\sum_{i\ge1}\sqrt{i+1}\,2^{-i/2}$ converges.
Taking~$K$ sufficiently large makes the right-hand side at most~$1/4$ for all~$t\ge1$.
Indeed,~$\ln(16tM)/M=\mathcal O((\ln K)/K)$ uniformly in~$t$.
In each round the normalized first count is therefore at most~$5/4$, which justifies the bound of~$2m$ copies used above.
The final normalized second count is at least~$1/4$, so every $r$-neighborhood is padded.
The final multiplicity is at most~$5M/4$, and discarding duplicate clusters can only lower it.
\end{proof}

\begin{proof}[Proof of \cref{covers-quadratic:thm:main}]
Apply the lemma to the random partition constructed above.
Its clusters have radius~$\mathcal O_{c,d}(r^2u)$, and the bound~$\ln t=\mathcal O_{c,d}(ru)$ gives multiplicity~$\mathcal O_{c,d}(ru)$.
\end{proof}

\paragraph{Algorithmic construction of the partition and cover.}
For fixed~$c,d,r,\Delta$, the proof gives a randomized algorithm with expected running time~$f(c,d,r,\Delta)n^{\mathcal O(1)}$.
Dvo\v r\'ak's constructive thin-overlay theorem produces the finite system used in \cref{covers-quadratic:lem:overlay} in polynomial time, with the parameter dependence absorbed in~$f$~\cite[Corollary~5.22]{DvorakThinOverlays}.
We can sample an overlay from this system, form the first partition, and apply the random shifts inside its parts, each of which has at most~$t$ vertices.
To generate a capped shift, count consecutive successes in independent trials with success probability~$\alpha=1-1/(10r)$, stopping at the first failure or after~$R$ successes.
The cutoff uses only a rational comparison, and the graph searches then use integer scores.
Take~$M=K\lceil\log_2 t\rceil$ for a sufficiently large absolute integer~$K$ and choose~$j$ so that~$N=2^jM$ is at least~$K\lceil\log_2 n\rceil$ and~$N=\mathcal O(\ln n+M)$.
Sample~$N$ independent partitions.
A Chernoff bound shows that, with probability at least one half, every $r$-neighborhood is padded in at least~$N/2$ samples, after increasing the absolute constant in~$N$.
We check this condition and repeat the sampling if it fails.

At each halving step, use the resampling algorithm of Moser and Tardos for the local lemma~\cite{MoserTardos2010}.
The independent variables are the colors of the cluster copies, and each bad event is a deviation of one of the two counts at a vertex.
An event involves at most~$2m$ variables, and each variable occurs in at most~$2t$ events, so an event depends on at most~$4tm$ others.
In the algorithm take~$z=\sqrt{2m\lceil\log_2(16tm)\rceil}$, so deviations can be tested by squaring and comparing integers.
This increases the threshold in the proof by at most an absolute factor, absorbed by increasing~$K$ in the choice of~$M$.
The Chernoff bound gives bad-event probability at most~$2(16tm)^{-2}$, which satisfies the local-lemma criterion with slack.
All events and their dependencies can be listed and checked in polynomial time in the sampled family size and~$t$.
The expected resampling time is therefore polynomial, and there are only~$\mathcal O(\ln N)$ halving steps.
Since~$t$ depends only on~$c,d,r,\Delta$, this proves the running time.

To construct the order, we use these clusters as our starting sets.
Each source has a cluster containing all paths of length at most~$r$ from it.
We next enlarge the clusters to control the points where short paths from outside can first enter them.

%% file: figures/app-shift.tex
% !TEX root = ../main.tex
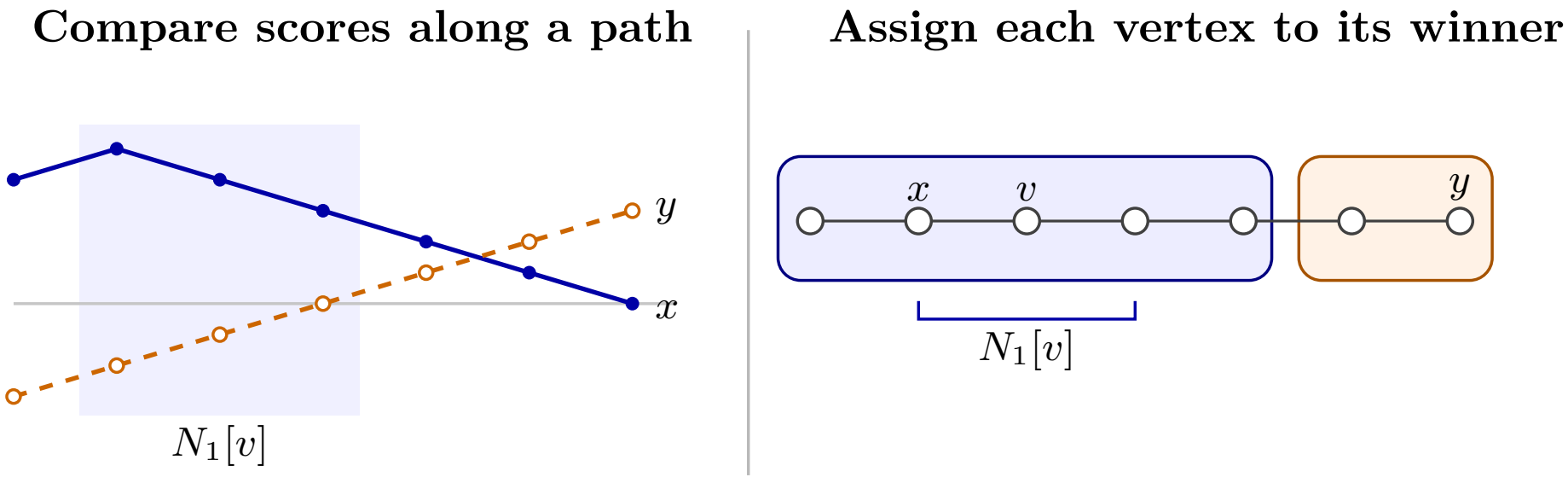
\begin{figure}[htbp]
\centering
\begin{tikzpicture}[manuscript illustration,
 first/.style={draw=blue!65!black,line width=1pt},
 second/.style={draw=orange!80!black,line width=1pt,dashed},
 head/.style={font=\small\bfseries,anchor=west}]
 \node[head] at (0,2.12) {Compare scores along a path};
 \begin{scope}[x=.8cm,y=.24cm,shift={(0,0)}]
  \draw[fill=blue!6,draw=none] (.64,-3.6) rectangle (3.36,5.78);
  \draw[gray!45] (0,0)--(6.4,0);
  \draw[first] (0,4)--(1,5)--(6,0);
  \draw[second] (0,-3)--(6,3);
  \foreach \i in {0,...,6}{
   \fill[blue!65!black] (\i,{5-abs(\i-1)}) circle (1.5pt);
   \draw[orange!80!black,fill=white] (\i,{\i-3}) circle (1.5pt);
  }
  \node[note,anchor=west] at (6.12,3) {$y$};
  \node[note,anchor=west] at (6.12,-.2) {$x$};
  \node[note,below] at (2,-3.58) {$N_1[v]$};
 \end{scope}
 \draw[gray!55] (5.7,-1.33)--(5.7,2.12);
 \begin{scope}[shift={(6.18,0)}]
  \node[head] at (0,2.12) {Assign each vertex to its winner};
  \draw[blue!50!black,fill=blue!7,rounded corners=5pt] (-.25,.18) rectangle (3.58,1.14);
  \draw[orange!65!black,fill=orange!10,rounded corners=5pt] (3.79,.18) rectangle (5.29,1.14);
  \draw[edge] (0,.64)--(5.04,.64);
  \foreach \i in {0,...,6} \node[dot] at (.84*\i,.64) {};
  \node[note,above] at (.84,.72) {$x$};
  \node[note,above] at (1.68,.72) {$v$};
  \node[note,above] at (5.04,.72) {$y$};
  \draw[blue!65!black] (.84,.02)--(.84,-.12)--(2.52,-.12)--(2.52,.02);
  \node[note,below] at (1.68,-.12) {$N_1[v]$};
 \end{scope}
\end{tikzpicture}
\caption{The shifts at~$x$ and~$y$ are five and three, and all other shifts are zero.
The curves show the two scores after subtracting the distance to the vertex in question.
At~$v$ the scores are four and minus one, and the lead of~$x$ stays positive at both neighbors of~$v$.}
\label{fig:app-shift}
\end{figure}

%% file: degree-enlargement.tex
% !TEX root = main.tex
\section{Enlarging the members of a cover}
\label{sec:degree-enlargement}

Suppose we have an $r$-neighborhood cover of~$G$ and want to use its clusters to order the vertices of~$G$.
If a cluster comes early in the order, a vertex outside it may strongly reach many of its vertices.
Closing the cluster under projections limits the number of points where a short path can first enter it, but several clusters may grow to include the same vertex.
To measure how much their closures overlap, give each vertex~$v$ a price~$w(v)\geq0$ and let~$w(X)$ be the sum of the prices of the vertices in~$X$.
A vertex in several closures contributes its price once to each of them.
Each cluster of the cover serves as the \emph{seed} for its own enlargement.

Let~$G$ have expansion bounded by~$f_{c,d}$.
Write~$\Delta$ for an upper bound on the maximum degree and~$u=\ln\Delta$.
The \emph{projection load} of~$X$ at radius~$r$ is the largest value of~$|\operatorname{Proj}_r^G(v,X)|$ over vertices~$v$ outside~$X$, or zero if~$X=V(G)$.
Thus we count first entries into~$X$ along short paths in the original graph.

Our next theorem shows that we can enlarge each seed to limit its projection load while keeping its radius and size under control.
For any choice of vertex prices, we can coordinate the enlargements so that the average multiplicity, weighted by these prices, stays small.

\begin{theorem}
\label{degree:thm:root-relative-weighted-closures}
Let~$r\ge1$ and~$R\ge0$ be integers and let~$(C_i)$ be a nonempty finite family of connected seeds, each of radius at most~$R$ about a specified center~$o_i$, such that each vertex belongs to at most~$D$ seeds.
There exist~$Q,J,P,\beta$ such that~$Q,J,P$ and~$\beta/\Delta$ are bounded by polynomials in~$r,R,D,u$ depending only on~$c,d$, and the following holds.
For every nonnegative vertex price function~$w$, there are enlargements~$X_i\supseteq C_i$ satisfying the following conditions.
\begin{enumerate}
\item every vertex of~$X_i$ has distance at most~$Q$ from~$o_i$ within the induced subgraph~$G[X_i]$, and the enlargement has size at most~$J|C_i|$,
\item each~$X_i$ has projection load at most~$\beta$ at radius~$r$ in~$G$,
\item the total price~$\sum_i w(X_i)$ is at most~$P\,w(V(G))$.
\end{enumerate}
\end{theorem}

In the next section, we use this weighted bound to choose one enlargement for each seed so that few enlargements contain any given vertex.

\input{figures/cover-enlargements}

The first two conditions in \cref{degree:thm:root-relative-weighted-closures} specify which enlargements are available for each seed before we know the vertex prices.
\Cref{fig:cover-enlargements} illustrates how the third condition counts the price of a vertex in two enlargements.
We begin by showing how to avoid a few expensive vertices while meeting these conditions.
We then use an order of~$G$ to decide which vertices each seed should avoid.

\subsection{Keeping a small set of vertices outside the closure}

To avoid a prescribed set of vertices, we simply delete them before applying the closure construction of Drange et al.~\cite{DrangeEtAl2016} from \cref{fractional:lem:short-closure}.
The key observation is that bounded maximum degree allows us to control the projection load even after we put these vertices back.

We recall some details of the construction that we will also need later.
The vertices of the closure are partitioned into connected \emph{blocks}.
Each vertex of the seed starts in a block of its own.
Whenever we add a block, we choose a prescribed number of edges from it to distinct older blocks.
We call these edges its \emph{contacts}.

The next lemma shows that avoiding up to~$q$ forbidden vertices preserves the bounds on closure size and distance to the seed while increasing the projection load bound by a factor of~$\Delta q+1$.

\begin{lemma}
\label{degree:prop:finite-forbidden-connected-closure}
Fix an integer~$r\ge1$ and a nonempty connected seed~$C$.
Let~$F\subseteq V(G)\setminus C$ have at most~$q$ vertices, and choose an integer~$\xi\geq\max\{1,2\nabla_{r-1}(G)\}$.
Set~$b=1+(r-1)\xi$.
There is a connected set~$X\supseteq C$ disjoint from~$F$ of size at most~$(1+b)|C|$ and projection load at most~$(\Delta q+1)\xi b$ at radius~$r$.
Every vertex of~$X$ can reach~$C$ inside~$G[X]$ in at most~$(2r-1)\lfloor\log_2(2|C|)\rfloor$ steps.
\end{lemma}

\begin{proof}
Run the block construction of \cref{fractional:lem:short-closure} on~$C$ in~$G-F$, with threshold~$\xi$.
Every depth-$(r-1)$ minor of~$G-F$ has density at most~$\xi/2$, so the same counting argument gives at most~$|C|$ new blocks, each of size at most~$b$ with~$\xi$ contacts to older blocks.
It also gives the stated distance to~$C$ inside~$G[X]$, so~$X$ is connected.
At termination an outside vertex in~$G-F$ has at most~$\xi b$ first entries into~$X$.

It remains to count the first entries that become possible when we put~$F$ back.
Fix~$v\notin X$ and a path of length at most~$r$ from~$v$ that first enters~$X$ at~$x$.
A path avoiding~$F$ gives one of the at most~$\xi b$ entries just counted.
Otherwise let~$y$ be the vertex immediately after the last visit to~$F$, as in \cref{fig:app-forbidden-closure}.
There are at most~$\Delta q$ choices for~$y$.
If~$y\in X$, then~$x=y$.
Otherwise the suffix from~$y$ to~$x$ is a first-entry path in~$G-F$.
Thus each choice of~$y$ gives at most~$\xi b$ entries, proving the bound~$(1+\Delta q)\xi b$.

\input{figures/app-forbidden-closure}
\end{proof}

\subsection{Representing a seed by one vertex}

To bound the number of enlargements containing a given vertex, we represent each seed by a single vertex.
For each seed~$C_i$, add a vertex~$a_i$ adjacent to every vertex of~$C_i$.
We call these new vertices \emph{apices} and put no edges between them.
Given an order~$L$ of~$G$, we call the first vertex of~$C_i$ in this order the \emph{anchor} of~$a_i$ and denote it by~$m_i$.
Insert the apices just before their respective anchors, in any order at a common anchor.
Denote the new graph by~$H$ and the resulting order by~$L^+$.

The next lemma shows that the strong reachability count at any vertex of~$H$ is at most~$D+1$ times the count at the corresponding vertex of~$G$ (the anchor in the case of an apex) at a larger radius.

\begin{lemma}
\label{degree:lem:anchored-apex-strong-lift}
For every integer~$\ell\geq1$ let~$t=(2R+1)\ell+2R$.
If~$x$ is an original vertex, put~$m(x)=x$, and if~$x=a_i$, put~$m(x)=m_i$.
Then
\[
 s_\ell(H,L^+,x)\leq (D+1)s_t(G,L,m(x)).
\]
\end{lemma}

\begin{proof}
Let~$b=m(x)$.
Consider a path in~$H$ witnessing that an earlier vertex is strongly~$\ell$-reachable from~$x$.
We turn this path into a walk in~$G$ starting at~$b$.
Whenever the path passes through an apex, its two neighbors lie in the same seed, so we can join them within that seed by a path of length at most~$2R$.
If~$x$ itself is an apex, first walk from~$b$ to its first contact inside its own seed.
The anchor of every internal apex is at least~$b$ since that apex follows~$x$.
Every vertex on the replacements therefore has position at least~$b$.
The same holds for the internal original vertices of the witness.

For an original endpoint~$y$, we now have a walk from~$b$ to~$y$.
If the endpoint is~$a_j$, continue from its last contact through~$C_j$ to~$m_j\leq_L b$, stopping at the first vertex~$y\leq_L b$ on this last segment.
The walk uses at most~$\ell$ original edges from the witness and at most~$\ell+1$ seed paths, each of length at most~$2R$.
If~$y=b$, charge the endpoint to~$b$ itself.
Otherwise, keep the suffix after the last visit to~$b$ and erase loops.
The result witnesses that~$y$ is strongly~$t$-reachable from~$b$.
The vertex~$x$ itself also counts among the reachable vertices, and we charge it to~$b$.
Each charged vertex can pay for itself as an original endpoint and for at most~$D$ apex endpoints, since in the latter case it belongs to their seeds.
\end{proof}

\subsection{Paying for all the enlargements}

To bound the total price, we charge each new block to its first vertex~$z$ in an order that we will choose.
Several seeds may charge the same vertex, but we will show that in this case~$z$ either strongly reaches the apices of those seeds in~$H$ or strongly reaches many earlier vertices in~$G$.
The preceding lemma bounds how many apices~$z$ can reach.
To handle the second case, we use a higher moment to bound the total weight of vertices with many reachable endpoints.

We apply \cref{degree:thm:monotone-dominating-moments} with~$k=1$ at radius~$t$.
Let~$E(t)=D_t$ be the factor by which the total weight can increase.
Write~$A_0(t)\ge1$ for the coefficient of~$p^2$ in the proof, before rounding any exponents up to integers.
Both~$E(t)$ and~$A_0(t)$ are bounded by polynomials in~$t$ depending only on~$c,d$.
Given nonnegative weights~$\nu$ and any integer~$p\geq1$, we can choose an order~$L$ and weights~$\rho\geq\nu$, nonincreasing along~$L$, such that, writing~$A=A_0(t)(p+1)^2$,
\begin{equation}
 \sum_v\rho(v)\leq E(t)\nu(V(G)),\qquad
 \sum_v\rho(v)s_t(G,L,v)^p\leq E(t)A^p\nu(V(G)).
 \label{eq:degree-moment}
\end{equation}

This order lets us pay for the whole block at its first vertex.
Indeed, if~$z$ comes first in a block~$B$ of size at most~$b$ and~$\rho\geq w$, then every vertex of~$B$ has price at most~$\rho(z)$, so~$w(B)\leq b\rho(z)$.

\begin{proof}[Proof of \cref{degree:thm:root-relative-weighted-closures}]
\emph{The choices available for a seed.}
An $h$-neighborhood in~$G$ has at most~$\Delta^{h+1}$ vertices.
Let~$M$ be the size of the largest seed.
In general~$M\le\Delta^{R+1}$, but a better size bound gives shorter paths in the argument below.
Define
\[
 L_* = 1+\lceil\log_2(2M)\rceil,\quad
 \ell=(2r-1)L_*+2r+1,\quad t=(2R+1)\ell+2R .
\]

We will follow at most~$L_*$ consecutive contact edges.
A route of this kind will have length at most~$\ell$ after we include the paths inside the blocks.
The larger radius~$t$ accounts for replacing each visit to an apex by a path in its seed, as in \cref{degree:lem:anchored-apex-strong-lift}.
An $\ell$-neighborhood contains at most~$\nu_\ell=\Delta^{\ell+1}$ vertices.

We choose the order of the moment~$p$ once, independently of the prices.
With~$E=E(t)$ and~$A=A_0(t)(p+1)^2$, take the integer thresholds
\[
 a=\lceil4(D+1)A\rceil,\qquad
 \xi=\lceil4cr^d+2+8A\rceil,\qquad b=1+(r-1)\xi .
\]

We need~$4^p\geq32ED\nu_\ell b$.
Although~$b$ depends on~$p$, it satisfies~$b\leq B_0(p+1)^2$, where~$B_0=1+r(4cr^d+3+8A_0(t))$.
Choose
\[
 p=\max\{8,\lceil\log_2(32ED\nu_\ell B_0)\rceil\}.
\]

Then~$2^p\ge32ED\nu_\ell B_0$ and~$2^p\ge(p+1)^2$, so multiplying gives the required inequality.
Since~$\ln M$,~$L_*$,~$\ell$,~$t$ and~$\ln\nu_\ell$ are polynomially bounded in~$r,R,u$, this choice of~$p$ is polynomially bounded in~$r,R,D,u$.

Call an enlargement of~$C_i$ \emph{admissible} if it meets the first two conclusions of the theorem with
\[
 Q=R+\ell,\qquad J=1+b,\qquad \beta=(\Delta a+1)\xi b .
\]

By \cref{degree:prop:finite-forbidden-connected-closure}, an admissible choice exists even if we prescribe up to~$a$ vertices outside~$C_i$ to avoid.
In the choice made by that lemma, every vertex is at distance at most \mbox{$(2r-1)\lfloor\log_2(2|C_i|)\rfloor<\ell$} from the seed inside the enlargement.
This stronger distance guarantee will be used twice below.

\emph{Which seeds are expensive?}
For each~$i$, take a least-price admissible enlargement~$Y_i$ and let~$c_i=w(Y_i)$ and~$T=\sum_i c_i$.
Our task is to bound~$T$ in terms of~$W=w(V(G))$.
If~$W=0$ all enlargements have price zero, and if~$T=0$ the chosen enlargements already give the desired bound.
We may therefore assume~$W,T>0$.
The order has to pay attention both to the original prices and to the seeds that contribute most to~$T$.
For this reason, put the scaled cost of each seed at its center, giving the vertex weights
\[
 \nu(v)=w(v)+\frac WT\sum_{i:o_i=v}c_i .
\]

They sum to~$2W$.
Choose~$L,\rho$ from \eqref{eq:degree-moment} and insert the apices in~$L$ as above.
The moment estimate gives
\begin{align}
 \sum_v\rho(v)s_t(G,L,v)&\leq2EAW,\notag\\
 \sum_{v:s_t(G,L,v)\geq h}\rho(v)&\leq 2EW(A/h)^p
       \qquad(h>0).\label{eq:degree-tail}
\end{align}

The first inequality follows by H\"older's inequality and the bound on~$\sum_v\rho(v)$.
For the second, each summand on the left contributes at least~$h^p\rho(v)$ to the~$p$-th moment.

If~$s_\ell(H,L^+,a_i)>a$, keep~$Y_i$ and call this seed exceptional.
By \cref{degree:lem:anchored-apex-strong-lift}, its anchor has~$s_t(G,L,m_i)>a/(D+1)$.
Moreover~$\rho(m_i)\geq\rho(o_i)\geq (W/T)c_i$, and a vertex anchors at most~$D$ seeds.
Consequently
\[
 \sum_{i\text{ exceptional}}c_i
 \leq \frac{DT}{W}\sum_{v:s_t(G,L,v)>a/(D+1)}\rho(v)
 \leq 2EDT\left(\frac{(D+1)A}{a}\right)^p\leq T/4 .
\]
The original choices for all exceptional seeds thus account for at most a quarter of~$T$.

For each other seed, forbid the original vertices strongly~$\ell$-reachable from~$a_i$ in~$H$.
There are at most~$a$ of them, and all precede~$a_i$, hence lie outside~$C_i$.
Construct~$X_i$ by \cref{degree:prop:finite-forbidden-connected-closure} with these forbidden vertices, keeping its blocks and contacts.
This choice is admissible and has the stated distance bound to the seed.
Every vertex of~$X_i$ now follows~$a_i$.
Indeed, from~$a_i$ we can enter its seed and reach any vertex of~$X_i$ in at most~$\ell$ steps inside~$\{a_i\}\cup X_i$.
On such a path the first vertex preceding~$a_i$, if one occurred, would have been forbidden.

\emph{Counting the seeds that charge an ordinary vertex.}
Consider a block added to~$X_i$ and let~$z$ be its first vertex in~$L$.
We claim that
\begin{equation}
 s_\ell(G,L,z)\geq\xi/2
 \quad\text{or}\quad
 a_i\in\SReach_\ell[H,L^+,z].
 \label{eq:degree-block-alternative}
\end{equation}

Use the contacts chosen when the blocks were added.
Call a block \emph{safe for~$z$} if all its vertices are at least~$z$ in~$L$.
The block containing~$z$ is safe.
Starting in that block, follow directed contacts to older safe blocks, as in \cref{fig:degree-contact}.
Let~$U_j$ consist of the blocks reached in at most~$j$ such steps.

\input{figures/degree-contact}

For~$j<L_*$, an unsafe block contacted from~$U_j$ gives an earlier endpoint for~$z$.
Walk along a safe route to the contact, enter the unsafe block, and continue inside it to the first vertex preceding~$z$.
This takes at most~$(j+1)(2r-1)+(2r-2)\leq\ell$ edges.
On this route the blocks get older at every step, so we visit each block only once and can take a simple path inside it.
All internal vertices therefore follow~$z$, and different unsafe blocks give different endpoints.
Thus if the first alternative in \eqref{eq:degree-block-alternative} fails, fewer than~$\xi/2$ unsafe blocks can be contacted.
Each nonseed block of~$U_j$ then has at least~$\xi/2$ selected contacts with safe blocks of~$U_{j+1}$.

Suppose we have yet to reach a seed in~$U_j$.
Counting these contacts inside~$U_{j+1}$ gives
\[
 (\xi/2)|U_j|\leq cr^d|U_{j+1}|.
\]

Each contact is counted at its newer end, and the contracted blocks form a depth-$(r-1)$ minor.
Since~$\xi\geq4cr^d$, the number of reached blocks at least doubles with each step.
Since~$X_i$ has at most~$2|C_i|$ blocks in total, this doubling must stop within~$L_*$ steps, when we reach a seed vertex through safe blocks.
The lifted safe route ends in one more edge to~$a_i$, has length at most~$(2r-1)L_*+1\leq\ell$, and all its internal vertices follow~$z$.
Its endpoint precedes~$z$ because every vertex of~$X_i$ follows~$a_i$.
This proves \eqref{eq:degree-block-alternative}.

\emph{Adding the prices.}
For a fixed vertex~$z$, at most one block of any one enlargement has first vertex~$z$.
If~$s_\ell(G,L,z)<\xi/2$, the apices in \eqref{eq:degree-block-alternative} therefore bound the number of blocks charging~$z$ by~$s_\ell(H,L^+,z)$.
Their combined price, summed over such~$z$, is at most
\[
 b\sum_z\rho(z)s_\ell(H,L^+,z)
 \leq b(D+1)\sum_z\rho(z)s_t(G,L,z)
 \leq 2Eb(D+1)AW .
\]

For every other~$z$, the seed of each block charging~$z$ meets its $\ell$-neighborhood.
The neighborhood has at most~$\nu_\ell$ vertices and each lies in at most~$D$ seeds.
Since~$t\geq\ell$, applying~\eqref{eq:degree-tail} bounds their total price by
\[
 bD\nu_\ell\sum_{z:s_\ell(G,L,z)\geq\xi/2}\rho(z)
 \leq 2EbD\nu_\ell(2A/\xi)^p W\leq W/4 .
\]

The seed vertices together cost at most~$DW$.
We have now constructed one admissible enlargement per seed, keeping the original choice on the exceptional seeds.
By minimality of~$T$,
\[
 T\leq T/4+\bigl(D+1/4+2Eb(D+1)A\bigr)W .
\]

Moving the first term to the left gives the required polynomial~$P$.
The bounds on~$Q,J$, and~$\beta$ follow from their definitions.
The factor of~$\Delta$ in~$\beta$ counts the possible neighbors immediately after the last forbidden vertex on a first-entry path in \cref{degree:prop:finite-forbidden-connected-closure}.
\end{proof}

%% file: figures/cover-enlargements.tex
% !TEX root = ../main.tex
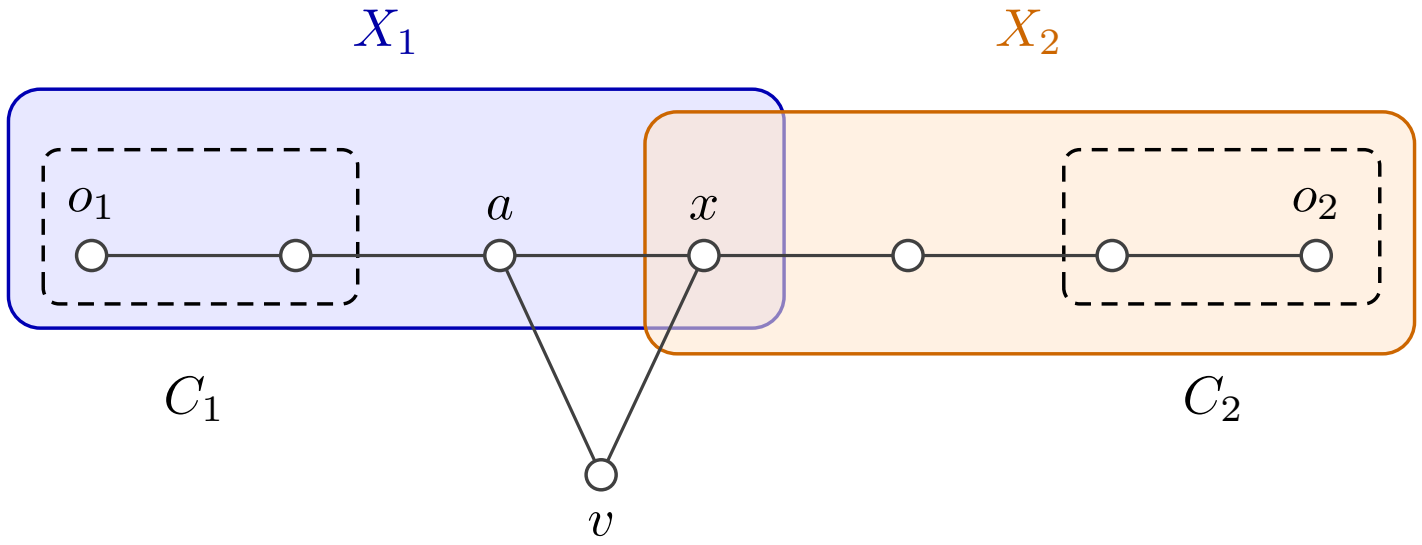
\begin{figure}[H]
\centering
\begin{tikzpicture}[manuscript illustration]
  \draw[rounded corners=6pt,draw=blue!70!black,fill=blue!9]
    (-.55,-.48) rectangle (4.58,1.10);
  \draw[rounded corners=6pt,draw=orange!80!black,fill=orange!20,fill opacity=.55]
    (3.66,-.65) rectangle (8.75,.95);
  \node[blue!65!black] at (1.95,1.48) {$X_1$};
  \node[orange!80!black] at (6.2,1.48) {$X_2$};
  \draw[densely dashed,rounded corners=3pt] (-.32,-.32) rectangle (1.76,.70);
  \draw[densely dashed,rounded corners=3pt] (6.43,-.32) rectangle (8.52,.70);
  \node at (.68,-.95) {$C_1$};
  \node at (7.42,-.95) {$C_2$};
  \draw[edge] (0,0) -- (8.1,0);
  \draw[edge] (2.7,0) -- (3.37,-1.45) -- (4.05,0);
  \foreach \x in {0,1.35,2.7,4.05,5.4,6.75,8.1}
    \node[dot] at (\x,0) {};
  \node[above] at (0,.10) {$o_1$};
  \node[above] at (2.7,.10) {$a$};
  \node[above] at (4.05,.10) {$x$};
  \node[above] at (8.1,.10) {$o_2$};
  \node[dot,label=below:$v$] at (3.37,-1.45) {};
\end{tikzpicture}
\caption{Two seeds (dashed outlines) and their enlargements.
Each seed has two vertices, and its enlargement has four vertices within distance three of the original center along the horizontal path.
At radius one, the outside vertex~$v$ projects onto exactly~$a$ and~$x$ in~$X_1$.
The shared vertex~$x$ contributes~$w(x)$ twice to~$w(X_1)+w(X_2)$.}
\label{fig:cover-enlargements}
\end{figure}

%% file: figures/app-forbidden-closure.tex
% !TEX root = ../main.tex
\begin{figure}[htbp]
\centering
\begin{tikzpicture}[manuscript illustration,
  route/.style={draw=blue!65!black,line width=1pt},
  seed/.style={circle,fill=blue!65!black,inner sep=2pt},
  fence/.style={draw=blue!55!black,fill=blue!6,rounded corners=7pt},
  head/.style={font=\small\bfseries,anchor=west}]
  \node[head] at (0,1.12) {Close the seed in $G-F$};
  \draw[fence] (1.45,-.45) rectangle (4.6,.64);
  \draw[route] (1.8,.06)--(2.65,.32)--(3.45,.05)--(4.19,.3);
  \foreach \x/\y in {1.8/.06,2.65/.32,3.45/.05,4.19/.3}
     \node[seed] at (\x,\y) {};
  \node[note] at (2.94,-.86) {in this example $X=C$};
  \draw[gray!55] (5.48,-1.05)--(5.48,1.18);
  \begin{scope}[shift={(6,0)}]
    \node[head] at (0,1.12) {Put $F$ back};
    \draw[fence] (3.7,-.45) rectangle (6.05,.64);
    \draw[gray!70!black,line width=.8pt] (.16,.1)--(.84,-.22)--(1.54,.13)--(2.19,-.22)--(2.89,.22);
    \draw[route] (2.89,.22)--(3.4,.13)--(4.23,.23);
    \foreach \x/\y in {.16/.1,.84/-.22,1.54/.13,2.89/.22,3.4/.13}
       \node[dot] at (\x,\y) {};
    \node[seed] at (4.23,.23) {};
    \node[draw=orange!70!black,fill=orange!27,rectangle,inner sep=2.3pt] at (2.19,-.22) {};
    \node[note,above] at (.16,.15) {$v$};
    \node[note,above] at (2.89,.26) {$y$};
    \node[note,above] at (4.23,.27) {$x$};
    \node[note] at (2.15,-.83) {last vertex of $F$};
    \node[note] at (5.55,-.18) {$X$};
  \end{scope}
\end{tikzpicture}
\caption{The ordinary closure bounds first entries into~$X$ along paths avoiding~$F$.
For a path that uses~$F$, start at the next vertex~$y$ after its last visit to~$F$.
The blue suffix avoids~$F$, so we can apply the same bound at~$y$.}
\label{fig:app-forbidden-closure}
\end{figure}
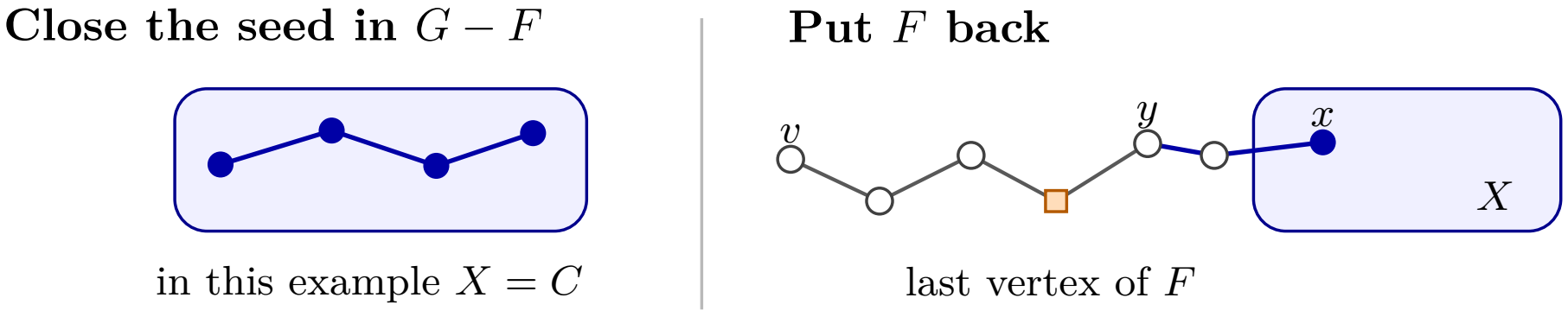

%% file: figures/degree-contact.tex
% !TEX root = ../main.tex
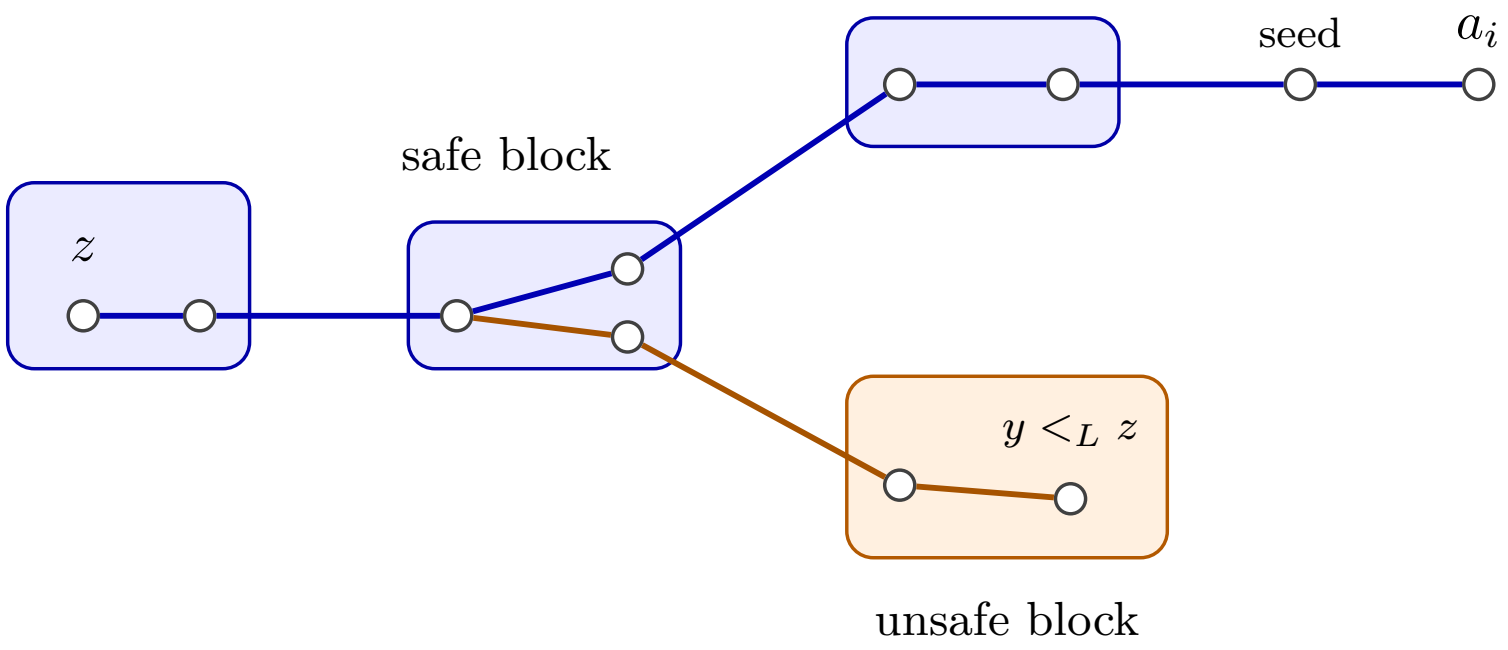
\begin{figure}[htbp]
\centering
\begin{tikzpicture}[manuscript illustration,
  safe/.style={draw=blue!65!black,fill=blue!8,rounded corners=5pt},
  unsafe/.style={draw=orange!70!black,fill=orange!12,rounded corners=5pt},
  route/.style={draw=blue!70!black,line width=1.1pt},
  turn/.style={draw=orange!65!black,line width=1.1pt}]
  \draw[safe] (-.55,-.47) rectangle (1.05,.76);
  \draw[safe] (2.1,-.47) rectangle (3.9,.5);
  \draw[safe] (5,1) rectangle (6.8,1.85);
  \draw[unsafe] (5,-1.72) rectangle (7.12,-.52);
  \node[dot] (z) at (-.05,-.12) {};
  \node[dot] (p) at (.72,-.12) {};
  \node[dot] (q) at (2.42,-.12) {};
  \node[dot] (s) at (3.55,.19) {};
  \node[dot] (b) at (3.55,-.26) {};
  \node[dot] (c) at (5.35,1.41) {};
  \node[dot] (d) at (6.43,1.41) {};
  \node[dot] (e) at (5.35,-1.24) {};
  \node[dot] (f) at (6.48,-1.33) {};
  \node[dot,label=above:{\scriptsize seed}] (seed) at (8,1.41) {};
  \node[dot,label=above:$a_i$] (apex) at (9.18,1.41) {};
  \draw[route] (z)--(p)--(q)--(s)--(c)--(d)--(seed)--(apex);
  \draw[turn] (q)--(b)--(e)--(f);
  \node at (-.05,.32) {$z$};
  \node[font=\scriptsize] at (6.48,-.88) {$y<_{L}z$};
  \node[note] at (2.75,.95) {safe block};
  \node[note] at (6.06,-2.12) {unsafe block};
\end{tikzpicture}
\caption{Follow the contacts from the first vertex~$z$ of an added block.
Every vertex in a safe block is at least~$z$ in the order.
If we enter an unsafe block, we find an earlier endpoint~$y$.
If we reach a seed through safe blocks, its apex~$a_i$ gives an earlier endpoint in the augmented graph.}
\label{fig:degree-contact}
\end{figure}

%% file: degree-order.tex
% !TEX root = main.tex
\section{Bounding strong coloring numbers in graphs of bounded degree}
\label{chap:degree}

We now have the two ingredients we need to order the vertices of a graph of bounded degree and polynomial expansion.
By \cref{covers-quadratic:thm:main}, we have a cover of small radius and multiplicity in which every $r$-neighborhood lies in some cluster.
By enlarging each cluster as in \cref{degree:thm:root-relative-weighted-closures}, we can also limit the number of points where a short path from outside can first enter it.
So far, however, we have only controlled the weighted average multiplicity of the enlargements.
We still have to choose the enlargements so that few of them contain any given vertex.

\subsection{Choosing the enlargements simultaneously}

For each seed, fix its center and its family of admissible enlargements.
We first use the total price bound to make a random choice whose expected multiplicity is small at each vertex.
We can choose the enlargements independently across seeds without changing these expectations.
Since each enlargement stays within distance~$Q$ of its center, the multiplicities at vertices more than~$2Q$ apart depend on disjoint sets of choices.

The next lemma shows that if we can keep the weighted average multiplicity at most~$P$ for any given vertex prices, then we can make a single choice of enlargements with multiplicity~$\mathcal O(P+(Q+1)\ln\Delta)$ at every vertex.

\begin{lemma}
\label{degree:prop:WCCR}
Let~$\Delta$ bound the maximum degree of~$G$.
Fix an integer radius~$Q\ge0$ and vertices~$o_1,\ldots,o_m$ of~$G$.
For each~$i$, let~$\mathcal F_i$ be a nonempty finite family of subsets of~$N_Q[o_i]$.
Suppose that for all nonnegative vertex prices~$w$ there is a choice~$X_i\in\mathcal F_i$ such that~$\sum_i w(X_i)\leq P\,w(V(G))$.
There is a choice from the same families of multiplicity at most
\[
 K=\left\lceil (e-1)P+(2Q+1)\ln\Delta+2\right\rceil .
\]
\end{lemma}

\begin{proof}
Consider the finite game in which one player chooses a tuple of enlargements and the other chooses a vertex.
The payoff to the second player is the number of chosen sets containing that vertex.
To choose a vertex at random, the second player assigns each vertex its probability of being chosen.
These probabilities form a nonnegative price vector of total one.
By hypothesis, for every such vector some tuple has expected payoff at most~$P$.
By the finite minimax theorem, there is a distribution on tuples with expected multiplicity at most~$P$ at each vertex.

For each seed~$i$, keep the probabilities that the distribution on tuples gives to its possible enlargements.
Now sample one enlargement~$X_i$ for each seed using these probabilities, making the choices independently across seeds.
The number~$N_v$ of sampled sets containing~$v$ has the same mean as before and is now a sum of independent indicators.
Writing~$p_i=\Pr(v\in X_i)$, independence gives
\[
 \mathbb E e^{N_v}
 =\prod_i\bigl(1+(e-1)p_i\bigr)
 \le \exp\!\left((e-1)\sum_i p_i\right)
 \le e^{(e-1)P}.
\]

Markov's inequality therefore bounds~$\Pr(N_v\ge K)$ by~$e^{-2}\Delta^{-(2Q+1)}$.
A set affecting the counts at both~$v$ and~$v'$ must have its center within distance~$Q$ of both vertices.
Thus the event at~$v$ depends only on choices disjoint from those for events outside~$N_{2Q}[v]$.
Including~$v$ itself, this neighborhood has at most~$\Delta^{2Q+1}$ vertices.
The symmetric Lov\'asz local lemma now gives positive probability that every count is smaller than~$K$~\cite{AlonSpencer2016}.
\end{proof}

\subsection{Assigning each vertex to its first cover member}

Once the cover members are ordered, we assign each vertex to the first member containing it.
We order the vertices according to their assigned members, using a local torso order within each group.
Consider a path witnessing strong $r$-reachability from a vertex~$v$.
If both endpoints are assigned to the same member, we replace each excursion outside that member by a weighted torso edge.
If the other endpoint is assigned to an earlier member, the path must stop when it first enters that member, since every vertex of that member precedes~$v$.
Every such earlier member meets any cover member containing the entire $r$-neighborhood of~$v$, as illustrated in \cref{fig:app-cover-order}.

\input{figures/app-cover-order}

The next lemma combines these observations to bound the strong coloring number in terms of the local strong coloring numbers, the projection load, and the number of earlier members that each cover member meets.

\begin{lemma}
\label{degree:prop:explicit-intersection-order-gluing}
Let~$Z_1,\ldots,Z_m$ be an ordered cover of~$G$ such that every $r$-neighborhood is contained in some~$Z_j$ and every~$Z_j$ meets at most~$q$ earlier members.
Suppose that each~$Z_i$ has outside projection load at most~$\beta$ at radius~$r$ and the exact weighted torso~$\mathcal M_{Z_i}(G)$ has strong~$r$-coloring number at most~$a$.
Then~$\scol_r(G)\leq a+q\beta$.
\end{lemma}

\begin{proof}
List the sets~$A_i=Z_i\setminus\bigcup_{h<i}Z_h$ in increasing order of~$i$, and within~$A_i$ list its vertices in the chosen torso order on~$Z_i$.
Fix a source~$v\in A_i$ and consider the vertices strongly~$r$-reachable from it.

For a reachable endpoint in~$A_i$, take a witnessing path from~$v$ and compress its excursions outside~$Z_i$.
The resulting weighted path in the torso has length at most~$r$.
Every internal vertex left in~$Z_i$ must belong to~$A_i$, since all other vertices of~$Z_i$ were placed before~$A_i$.
Each such internal vertex follows~$v$ in the local order, so the path witnesses strong reachability in the torso as well.
There are therefore at most~$a$ endpoints in~$A_i$, including~$v$ itself.

Choose a set~$Z_j$ containing all of~$N_r[v]$.
Since~$Z_i$ was the first set containing~$v$, we have~$j\geq i$.
An endpoint assigned to~$A_h$ with~$h<i$ lies both in~$Z_h$ and in $N_r[v]$, so~$Z_h$ meets~$Z_j$.
Since~$h<j$, at most~$q$ indices~$h$ can occur.
All vertices of~$Z_h$ precede~$v$, so the witnessing path first enters~$Z_h$ at its endpoint.
Each such~$h$ contributes at most~$\beta$ endpoints.
\end{proof}

\subsection{The dependence on maximum degree}

To remove the dependence on the number of vertices of~$G$, we apply \cref{fractional:thm:main-short} only inside a subgraph that realizes short paths for one cover member.
The maximum degree limits the size of this subgraph, and the estimate for the local order uses only the logarithm of that size.
We keep~$\Delta$ in the bound because it will depend on the excluded clique when we apply the theorem.

\BoundedDegreeTheorem*

\begin{proof}
Write~$u=\ln\Delta$ and let~$r\geq1$.
All polynomial bounds in this proof have coefficients and degrees depending only on~$c,d$.
By \cref{covers-quadratic:thm:main}, there is an $r$-neighborhood cover of radius~$R=\mathcal O_{c,d}(r^2u)$ and multiplicity~$D=\mathcal O_{c,d}(ru)$.
Use its clusters as seeds~$C_i$ and choose a center~$o_i$ of each.
The admissible enlargements from \cref{degree:thm:root-relative-weighted-closures} lie in the neighborhoods~$N_Q[o_i]$ and admit a choice of total price at most~$P\,w(V(G))$ for every~$w$.
By \cref{degree:prop:WCCR} we can choose one enlargement~$Z_i$ per seed so that the multiplicity is at most~$K$.
Both~$K$ and the radius bound~$Q$ are polynomially bounded in~$r,u$, and the projection load~$\beta$ is at most~$\Delta$ times a polynomial in~$r,u$.
Every enlargement contains its initial seed, so the cover is still padded.

\emph{Order the sets.}
Form the \emph{intersection graph} on their indices, joining~$i$ and~$j$ whenever~$i\ne j$ and~$Z_i$ meets~$Z_j$.
Applying \cref{fractional:lem:short-touching-density} to each nonempty subfamily bounds the density of every nonempty subgraph by~$K(1+8(Q+1)\nabla_Q(G))$, since intersecting sets touch.
Each nonempty subgraph therefore has a vertex of degree at most
\[
 q=\big\lfloor 2K(1+8(Q+1)\nabla_Q(G))\big\rfloor .
\]

We repeatedly delete a vertex of degree at most~$q$ and read the deletion order backwards.
In this order each set meets at most~$q$ earlier sets, where~$q$ is polynomially bounded in~$r,u$.

\emph{Order each local torso.}
Each~$Z_i$ lies in a $Q$-neighborhood, so $\ln|Z_i|\leq(Q+1)\ln\Delta$.
By \cref{fractional:lem:short-realizer-comparison}, there is an induced subgraph~$H_i$ of~$G$ such that
\begin{align*}
 |V(H_i)|&\leq[1+(r-1)\beta(1+8r\nabla_{r-1}(G))]|Z_i|,\\
 \scol_r(\mathcal M_{Z_i}(G))&\leq\beta\,\scol_{2r}(H_i).
\end{align*}

It follows that~$\ln|V(H_i)|$ is polynomially bounded in~$r,u$.
The subgraph~$H_i$ satisfies the same expansion bound as~$G$ at every depth.
We can therefore use \cref{fractional:thm:main-short} with~$k=1$ and radius~$2r$ to bound~$\scol_{2r}(H_i)$ by a polynomial in~$r,u$.
Thus the local torso widths are bounded by~$\Delta$ times a polynomial in~$r,u$.
Let~$a$ be the largest of these widths.

Finally \cref{degree:prop:explicit-intersection-order-gluing} gives~$\scol_r(G)\leq a+q\beta$.
Both terms are at most~$\Delta$ times a polynomial in~$r,u$.
Hence there are constants~$C,a_0,b_0$ depending only on~$c,d$ with
\begin{equation}\label{degree:eq:sharper-bound}
 \scol_r(G)\le C\Delta r^{a_0}(\ln\Delta)^{b_0}.
\end{equation}
For fixed~$b_0$, a constant times~$\Delta$ bounds the last factor.
This proves the theorem.
\end{proof}

\paragraph{Constructing the order algorithmically.}
Construct the cover using the algorithm in \cref{chap:covers-quadratic}.
As in \cref{sec:computing-distributions}, we can use integer upper bounds for the expansion parameters and for the constants and exponents in the polynomial bounds when computing the cutoffs.
Each admissible enlargement lies in a $Q$-neighborhood in a graph of maximum degree~$\Delta$, so the number of its vertices is bounded solely in terms of~$c,d,r,\Delta$.
For each seed, enumerate all subsets of that neighborhood containing the seed and check the size, connectivity, radius about its specified center, and projection-load conditions in \cref{degree:thm:root-relative-weighted-closures} by graph searches.
The theorem guarantees that the valid choices admit distributions with expected multiplicity at most~$P$ at every vertex.
Use one probability variable for each seed and each valid enlargement, require the probabilities for each seed to sum to one, and minimize a common upper bound on the expected multiplicity at every vertex.
This program has at most~$f(c,d,r,\Delta)n^{\mathcal O(1)}$ variables and constraints, and the minimax argument in \cref{degree:prop:WCCR} bounds its optimum by~$P$.

Implement the local-lemma step in \cref{degree:prop:WCCR} using the Moser-Tardos resampling algorithm~\cite{MoserTardos2010}.
Take~$Q$ to be an integer radius bound.
Writing~$P^*$ for the rational optimum of the linear program, use the integer threshold~$\lceil 2P^*\rceil+(2Q+1)\lceil\log_2\Delta\rceil+2$.
This is at least the threshold in the proof with~$P=P^*$ and satisfies the same polynomial bound.
Each independent variable chooses one enlargement, and the bad event at a vertex is that its multiplicity reaches this threshold.
The candidate sets lie in $Q$-neighborhoods, so we can list and check the events and their dependencies in parameter-dependent polynomial time.
The probability and dependency bounds in that lemma satisfy the local-lemma criterion with slack, giving polynomial expected resampling time.

Construct the intersection graph of the chosen enlargements and compute its order by repeatedly deleting a vertex of minimum degree, as in the theorem proof.
Each enlargement has parameter-bounded size, so exhaustive search finds an optimal order of its exact weighted torso.
In particular, this order satisfies the width bound proved above.
Finally, \cref{degree:prop:explicit-intersection-order-gluing} combines these orders into an order of~$G$.
All searches, linear programs, and resampling steps take expected time~$f(c,d,r,\Delta)n^{\mathcal O(1)}$, after increasing~$f$ if necessary.

%% file: figures/app-cover-order.tex
% !TEX root = ../main.tex
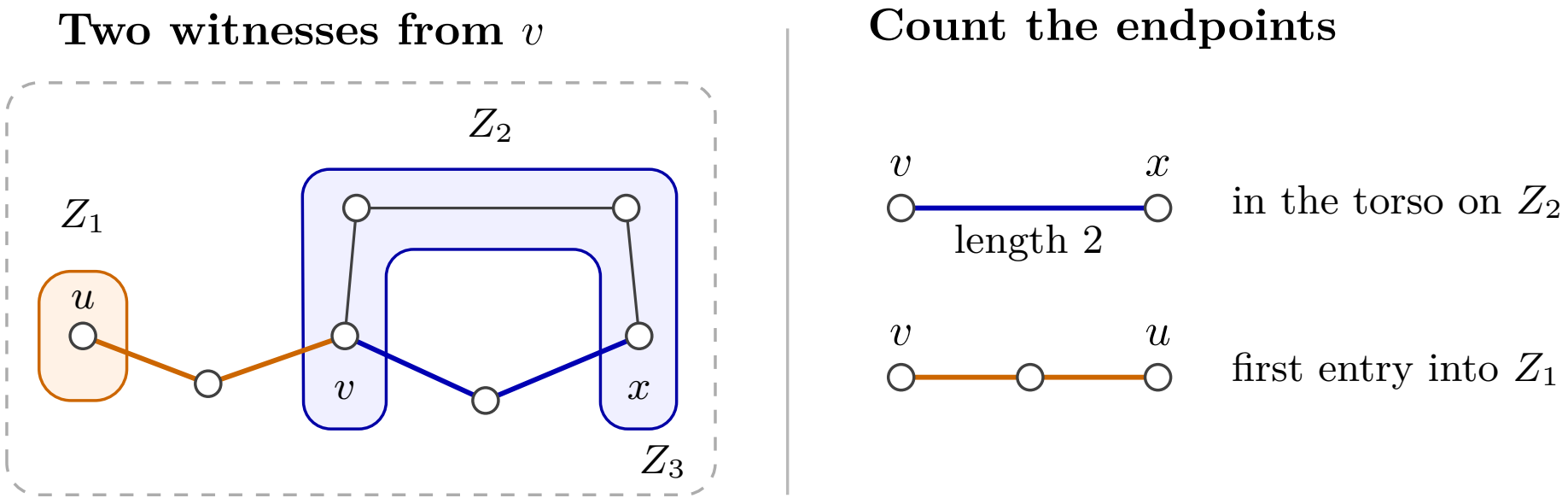
\begin{figure}[htbp]
\centering
\begin{tikzpicture}[manuscript illustration,
   early/.style={draw=orange!80!black,fill=orange!10,rounded corners=7pt},
   local/.style={draw=blue!65!black,fill=blue!6,rounded corners=6pt},
   patha/.style={draw=orange!80!black,line width=1.1pt},
   pathb/.style={draw=blue!70!black,line width=1.1pt},
   head/.style={font=\small\bfseries,anchor=west}]
 \node[head] at (0,2.38) {Two witnesses from $v$};
 \draw[gray!65,rounded corners=7pt,dashed] (-.25,-1.23) rectangle (5.24,1.96);
 \draw[early] (.00,-.5) rectangle (.68,.5);
 \draw[local] (2.05,-.72)--(2.04,1.29)--(4.94,1.29)--(4.94,-.72)
    --(4.35,-.72)--(4.35,.67)--(2.69,.67)--(2.69,-.72)--cycle;
 \draw[edge] (2.37,0)--(2.46,.99)--(4.55,.99)--(4.65,0);
 \draw[patha] (.34,0)--(1.31,-.37)--(2.37,0);
 \draw[pathb] (2.37,0)--(3.46,-.50)--(4.65,0);
 \foreach \x/\y in {.34/0,1.31/-.37,2.37/0,3.46/-.50,4.65/0,2.46/.99,4.55/.99}
    \node[dot] at (\x,\y) {};
 \node[note] at (.34,.28) {$u$};
 \node[note] at (2.37,-.42) {$v$};
 \node[note] at (4.65,-.42) {$x$};
 \node[note] at (.34,.93) {$Z_1$};
 \node[note] at (3.5,1.63) {$Z_2$};
 \node[note,anchor=east] at (5.1,-.97) {$Z_3$};
 \draw[gray!55] (5.8,-1.23)--(5.8,2.38);
 \begin{scope}[shift={(6.28,0)}]
  \node[head] at (0,2.38) {Count the endpoints};
  \draw[pathb] (.4,.99)--(2.39,.99);
  \node[dot,label=above:$v$] at (.4,.99) {};
  \node[dot,label=above:$x$] at (2.39,.99) {};
  \node[note] at (1.39,.72) {length $2$};
  \node[note,anchor=west] at (2.88,1.04) {in the torso on $Z_2$};
  \draw[patha] (.4,-.32)--(1.4,-.32)--(2.39,-.32);
  \node[dot,label=above:$v$] at (.4,-.32) {};
  \node[dot] at (1.4,-.32) {};
  \node[dot,label=above:$u$] at (2.39,-.32) {};
  \node[note,anchor=west] at (2.88,-.27) {first entry into $Z_1$};
 \end{scope}
\end{tikzpicture}
\caption{Assign each vertex to its first cover member in the order~$Z_1,Z_2,Z_3$, and place~$x$ before~$v$ inside~$Z_2$.
The dashed set~$Z_3$ contains all of~$N_2[v]$.
The two internal vertices on the colored paths belong only to~$Z_3$, so both follow~$v$.
The blue endpoint is counted by the local torso, and the orange endpoint by a projection onto an earlier member meeting~$Z_3$.}
\label{fig:app-cover-order}
\end{figure}

%% file: topological-minors.tex
\section{From bounded degree to an excluded topological minor}
\label{sec:topological-minors}

To extend the bounded-degree estimate, we combine orders along a tree decomposition as in our survey~\cite[Theorem~4.2 and Section~4.3]{SiebertzSurvey}.
This argument goes back to our work with Pilipczuk on centered colorings~\cite{PilipczukSiebertzCentered2021}.
We order the pieces of a tree decomposition from the root down.
If neighboring pieces meet in at most~$a$ vertices, their intersection contributes at most~$a$ additional endpoints to strong reachability.
It remains to bound the number of endpoints inside a single piece.

Here the structure theorem of Grohe and Marx~\cite{GroheMarx} gives two kinds of pieces.
In one we can use the known bound for graphs excluding a minor.
In the other we place a few vertices of large degree first and apply our bounded-degree estimate.
For this application we must preserve the expansion bound, so we give each connection through a neighboring piece its shortest possible length and realize short connections in a subgraph of the original graph.

\subsection{What a path sees in one bag}

Recall that a tree decomposition of~$G$ assigns a nonempty set~$B_t\subseteq V(G)$, called a \emph{bag}, to each node~$t$ of a tree~$\mathcal T$.
For each vertex of~$G$, the nodes whose bags contain it induce a nonempty subtree of~$\mathcal T$, and every edge of~$G$ has both ends in a common bag.
For each edge~$tt'$ of~$\mathcal T$, the intersection~$B_t\cap B_{t'}$ is the corresponding \emph{adhesion set}.
The \emph{adhesion} of the decomposition is the maximum size of an adhesion set, or zero if~$\mathcal T$ has only one node.
The \emph{ordinary torso}~$H_t$ is obtained from~$G[B_t]$ by completing~$B_t\cap B_{t'}$ to a clique for each neighbor~$t'$ of~$t$ in~$\mathcal T$.

Here we need the quantitative version of the structure theorem of Grohe and Marx due to Erde and Wei\ss auer~\cite[Theorem~4]{ErdeWeissauer}.
If~$G$ contains no subdivision of~$K_h$, it has a tree decomposition of adhesion less than~$h^2$ in which each ordinary torso satisfies at least one of the following conditions.
\begin{enumerate}[label=\textup{(\roman*)},nosep]
\item It excludes~$K_{2h^2}$ as a minor.
\item It has fewer than~$h^2$ vertices of degree at least~$2h^4$.
\end{enumerate}

Root the decomposition tree and let~$\gamma_t$ be the union of~$B_t$ and the bags below it.
We write~$F_t=G[\gamma_t]$ for the subgraph on these vertices, called the \emph{cone} at~$t$, and~$\sigma_t$ for the adhesion set between~$t$ and its parent, with~$\sigma_t=\varnothing$ at the root.
The subtree condition tells us how a path can leave~$F_t$.
A vertex of~$\gamma_t\setminus\sigma_t$ occurs only in bags at or below~$t$, so a path from this vertex to a vertex outside~$\gamma_t$ must pass through~$\sigma_t$.
Similarly, each component of~$F_t-B_t$ lies below a single child~$s$ of~$t$, and all its neighbors in~$B_t$ belong to~$B_t\cap B_s$.

Suppose a path in~$F_t$ leaves~$B_t$ and then returns to it, as in \cref{fig:topological-excursion}.
We join its two ends in the bag and give this edge the length of a shortest such excursion.
This gives the exact weighted torso~$\mathcal M_{B_t}(F_t)$ of \cref{sec:ordering-pieces}, which we call the \emph{weighted cone torso} at~$t$.
Each edge of~$G[B_t]$ has length one in this torso.
An excursion through a component of~$F_t-B_t$ joins two vertices in the adhesion set of one child, so its endpoints are also adjacent in the ordinary torso~$H_t$.

\input{figures/topological-excursion}

The survey bounds the strong coloring number by the adhesion plus the largest strong coloring number of an ordinary torso~\cite[Theorem~4.2]{SiebertzSurvey}.
Its ordering argument also works for weighted cone torsos.
We give the argument to show where the edge lengths enter.

\begin{lemma}\label{degree:lem:topological-metric-gluing}
Suppose a rooted tree decomposition has adhesion at most~$a$, and that every weighted cone torso has an order of width at most~$w$ at radius~$r$.
Then~$\scol_r(G)\le a+w$.
\end{lemma}

\begin{proof}
Assign each vertex to its highest bag, which is unique because the bags containing it form a subtree.
We visit the nodes of~$\mathcal T$ in any order that puts ancestors before descendants.
At each node~$t$ we list the vertices assigned to it, namely those in~$B_t\setminus\sigma_t$, in their local order.

Fix a vertex~$v$ assigned to~$t$, and consider a path that witnesses strong reachability from~$v$.
All vertices in~$\sigma_t$ come before~$v$, so the path can meet~$\sigma_t$ only at its endpoint.
This gives at most~$a$ possible endpoints in~$\sigma_t$.

A witness that avoids~$\sigma_t$ stays in~$F_t$.
Its endpoint must belong to~$B_t\setminus\sigma_t$, since every vertex of~$\gamma_t\setminus B_t$ is assigned to a descendant of~$t$ and comes after~$v$.
Replace each excursion outside the bag by its edge in the weighted cone torso.
The path obtained in this way is no longer than the original path, and each of its internal vertices still follows~$v$ in the local order.
There are therefore at most~$w$ endpoints outside~$\sigma_t$, including~$v$ itself, as required.
\end{proof}

\subsection{Ordering the two kinds of bags}

We now prove \cref{degree:thm:topological-polynomial-strong} using the sharper degree estimate~\eqref{degree:eq:sharper-bound} from the proof of \cref{degree:thm:joint-maximum-degree-strong-bound}.
Write~$P_{c,d}(s,u)=Cs^{a_0}u^{b_0}$ for the factor multiplying~$\Delta$ in that estimate.
For every graph~$J$ with expansion bounded by~$f_{c,d}$ and maximum degree at most~$\Delta$, it gives
\[
 \scol_s(J)\le \Delta P_{c,d}\bigl(s,\ln\Delta\bigr).
\]
We will use the estimate only on subgraphs of~$G$.

\ExcludedTopologicalMinorTheorem*

\begin{proof}
Fix~$r\ge1$ and take the decomposition of Erde and Wei\ss auer.
Set~$A=h^2$, so every adhesion set has size at most~$A$.
For each remaining bag~$B_t$ we construct an order of its weighted cone torso.

\emph{A torso excluding a clique minor.}
If the ordinary torso~$H_t$ excludes~$K_{2h^2}$ as a minor, the bound of van den Heuvel, Ossona de Mendez, Quiroz, Rabinovich and Siebertz~\cite[Corollary~1.3]{VanDenHeuvelEtAl2017} gives an order of~$H_t$ whose width at radius~$r$ is at most
\[
 m(r,h)=\binom{2h^2-1}{2}(2r+1).
\]
Every edge of the weighted cone torso also belongs to~$H_t$ and has length at least one.
A path of weighted length at most~$r$ therefore has at most~$r$ edges in~$H_t$, so the same order works in the weighted cone torso.

\emph{A torso with few vertices of large degree.}
Let~$Z$ be the set of vertices of~$H_t$ of degree at least~$2h^4$.
In this case~$|Z|<A$, and we place these vertices first.
For a source outside~$Z$, a path witnessing strong reachability can meet~$Z$ only at its endpoint, so it remains to count the endpoints of paths that avoid~$Z$.

If~$B_t=Z$, any order of the bag has width at most~$|Z|$, so assume that~$B=B_t\setminus Z$ contains a vertex.
In~$F_t-Z$, choose one shortest path for each edge of the weighted cone torso on~$B$ of length at most~$r$, requiring its internal vertices to lie outside the bag.
Let~$J$ be the union of these paths together with~$B$.
Removing~$Z$ preserves the weights of these edges, since an excursion between their ends already avoids every other bag vertex.

A vertex in~$B$ has degree less than~$2h^4$ in~$J$, since only paths for incident torso edges use it.
If~$x$ is outside~$B$, both ends of every chosen path through~$x$ lie in the adhesion set of a single child.
There are at most~$\binom{A}{2}$ unordered pairs of possible ends, and each pair contributes at most two edges at~$x$.
Thus~$J$ has maximum degree at most~$\Delta_*=2h^4$.
As a subgraph of~$G$, it satisfies the original expansion bound.

The exact torso of~$B$ in~$J$ has the same edges and weights up to~$r$ as the weighted cone torso restricted to~$B$.
One inequality follows from~$J\subseteq F_t-Z$, and the chosen shortest paths give the other.
Every outside vertex of~$J$ has at most~$A$ projections onto~$B$.
Apply \cref{fractional:lem:short-realizer-comparison} in~$J$, and use the fact that restricting a vertex order to a subgraph can only decrease its width.
We obtain
\[
 \scol_r(\mathcal M_B(J))\le A\,\scol_{2r}(J)
 \le A\Delta_* P_{c,d}\bigl(2r,\ln\Delta_*\bigr).
\]
Here the order transfers through representatives of the bag vertices, as in the comparison of coloring numbers under shallow minors by Hickingbotham and Wood~\cite{HickingbothamWood}.
After listing~$Z$, use this order on~$B$.
A source in~$Z$ can strongly reach only vertices of~$Z$, and every other source has at most~$|Z|$ additional endpoints there.

By \cref{degree:lem:topological-metric-gluing}, putting all bag orders together gives
\[
 \scol_r(G)\le A+\max\!\left\{ m(r,h),\,
     A+A\Delta_* P_{c,d}\bigl(2r,\ln\Delta_*\bigr)\right\}.
\]
The constants in~$P_{c,d}$ depend only on the expansion bound.
Since~$A=h^2$, the factor~$A\Delta_*$ is~$\mathcal O(h^6)$.
The remaining dependence on~$h$ is a fixed power of~$\ln h$, which is at most a constant times~$h$ for~$h\ge2$.
We can therefore choose a coefficient~$C>0$ and an exponent~$a\ge1$, both depending only on~$c$ and~$d$, such that~$\scol_r(G)\le C h^7r^a$.
If the excluded topological minor is an arbitrary fixed graph~$H$, take~$h=\max\{2,|V(H)|\}$.
A subdivision of~$K_h$ contains a subdivision of~$H$, so the same conclusion applies.
\end{proof}

\paragraph{Constructing the order algorithmically.}
Erde and Wei\ss auer explain how to construct their decomposition in time~$n^{g(h)}$ for a computable function~$g$~\cite[discussion after the proof of Theorem~4]{ErdeWeissauer}.
For each bag, breadth-first search computes the excursion lengths and the realizing paths needed above.
Count the vertices of degree at least~$2h^4$ in each ordinary torso.
If there are at least~$h^2$, the torso excludes~$K_{2h^2}$ as a minor, and the shortest-path decomposition of van den Heuvel et al. constructs the required order in polynomial time for fixed~$h$~\cite{VanDenHeuvelEtAl2017}.
Otherwise we place the high-degree vertices first.
If any bag vertices remain, we construct~$J$ as in the proof and apply the bounded-degree algorithm of \cref{chap:degree}, since~$J$ has maximum degree at most~$2h^4$ and inherits the expansion bound from~$G$.
The representative construction in \cref{fractional:lem:short-realizer-comparison} transfers this order to the weighted cone torso in polynomial time.
Finally, the root-to-leaf traversal in \cref{degree:lem:topological-metric-gluing} combines the bag orders.
The decomposition algorithm outputs at most~$n^{g(h)}$ bags, and each bag takes expected time~$f(c,d,r,h)n^{g_1(h)}$ for a computable function~$g_1$.
Including the decomposition step gives the stated bound, after increasing~$f$ and~$g$ if necessary.

%% file: figures/topological-excursion.tex
% !TEX root = ../main.tex
\begin{figure}[htbp]
\centering
\begin{tikzpicture}[font=\small,line width=.65pt,
 root/.style={circle,draw=black!75,fill=white,inner sep=2.3pt},
 inside/.style={circle,draw=black!75,fill=blue!18,inner sep=1.8pt},
 walk/.style={line width=1pt,black!80}]
\begin{scope}[xshift=-3.25cm]
  \node[root] (parent) at (0,1.65) {};
  \node[root,fill=orange!22,label=right:$t$] (bag) at (0,.82) {};
  \node[inside] (child) at (-.48,-.07) {};
  \node[root] (sibling) at (.55,-.07) {};
  \node[inside] (descendant) at (-.78,-.81) {};
  \draw[black!60] (parent)--(bag)--(sibling);
  \draw[blue!65!black,thick] (bag)--(child)--(descendant);
  \node[font=\footnotesize,below] at (0,-1.0) {rooted decomposition};
\end{scope}
\draw[-{Stealth[length=2mm]},black!55] (-2.05,.55)--(-1.35,.55);
\begin{scope}
  \filldraw[draw=black!40,fill=orange!10,rounded corners=4pt]
    (-.55,.65) rectangle (3.9,1.62);
  \node[left] at (-.58,1) {$B_t$};
  \filldraw[draw=blue!55!black,dashed,fill=blue!5,rounded corners=7pt]
    (-.25,-.94) rectangle (2.57,-.16);
  \node[below,font=\footnotesize] at (1.16,-.97) {one component of $F_t-B_t$};
  \foreach \id/\x/\name in {x/0/x,y/2.32/y,w/3.45/w}
    \node[root,label=above:$\name$] (bag\id) at (\x,1) {};
  \foreach \id/\x in {a/.10,b/1.16,c/2.22}
    \node[inside] (int\id) at (\x,-.55) {};
  \draw[walk] (bagx)--(inta)--(intb)--(intc)--(bagy)--(bagw);
\end{scope}
\draw[-{Stealth[length=2mm]},black!55] (4.20,.55)--(5.05,.55);
\begin{scope}[xshift=5.48cm]
  \foreach \id/\x/\name in {x/0/x,y/1.85/y,w/3.25/w}
    \node[root,label=above:$\name$] (torso\id) at (\x,.55) {};
  \draw[walk] (torsox)--node[below] {$4$} (torsoy)--node[below] {$1$} (torsow);
  \node[below,font=\footnotesize] at (1.62,-.44) {weighted cone torso};
\end{scope}
\end{tikzpicture}
\caption{The blue subtree on the left lies below a child of~$t$.
In the middle, the path from~$x$ to~$w$ enters this subtree and returns to the bag at~$y$.
Between~$x$ and~$y$ the path has four edges and passes through a single component below the bag, whose only neighbors in the bag are~$x$ and~$y$.
The weighted torso replaces this part of the path by the edge~$xy$ of length four and keeps the edge~$yw$ of length one.}
\label{fig:topological-excursion}
\end{figure}
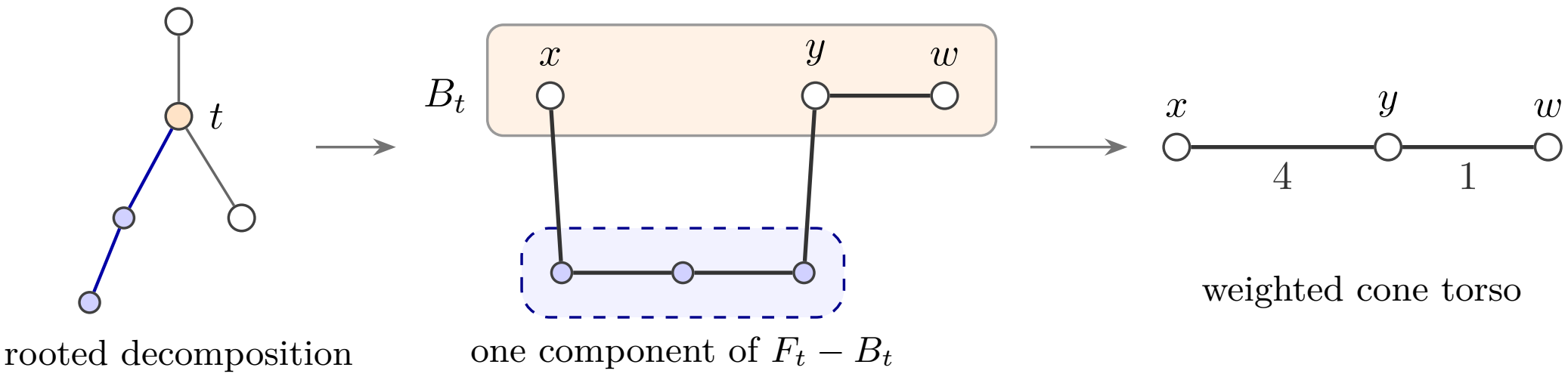

%% file: conclusion-short.tex
% !TEX root = main.tex
\section{Concluding remarks}\label{sec:conclusion}

We introduced fractional strong coloring numbers and proved that a graph class has polynomial expansion if and only if its fractional strong coloring numbers grow at most polynomially with the radius.
We also characterized polynomial expansion by random vertex deletion and gave deterministic polynomial-time algorithms to compute the distributions on vertex orders and deletion sets.
For classes of polynomial expansion with bounded maximum degree and, more generally, for those that exclude a fixed topological minor, we proved polynomial bounds on the strong coloring numbers themselves.

When we finished the first draft of this paper, the following question of Joret and Wood was still open in general~\cite[Problem~9]{EsperetRaymond2018}.

\begin{question}
For every~$c\geq1$ and~$d\geq0$, does there exist a polynomial~$P_{c,d}$ such that every graph~$G$ with expansion bounded by~$f_{c,d}$ satisfies~$\scol_r(G)\leq P_{c,d}(r)$ for every integer~$r\geq1$?
\end{question}

We also repeat a related question from our survey~\cite[Problem~3.20 in the full version]{SiebertzSurvey}.
Our bounded-degree theorem uses an expansion bound at every depth, whereas we asked whether it suffices to control the density of shallow minors at depth~$r$ alone.

\begin{question}
Is there a polynomial~$p$ in three variables such that every graph~$G$ of maximum degree~$\Delta$ satisfies
\[
  \scol_r(G)\le p\bigl(r,\nabla_r(G),\Delta\bigr)
\]
for every integer~$r\ge1$?
\end{question}

In the meantime we have answered both questions in the affirmative~\cite{SiebertzResolved}.
In fact, for every graph~$G$ we can compute in polynomial time a single order~$L$ such that~$\scol_r(G,L)\le C(r\nabla_{r-1}(G))^6$ for every integer~$r\ge1$, where~$C$ is an absolute constant.

In the same paper we use this order to construct $r$-neighborhood covers of radius at most~$3r-1$ and polynomial multiplicity on every class of polynomial expansion.
For bounded maximum degree the bound on the multiplicity obtained here is still considerably better, as it is linear in~$r$, at the expense of a quadratic bound on the radius.

%% file: appendix-touching-pairs.tex
% !TEX root = main.tex
\section{Density of the graph of touching pairs}\label{app:touching-pairs}

\TouchingPairDensity*

\begin{proof}
Choose a rooted spanning tree of depth at most~$s$ in each set.
There are at most~$b|I|$ pairs for which one root belongs to the other set.
For each remaining touching pair choose two root paths ending at a common vertex or at opposite ends of a contact edge.
They use at most~$2s+2$ vertices.
Select the sets independently with probability~$p=1/(4b(s+1))$.
Conditional on selecting both sets of our pair, the probability that a third selected set meets these two paths is at most~$p b(2s+2)=1/2$ by the union bound.
The event we want is illustrated in \cref{fig:closure-touching}.

Process the selected sets in a fixed order.
In each tree keep the vertices whose paths to the root avoid all previously kept vertices.
The resulting nonempty trees are disjoint and have depth at most~$s$.
If both sets of a pair are selected and no third selected set meets their two paths, the earlier set keeps its whole chosen path.
The later set keeps its root because that root lies outside the earlier set.
Its chosen path either survives or first meets the earlier tree along an edge from a surviving vertex.
In either case the two trees are adjacent.
Thus if~$e$ denotes the number of pairs under consideration, contracting the surviving trees gives at least~$p^2e/2$ edges in expectation and at most~$p|I|$ vertices in expectation.
Whenever a tree survives, the graph obtained by contraction is a depth-$s$ minor, and its number of edges is at most~$\nabla_s(G)$ times its number of vertices.
If no tree survives, both counts are zero.
It follows that~$p^2e/2\le \nabla_s(G)p|I|$.
Adding back the pairs counted at the start and substituting our value of~$p$ gives the bound.
\end{proof}

\input{figures/closure-touching}

%% file: figures/closure-touching.tex
% !TEX root = ../main.tex
\begin{figure}[htbp]
\centering
\begin{tikzpicture}[manuscript illustration,
    title/.style={font=\small\bfseries},
    lefttree/.style={blue!68!black,line width=1.2pt},
    righttree/.style={orange!80!black,line width=1.2pt},
    root/.style={rectangle,draw=black!70,fill=white,inner sep=2pt}]
 \foreach \shift/\heading in {0/Choose a witness,4.05/Sample the sets,8.1/Trim the trees}{
   \begin{scope}[xshift=\shift cm]
     \node[title] at (1.27,1.35) {\heading};
     \draw[edge] (0,0)--(2.54,0);
     \foreach \x in {.635,1.27,1.905}\node[dot] at (\x,0) {};
     \foreach \x in {0,2.54}\node[root] at (\x,0) {};
   \end{scope}
 }
 \foreach \shift in {0,4.05}{
   \begin{scope}[xshift=\shift cm]
     \draw[lefttree] (0,.1) to[out=65,in=115] (1.27,.1);
     \draw[righttree] (1.27,-.1) to[out=-65,in=-115] (2.54,-.1);
     \node[note,text=blue!68!black] at (.20,.70) {$C_i$};
     \node[note,text=orange!80!black] at (1.905,-.78) {$C_j$};
   \end{scope}
 }
 \draw[black!55,thick] (.635,.1)--(.88,.82);
 \node[note,anchor=west,fill=white,inner sep=0.6pt] at (1.02,.84) {$C_k$};
 \draw[black!40,densely dotted] (4.685,.1)--(4.93,.82);
 \node[note,anchor=west,text=black!60,inner sep=0.6pt] at (5.07,.84) {absent};
 \foreach \x in {2.93,6.98}\draw[arr] (\x,0)--(\x+.77,0);
 \begin{scope}[xshift=8.1cm]
   \draw[lefttree] (0,0)--(1.27,0);
   \draw[righttree] (1.905,0)--(2.54,0);
   \foreach \x in {.635,1.27}\node[dot,fill=blue!18] at (\x,0) {};
   \node[dot,fill=orange!25] at (1.905,0) {};
   \node[root,fill=blue!18] at (0,0) {};
   \node[root,fill=orange!25] at (2.54,0) {};
   \draw[black!60,-{Stealth[length=1.5mm]}] (1.59,-.48)--(1.59,-.07);
   \node[note] at (1.58,-.75) {contact edge};
 \end{scope}
\end{tikzpicture}
\caption{The blue and orange root paths meet at the middle vertex.
A third set such as~$C_k$ could interrupt a path.
When both chosen sets are sampled and all other sets meeting the two paths are absent, the first tree keeps its path.
The second tree stops just before the first one and still gives a contact edge.}
\label{fig:closure-touching}
\end{figure}
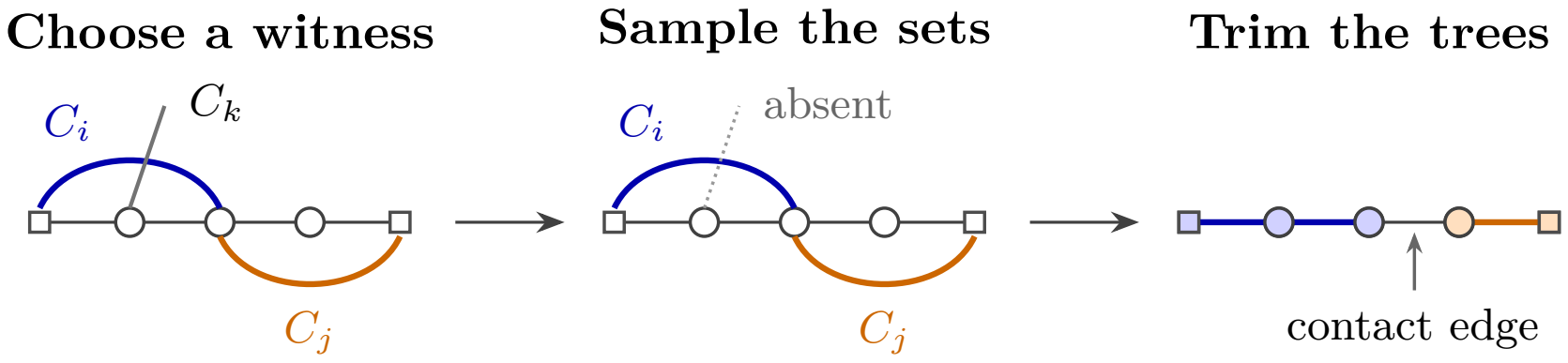

%% file: appendix-torso-density.tex
% !TEX root = main.tex
\section{Shallow-minor densities of the torso}\label{app:torso-density}

\ShortTorsoDensity*

\begin{proof}
For each edge of~$T_\ell(A)$, choose a shortest path in~$G$ between its endpoints whose internal vertices lie outside~$A$.
We say that this path \emph{realizes} the torso edge.
For each~$a\in A$, form~$C_a$ from~$a$ and the nearer half of every realizing path incident with~$a$.
More precisely, on a path of length~$j$ we include its first~$\lfloor j/2\rfloor$ edges from~$a$ and their vertices.
The two halves either share the middle vertex or are joined by the middle edge.
Thus~$C_a$ has radius at most~$\lfloor \ell/2\rfloor$ about~$a$.
A vertex outside~$A$ belongs to~$C_a$ only if it projects onto~$a$, so the sets have multiplicity at most~$b$.

Given a depth-$q$ minor of~$T_\ell(A)$, replace each branch set~$M$ by~$\bigcup_{a\in M}C_a$.
A path from the center of~$M$ to a vertex of~$M$ lifts inside this union to a path of length at most~$\ell q$.
From there at most~$\lfloor \ell/2\rfloor\le\ell-1$ further steps reach any vertex contributed by its associated set.
The unions have radius at most~$\ell(q+1)-1$ and still have multiplicity at most~$b$, since the branch sets were disjoint.
Each minor edge gives a touching pair.
Applying \cref{fractional:lem:short-touching-density} to these unions gives the first inequality, and the expansion bound on~$G$ gives the second.
\end{proof}

%% file: declaration.tex
% !TEX root = main.tex
\par\bigskip
\Needspace{6\baselineskip}
\begingroup
\small
\noindent\textbf{Declaration on the use of AI.}
We spent about a month working with ChatGPT on the first draft of this paper.
We proposed the recursive approach based on balanced separators, and ChatGPT worked out the technical details of the proofs.
In our conversations we added a number of intermediate steps to make the proofs easier to follow, and the manuscript grew from about 40 to about 60 pages.

When the paper was almost ready, we asked ChatGPT to check the proofs once more for correctness and to see whether two of the arguments could be made more elegant.
In the course of this last check, ChatGPT found a proof that settled the question of Joret and Wood in full generality.
We present this proof in a separate paper~\cite{SiebertzResolved}.

We decided to publish the present paper as well, as we had learned a great deal from working on it and the approach taken here is quite different from the one in the second paper.
For instance, here we use neighborhood covers to construct an order, while in the second paper we use the order to construct neighborhood covers.
\par
\endgroup